\documentclass[aps,pre,reprint,twocolumn,superscriptaddress,showpacs]{revtex4-2}
\usepackage{amssymb,amsmath}
\usepackage[table]{xcolor}
\usepackage{graphicx}
\usepackage{mathtools}
\usepackage[export]{adjustbox}
\usepackage{overpic}

\usepackage{nicefrac}
\usepackage{multirow}
\usepackage{lipsum} 
\usepackage[normalem]{ulem}
\usepackage{pbox}
\newcolumntype{C}[1]{>{\centering\let\newline\\\arraybackslash\hspace{0pt}}m{#1}}
\usepackage{verbatim}
\usepackage{enumitem}
\usepackage{capt-of}
\usepackage{float}
\usepackage{framed,color}
\usepackage{verbatim}

\usepackage{bbm}

\usepackage[dvipsnames]{xcolor}
\usepackage{hyperref}
\hypersetup{
	colorlinks=true,
	linkcolor=WildStrawberry,
	citecolor=ForestGreen, 
	urlcolor=Orange, 
	pdftitle={Optimal complex eigenvalue shrinkage for cleaning asymmetric covariance matrices and time-series data},
	pdfauthor={Joseph W. Baron, Pietro Valigi, Tim Rogers}
	bookmarks=true,
	bookmarksopen=true,
}

\graphicspath{{Cleaning_paper/Figures/}}

\newcommand{\id}{{\openone}}

\newcommand{\jb}[1]{\textbf{\textcolor{green}{[JB: #1]}}}
\allowdisplaybreaks

\begin{document}
	
	\title{Optimal complex eigenvalue shrinkage for cleaning asymmetric covariance matrices and time-series data}
	\author{Joseph W. Baron}
	\email{jwb96@bath.ac.uk}
	\affiliation{Department of Mathematical Sciences, University of Bath, Bath, BA2 7AY, UK}
	\author{Pietro Valigi}
	\email{pv484@bath.ac.uk}
	\affiliation{Department of Mathematical Sciences, University of Bath, Bath, BA2 7AY, UK}
	\author{Tim Rogers}
	\email{ma3tcr@bath.ac.uk}
	\affiliation{Department of Mathematical Sciences, University of Bath, Bath, BA2 7AY, UK}

	\begin{abstract}
		Obtaining the best estimate of the temporal correlations of fluctuating variables is a central problem across the quantitative sciences. However, in the study of complex systems of many correlated components (e.g. complex ecosystems, gene regulatory networks, neural networks, or financial markets) the number of measured quantities often rivals the number of samples, and inference efforts become prone to the `curse of dimensionality', whereby sampling noise obscures underlying patterns in the data. To remedy this situation, we develop a new covariance matrix `cleaning' technique for the time-lagged covariance matrix. Our method exploits the high-dimensionality of the system to de-noise empirical time-lagged (or otherwise asymmetric) covariance matrices using a fully general formula that is completely agnostic of the ground truth. We thus extend the notion of optimal eigenvalue shrinkage to complex eigenvalues for the first time. We demonstrate the efficacy of our method by inferring the model parameters of a simulated Ornstein-Uhlenbeck process from limited samples. We also examine temporal cross-correlations in volatilities obtained from the S\&P500 and Wikipedia page-view data. We therefore show how random matrix theory techniques can significantly improve inference and data analysis involving time-series data.    
	\end{abstract}
	
	
	\maketitle
	
	\emph{Introduction---} 
	The mathematical problem of inference is simply stated \cite{mackay2003information}. Given some noisy, indirect, or partially observed information of a set of system parameters, how and under what circumstances can one obtain a satisfactory estimate of these parameters? In cases where the number of system variables rivals the number of samples from data, and thus the \textit{curse of dimensionality} \cite{donoho2000high,bach2017breaking, verleysen2005curse} prevents one from detecting underlying patterns due to excessive sampling noise, methods from statistical mechanics and disordered systems have found remarkable utility in recent years \cite{zdeborova2016statistical}. Such methods have allowed an understanding of the limits of inference \cite{krzakala2007gibbs}, and they have also led to new inference procedures \cite{decelle2011asymptotic}. One particularly fundamental inference problem is \textit{covariance matrix cleaning} \cite{bun2017cleaning, bun2016my,donoho2018optimal}; given a limited number of samples of a set of correlated random variates, we seek the best estimate of their joint \textit{ground truth} covariance matrix.

	While the study of large sample covariance matrices was initiated almost a century ago by Wischart \cite{wishart1928generalised}, the tremendous utility of random matrix theory (RMT) for covariance matrix cleaning has only become truly apparent over the past few decades, particularly motivated by applications in finance and forecasting \cite{bouchaud2009financial, bouchaud2007large}. In particular, the seminal work of Baik, Ben Arous and P\'ech\'e \cite{baik2005phase} (see also Ref. \cite{hoyle2004principal}) provided a basis for understanding when low-rank `signals' in large covariance matrices are detectable above sampling noise. As more work was accomplished characterising the eigenvector overlaps between sample covariance matrices and their corresponding ground truths \cite{ledoit2011eigenvectors}, a remarkable realisation was made. Namely, RMT can be used to exploit high-dimensionality and obtain mathematically optimal estimators of the ground truth, given no prior privileged knowledge \cite{ledoit2012nonlinear, ledoit2015spectrum}. So called \textit{rotationally invariant estimators} \cite{bun2016rotational, bun2017cleaning, bun2018optimal} take a na\"ive sample estimate of the ground truth covariance matrix and shift its eigenvalues/singular-values, while leaving the eigenvectors/singular-vectors unchanged (hence, rotationally invariant), to minimise the distance of the new estimate to the ground truth (of which we have no prior knowledge). This is known as \emph{optimal shrinkage}.  
	
	\begin{figure*}[t]
		\centering\includegraphics[width=0.33\linewidth]{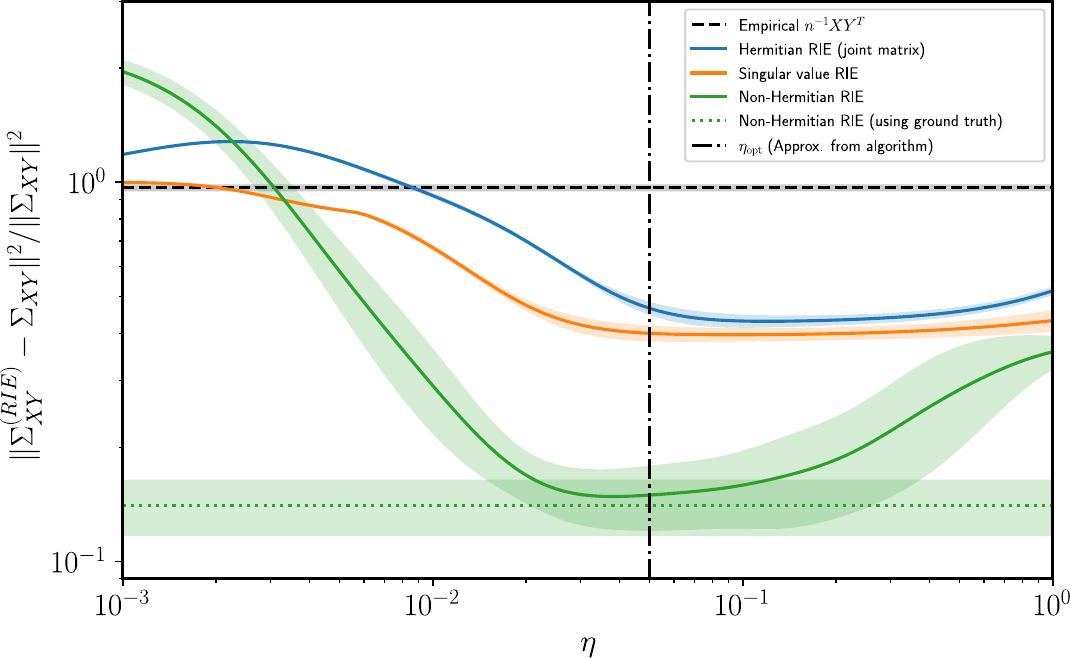}\includegraphics[width=0.65\linewidth]{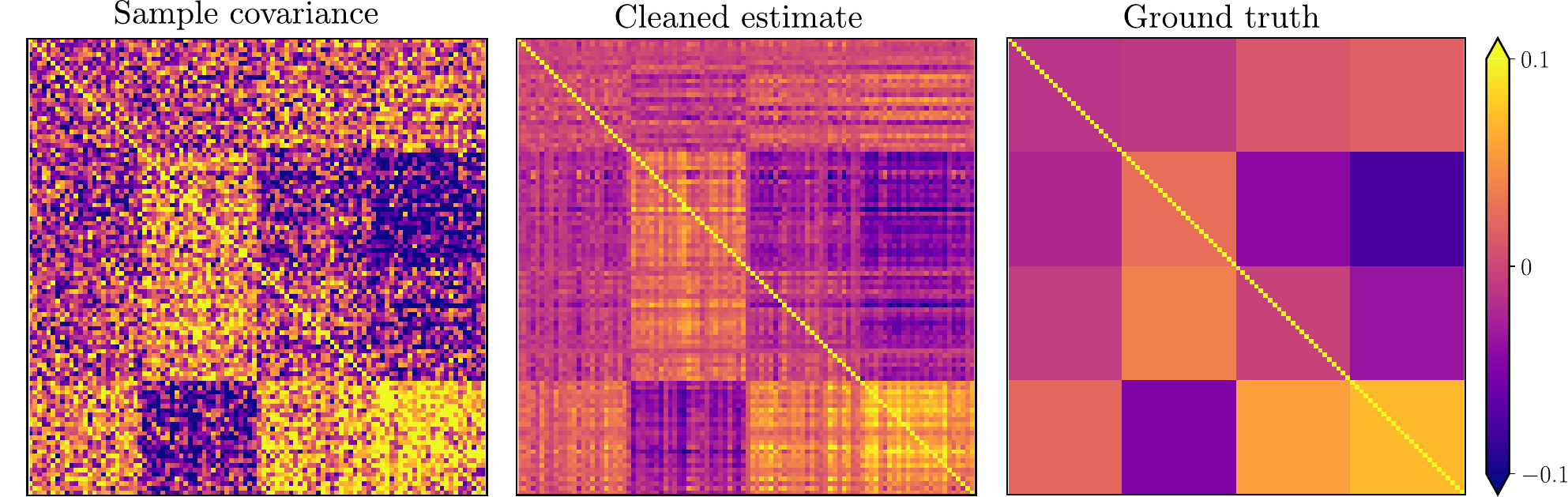}
		\caption{Example asymmetric covariance matrix cleaning for a simulated Ornstein-Uhlenbeck (OU) process. (Left) The scaled Frobenius distance from the ground truth vs the regulariser $\eta$. Close-to-optimal shrinkage is achieved for a broad range of $\eta$, and the non-Hermitian cleaning method outperforms existing methods (the Ledoit-Wolf method \cite{ledoit2012nonlinear, ledoit2015spectrum, bun2017cleaning} for Hermitian matrices and the singular value shrinkage method of \cite{benaych2023optimal} -- see Supplemental Material (SM) Section S3). Shading indicates standard error over 20 realisations of the sample data. We provide an algorithm for estimating the optimal $\eta$ in SM Section S4. Each of the last three panel shows an estimate of the lagged covariance matrix, with colour representing the magnitude of the entries. In this example, $N = 100$, $n = 300$ and $\eta = 0.05$. The precise OU process is that described in Section S5.2 of the SM.}
		\label{fig:heatmaps}
	\end{figure*}
	
	
	In this work, we derive for the first time an optimal eigenvalue shrinkage scheme for asymmetric covariance matrices \cite{livan2012asymmetric, bouchaud2007large, jarosz2010hermitian, burda2010eigenvalues}. Unlike previous methods, our scheme maintains the eigenvectors of asymmetric sample covariance matrices, thus faithfully preserving important information such as low-rank \cite{benaych2011eigenvalues, orourke2014low} or localised structures \cite{valigi2025eigenvalue}. This information would otherwise be corrupted by alternative shrinkage schemes, which are restricted to real eigenvalues or singular values \cite{bun2017cleaning, benaych2023optimal}. The non-trivial extension of optimal shrinkage to complex eigenvalues is made possible using the tools of non-Hermitian random matrix theory \cite{janik1997non, metz2019spectral} and Feynman diagrammatic series \cite{nowak2018probing, baron2025path}. 
	Remarkably, we show that the previous cleaning formulae for Hermitian covariance matrices \cite{bun2017cleaning} and for singular value shrinkage \cite{benaych2023optimal}, as well as our new formula, are readily available from the same diagrammatic series.
	
	Our cleaning method is particularly useful for obtaining the best rotationally invariant estimator of time-lagged covariance matrices \cite{robert2010limiting, biely2008random, nowak2017spectra, hu2022spectrum, mayya2006analysis, ferreira2025random}, which are fundamental objects in the study of time-series data. We demonstrate this in two ways. First, we show that the non-Hermitian cleaning technique may be used to vastly improve the estimation of the model parameters of an Ornstein-Uhlenbeck process \cite{gardiner2009stochastic, uhlenbeck1930theory} from synthetic time-series data. Secondly, we examine time-lagged covariance matrices produced from two real datasets (S\&P500 stocks \cite{spglobal_sp500} via Ref. \cite{yfinance} and Wikipedia page views \cite{wikimedia_pageviews} time-series data). We are optimistic that this first step in applying RMT techniques to parameter inference in time-dependent models will have far-reaching implications, enabling experimentalists and data-orientated modellers to mollify the curse of dimensionality and extract the most information possible from hard-fought-for data. 
	
	\emph{Statement of the problem---}
	We suppose that we have two correlated random vectors $\underline{x}$ and $\underline{y}$ with elements $\{x_i, y_i\}$ where $i = 1, \cdots , N$. Without loss of generality, we imagine that these are centred random variables such that $\langle x_i \rangle = \langle y_i \rangle = 0$, where angular brackets indicate an average over realisations. We further imagine that we obtain $n$ independent samples of these quantities, which we label $\{x_i^\alpha, y_i^\alpha\}$ where $\alpha = 1, \cdots, n$. Using the finite number of samples $n$, we wish to obtain the best estimate of the \textit{ground truth} covariance matrix 
	\begin{align}
		\underline{\underline{\Sigma}}_{XY}=\left\langle \underline{x} \, \underline{y}^T \right\rangle,
	\end{align}
	which is in general asymmetric. Compiling the sample data into matrices $(\underline{\underline{X}})_{i\alpha} = x_i^\alpha$ and $(\underline{\underline{Y}})_{i\alpha} = y_i^\alpha$, we may construct a na\"ive estimate of the ground truth covariance matrix
	\begin{align}
		\underline{\underline{\Sigma}}_{XY}^\mathrm{(samp)} = \frac{1}{n} \underline{\underline{X}}\, \underline{\underline{Y}}^T, \label{samplecovariance}
	\end{align}
	which we refer to as the \textit{sample} covariance matrix. This is simply the matrix whose elements are $(\underline{\underline{\Sigma}}_{XY}^\mathrm{(samp)})_{ij} = n^{-1} \sum_\alpha x_i^\alpha y_j^\alpha $.  In general, we expect the sample covariance matrix to be a good representation of the ground truth when $\gamma$ is small and to be poor when $\gamma$ is large. 
	
	We will be particularly interested in the case where $\underline{y}^\alpha = \underline{v}(t_\alpha)$ are samples from a time series, taken at times $t_\alpha$ that are sufficiently well spaced so that $\langle v_i(t_\alpha) v_j(t_\beta) \rangle = 0$ for $\alpha \neq \beta$. We then choose $\underline{x}^\alpha= \underline{v}(t_\alpha+\tau)$. The matrix $\underline{\underline{\Sigma}}_{XY} = \langle \underline{v}(t+\tau) \underline{v}^T(t)\rangle$ is then the so-called \textit{lagged} covariance matrix \cite{robert2010limiting, biely2008random, nowak2017spectra, hu2022spectrum, mayya2006analysis}. We note that we choose $\tau \ll t_{\alpha+1}-t_\alpha$, so that there is a non-trivial correlation between $\underline{x}$ and $\underline{y}$, and we imagine that the time series is at stationarity so that the statistics of $\underline{x}^\alpha$ and $\underline{y}^\alpha$ do not depend on $\alpha$.
	
	Our task now is to improve on the na\"ive sample covariance matrix estimate by exploiting the high-dimensionality of the system $N \gg 1$. 
	
	\emph{Optimal rotationally invariant estimator---} 
	The cleaning formula that we derive here is utterly agnostic of the underlying ground-truth. Instead of using any prior knowledge to bias our estimate, we exploit the fact that there is a deterministic relationship between the spectral properties of the ground truth and those of the sample estimate when $N$ is large, allowing us to reverse-engineer the underlying distribution from which the sample is drawn. The fact that some quantities have vanishing variance in the limit $N \to \infty$ is know as \textit{self-averaging}. 
	
	In practical terms, our assumption of no prior knowledge on the structure of the ground truth means that our best estimate of the eigenvectors are those that we obtain from the sample covariance matrix  \cite{bun2016rotational,bun2017cleaning, ledoit2012nonlinear, ledoit2015spectrum}. The `flat prior' for the direction of the eigenvectors of our best estimate is why it is referred to as a \textit{rotationally invariant estimator} (RIE). Therefore, we now seek a recipe for the optimal choice of the RIE's eigenvalues (which we have not yet unspecified) to minimise the distance to the ground truth (which is assumed to be unknown).
	
	
	
	More precisely, we denote the eigenvalues of the sample covariance matrix by $\lambda_\nu$ and the corresponding right and left eigenvectors by $\underline{w}_r^{(\nu)}$ and $\underline{w}_l^{(\nu)}$ respectively. The RIE is then given by
	\begin{align}
		\underline{\underline{\Sigma}}^{(\mathrm{RIE})}_{XY} = \sum_{\nu} \xi_\nu \underline{w}_r^{(\nu)} (\underline{w}_l^{(\nu)})^T ,\label{rie_def}
	\end{align}
	where the shrunken eigenvalues $\xi_\nu$ are not equal to $\lambda_\nu$ in general, nor are they equal to the ground truth eigenvalues. Instead, we choose the shrunken eigenvalues $\xi_\nu$ such that the Frobenius distance $\vert \vert \underline{\underline{\Sigma}}^{(\mathrm{RIE})}_{XY} - \underline{\underline{\Sigma}}_{XY} \vert \vert^2$ is minimised, yielding
	\begin{align}
		\xi_\nu =\left[\left( \underline{\underline{Q}}^{(ww)} \right)^{-1} \underline{\Lambda}\right]_\nu, \label{shrunken_eigenvalues}
	\end{align}
	where we define 
	\begin{align}
		Q^{(ww)}_{\nu \mu} &= \left((\underline{w}_l^{(\nu)})^T \underline{w}_l^{(\mu)}\right)\left((\underline{w}_r^{(\nu)})^T \underline{w}_r^{(\mu)}\right) , \nonumber \\
		\Lambda_\mu &= (\underline{w}_r^{(\mu)})^T \underline{\underline{\Sigma}}_{XY} \underline{w}_l^{(\mu)} .\label{QandLambda}
	\end{align}
	Examples comparing the eigenvalues of the sample covariance matrix and the ground truth (which we know for synthetic time series) to the optimally shrunken eigenvalues are provided in Section S5 of the SM.

	
	\textit{Diagrammatic series using block-structured resolvent---} 
	While the matrix $\underline{\underline{Q}}^{(ww)} $ is entirely available to us from data via the sample covariance matrix, the above expression for $\xi_\nu$ still contains the ground truth (which is not available to us) via $\underline{\Lambda}$. The remaining (not inconsiderable) task is thus to compute the quantities $\Lambda_\nu$ also only in terms of the sample data $\underline{\underline{X}}$ and $\underline{\underline{Y}}$. This is possible using the tools of random matrix theory.
	
	As is common for non-Hermitian RMT, we employ a $2N \times 2N$ block-structured resolvent matrix \cite{janik1997non, metz2019spectral} 
	\begin{align}
		\underline{\underline{H}} \equiv \begin{bmatrix}
			i \eta \underline{\underline{\id}}_N & z \underline{\underline{\id}}_N - \frac{1}{n}\underline{\underline{X}} \underline{\underline{Y}}^T \\
			z^\star \underline{\underline{\id}}_N - \frac{1}{n}\underline{\underline{Y}} \underline{\underline{X}}^T &   i \eta \underline{\underline{\id}}_N
		\end{bmatrix}^{-1} \equiv \begin{bmatrix}
			\underline{\underline{A}} & \underline{\underline{B}}  \\
			\underline{\underline{C}} &  \underline{\underline{D}}
		\end{bmatrix} , \label{hermitisedresolvent}
	\end{align}
	where the non-zero regulariser $\eta$ has the effect of removing singularities when $z$ is close to an eigenvalue. We discuss the choice of regulariser in the SM Section S4. The crucial observation is that we may obtain the objects $\Lambda_\nu$ from the resolvent. As we show in the End Matter, one has (for small $\eta$)
	\begin{align}
		\Lambda_\nu = \frac{\partial_{z^\star} C_{\Sigma^T_{XY}}}{\partial_{z^\star}N^{-1}\mathrm{Tr} \underline{\underline{C}}(z)} \Bigg\vert_{z=\lambda_\nu} + O(\eta),  \label{ratio_cleaning}
	\end{align}
	where we define $C_{\Sigma^T_{XY}}= N^{-1}\mathrm{Tr} \left[ \underline{\underline{\Sigma}}^T_{XY}\underline{\underline{C}}(z) \right]$. Since the denominator is a quantity that is available to us from the sample covariance matrix alone, our remaining task is thus to express $C_{\Sigma^T_{XY}}$ in terms only of $\underline{\underline{X}}$ and $\underline{\underline{Y}}$.
	
	\begin{figure}[t]
		\includegraphics[width=1\linewidth]{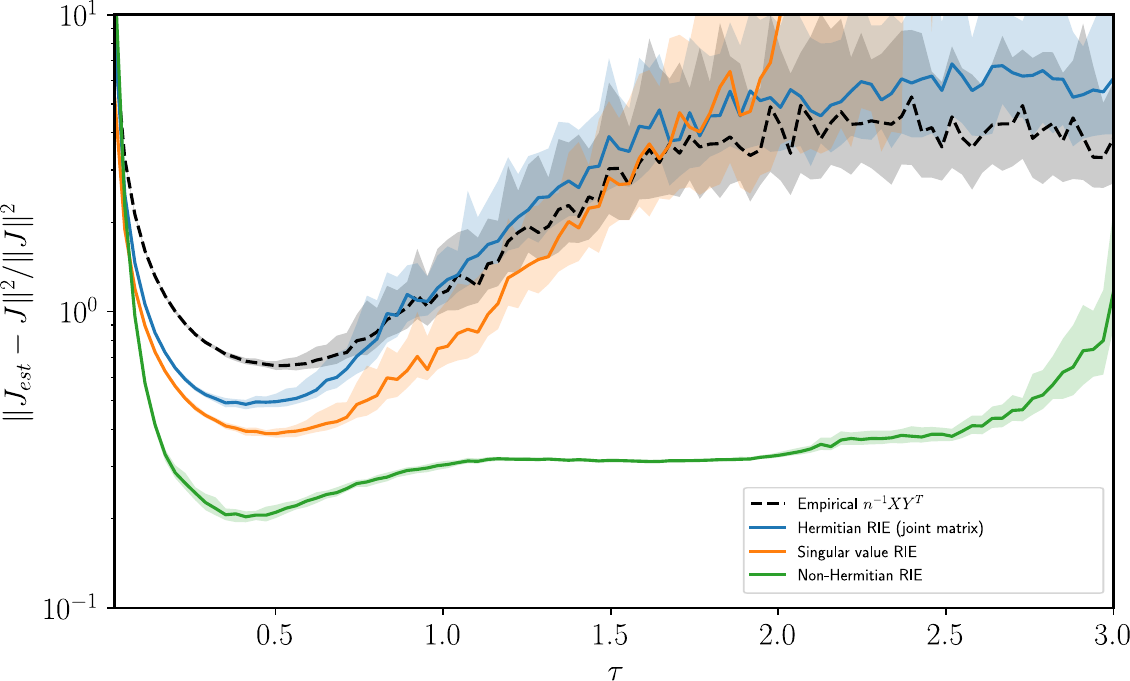}
		\caption{Distance of the estimated interaction matrix $\underline{\underline{J}}$ of a simulated Ornstein-Uhlenbeck process using the formula $\underline{\underline{J}} = \tau^{-1} \log \underline{\underline{\Sigma}}_{XY} \underline{\underline{\Sigma}}_{XX}^{-1}$ \cite{gardiner2009stochastic, penland1989random} from the ground truth for $N =100$, $n = 1000$, with various time lags $\tau$. Using the non-Hermitian RIE for $\underline{\underline{\Sigma}}_{XY}$ gives a much better estimate of the model parameters than the raw sample covariance matrix or existing cleaning methods \cite{bun2017cleaning, benaych2023optimal}. For further details, see SM Section S5.2.  }
		\label{fig:jacobianestimate}
	\end{figure}
	
	It is at this point that we leverage the large dimensionality $N$. For large $N$, we assume that normalised traces are self-averaging \cite{potters2020first, bai2010spectral}. For example, we can consider the following important quantity, which is available to us from the data alone
	\begin{align}
		C_{YX^T} &\equiv (nN)^{-1}\mathrm{Tr} \left[ \underline{\underline{Y}} \underline{\underline{X}}^T\underline{\underline{C}}(z) \right]
		\approx \langle C_{YX^T} \rangle, \label{shorthand}
	\end{align} 
	i.e. $C_{YX^T}$ is equal to its ensemble average when $N \to \infty$. This empirically available quantity is closely related to what we seek, $C_{\Sigma^T_{XY}}$. Inspired by this, we construct a product of $2N \times 2N$ matrices involving $\underline{\underline{H}}$ (see End Matter), which yields $\langle C_{YX^T} \rangle$ if we take the trace of its bottom-right $N \times N$ block. Expanding the expression for $\underline{\underline{H}}$, we obtain a series containing averages of products of $\underline{\underline{X}}$ and $\underline{\underline{Y}}$ and their transposes, which may be evaluated via Wick's theorem. The various Wick pairings may be represented by \textit{rainbow diagrams} \cite{brezin1978planar}, and the subseries of diagrams that survives the limit $N \to \infty$ may be identified by topological arguments \cite{t1993planar}. As usual in such computations, only the planar (non-crossing) diagrams survive \cite{kuczala2016eigenvalue, nowak2017spectra}. Ultimately, we can resum the series, and we find a relation between $C_{YX^T}$ and $C_{\Sigma^T_{XY}}$. High dimensionality thus performs something of a miracle for us; we obtain an object that involves the ground truth using only the sampled data.

	\emph{Cleaning formula---}After performing the diagrammatic analysis, which is explained in more detail in the End Matter and the SM, we finally obtain (neglecting errors that vanish as $N \to \infty$)
	\begin{align}
		C_{\Sigma^T_{XY}} &= C_{YX^T} - \frac{\gamma\mathcal{N}}{\mathcal{D}}, \label{oracletrace}
	\end{align}
	where the numerator and denominator of the correction term are respectively
	\begin{align}
		\mathcal{N} &= D_{YX^T} \left[ A_{YX^T} \left(1 + \gamma C_{XY^T} \right) - \gamma A_{XX^T}C_{YY^T}\right] \nonumber \\
		&+ C_{XX^T} \left[C_{YY^T} \left( 1 + \gamma B_{YX^T}\right) - \gamma A_{YX^T} D_{YY^T}\right], \nonumber \\
		\mathcal{D} &= \left( 1 + \gamma C_{XY^T}\right)\left( 1 + \gamma B_{YX^T}\right) - \gamma^2 A_{XX^T}D_{YY^T},
	\end{align}
	where we again use an analogous shorthand to Eq.~(\ref{shorthand}) for $D_{XX}$, and so on, and $\underline{\underline{A}}(z)$, $\underline{\underline{B}}(z)$, $\underline{\underline{C}}(z)$ and $\underline{\underline{D}}(z)$ are the blocks of the Hermitised resolvent, as defined in Eq.~(\ref{hermitisedresolvent}). Finally, to obtain the optimally shrunken eigenvalues $\xi_\nu$, the expression in  Eq.~(\ref{oracletrace}) is differentiated with respect to $z^\star$, and substituted into Eqs.~(\ref{ratio_cleaning}) and (\ref{shrunken_eigenvalues}). This yields a lengthy but elementary expression, which we provide in the End Matter. We have thus succeeded in obtaining an expression for the optimally shrunken complex eigenvalues entirely in terms of quantities available to us from the data $\underline{\underline{X}}$ and $\underline{\underline{Y}}$. 
	
	One notes that in the case where $\underline{\underline{X}} = \underline{\underline{Y}}$, this cleaning procedure is equivalent to that of Ledoit and Wolf \cite{ledoit2012nonlinear, ledoit2015spectrum, ledoit2011eigenvectors, bun2016rotational, bun2017cleaning, bun2018optimal}. This equivalence is discussed further in the SM. We also demonstrate how the optimal singular value shrinkage formula of Ref. \cite{benaych2023optimal} can be recovered from our diagrammatic approach. These observations serve to demonstrate the remarkable flexibility of the diagrammatic approach and the veracity of our formula.

	\begin{figure}[t]
		\includegraphics[width=0.9\linewidth]{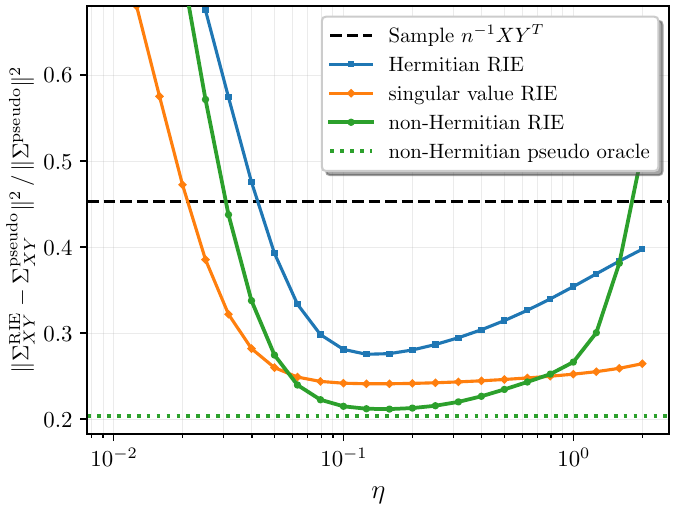}
		\caption{Test of the cleaning method using S\&P500 data. In this case, $\underline{y}$ is the set of GK volatility estimates of $N=100$ stocks and $\underline{x}$ are the GK volatilities 1 trading day later. We measure the Frobenius distance of the cleaned estimate of $\underline{\underline{\Sigma}}_{XY}$ based on only $n = 258$ samples from an estimate of the ground truth based on $n = 1288$ samples for various $\eta$. We see that the estimate of the ground truth from a limited sample is improved by the cleaning methods, particularly our non-Hermitian method, for a broad range of $\eta$. Further details are provided in SM Section S6.1. }
		\label{fig:SandP500}
	\end{figure}

	\emph{Tests of the cleaning formula---}
	To ensure the veracity and to illustrate the utility of the cleaning procedure, we perform a comprehensive set of tests against both synthetic and real data. We first demonstrate that the cleaning method can be used to provide estimates of the model parameters of an Ornstein-Uhlenbeck (OU) process from simulated time-series data, given limited samples. In Figs. \ref{fig:heatmaps} and \ref{fig:jacobianestimate}, we show that the estimates of the lagged covariance matrix and the interaction matrix $\underline{\underline{J}}$ (respectively) are vastly improved by using the cleaning method. In the SM Section S5, we perform tests for a range of other model parameters for the OU process. We also test the formula for the optimally shrunken eigenvalues more directly by comparing the values of $\xi_\nu$ computed using both the left- and right-hand sides of Eq.~(\ref{oracletrace}) (i.e. using the ground truth and only the sampled data, respectively).

	\begin{figure}[t]
		\includegraphics[width=1\linewidth]{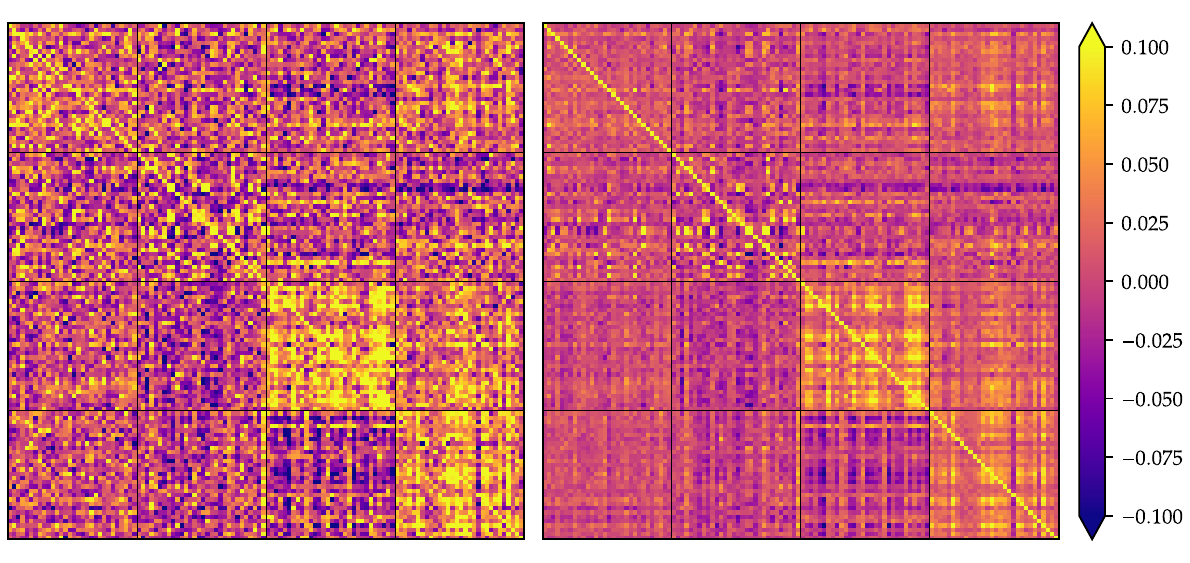}
		\caption{Effect of cleaning on the lagged covariance matrix for Wikipedia page views. We see that the block structure that corresponds to various subject areas (countries, sports figures, Abrahamic religions, and health -- divided by black grid lines) is revealed by the cleaning method, indicating a more faithful representation of the ground truth. Further details and a more quantitative verification of the phenomenon are provided in SM Section S6.2.}
		\label{fig:wikipedia}
	\end{figure}
	
	To illustrate the effectiveness of the cleaning formula for a more organic and canonical dataset, we examine the temporal correlations of the volatilities of $N = 100$ stocks from the S\&P500. The volatilities $\underline{y}$ are estimated according to the Garman-Klass convention \cite{garman1980estimation} and are sampled on a total of $n = 1546$ trading days, with each sample separated by 6  trading days. The lagged data points $\underline{x}$ are the volatilities measured on the next day compared to $\underline{y}$ (i.e. $\tau = 1$). Since there are many samples $n$ in comparison to $N$, this dataset therefore provides an excellent test case for the cleaning method. To perform a test, we split the data into two disjoint subsets: a `training' set (with $n = 1288$) and a `test' set (with $n = 258$). For the sake of emphasising non-trivial correlation structure, we subtract the general market trend (see SM Section S6.1 for details). A na\"ive sample estimate using Eq.~(\ref{samplecovariance}) is constructed from the training set as a `pseudo' ground truth. The smaller test set is then used to construct an RIE estimate using various cleaning methods. In Fig. \ref{fig:SandP500}, we show that our cleaning method brings the test estimate closer to the ground truth. Additional analysis with this dataset, verifying our cleaning method, is provided in the SM Section S6.1. 
	
	Finally, we also examine the number of daily views of a set of $N = 120$ pages on Wikipedia. We compute the lagged covariance matrix by sampling the daily page views $\underline{y}$ on a set of $n = 574$ days (so that $\gamma = 0.209$), each separated by $7$ days. The vector $\underline{x}$ is the set of daily page views on the same pages 3 days later. In this case, we do not have access to as many independent samples as in the case of the S\&P500. However, one can still appreciate even visually that the estimate of the lagged covariance matrix becomes less noisy when the cleaning method is applied, as is demonstrated in Fig.~\ref{fig:wikipedia}. In particular, the block structure of the matrix, which corresponds to different subject areas, becomes far clearer after cleaning. This effect is quantified in more detail in the SM (Section S6.2).

	\emph{Conclusion---} 
	We have presented a new method of obtaining the best rotationally invariant estimator of a large asymmetric covariance matrix, given a finite number of samples of the random variates. Our method preserves the eigenvectors of the sample covariance matrix, while providing an optimal shrinkage scheme for its complex eigenvalues. We have demonstrated that the method of complex eigenvalue shrinkage outperforms existing covariance matrix cleaning methods, which do not preserve the eigenvectors, in tests against synthetic data. We have also applied our method to real datasets (S\&P500 and Wikipedia traffic time series), therefore demonstrating its efficacy and utility over a broad range of examples. 
	
	
	Given that the method of complex eigenvalue shrinkage is especially useful for providing the best estimate of lagged covariance matrices from limited data, we imagine that it will have particular relevance for dynamical systems modelling. We have already demonstrated how the model parameters of an Ornstein-Uhlenbeck process \cite{uhlenbeck1930theory, gardiner2009stochastic} can be inferred from time series data. Since many stochastic processes with small amounts of noise can be approximated with Ornstein-Uhlenbeck processes, we envisage that the method of optimal complex eigenvalue shrinkage will be important for parameter inference in dynamical systems modelling generally, for example, in the study of complex ecosystems \cite{stein2013ecological, galla2018dynamically, bunin2017ecological}, neural networks \cite{cabral2014exploring,kashyap2023deep, sompolinsky1988chaos}, or power-grid time-series data \cite{nishikawa2015comparative, dorfler2014synchronization}. 
	
	The diagrammatic formalism that we used to derive the formula for optimal complex eigenvalue shrinkage can also be used to derive cleaning formulae for a diverse range of inference problems. For example, one can consider RIEs that minimise quantities other than the Frobenius distance from the ground truth \cite{donoho2018optimal}, such as Stein's loss function \cite{daniels2001shrinkage}, or the symmetrised Kullback-Leibler divergence \cite{moakher2006symmetric}. Indeed, one could also consider loss functions that explicitly bias the ground truth estimate when privileged information is available (e.g. as in the LASSO method \cite{gauraha2018introduction}). We therefore believe that our work not only provides a readily and broadly applicable inference method, but also opens the door to a wide class of estimators that can cater to a range of specialised problems.

	
	\section*{Acknowledgements}
	JWB thanks the Leverhulme Trust for support through the Leverhulme Early Career Fellowship scheme.

	\begin{widetext}
		\clearpage
	\end{widetext}
	
	\section*{End matter}
	Here, we provide the technical details used to produce the results in the main text. In the SM, we provide a more detailed account of the diagrammatic series used to produce the cleaning formula.
	
	\emph{Eigenvector conventions---}We use the following conventions for the left and right eigenvectors
	\begin{align}
		(\underline{w}_l^{(\nu)})^T\underline{\underline{\Sigma}}^{(\mathrm{samp})}_{XY} &= \lambda_\nu (\underline{w}_l^{(\nu)})^T, \nonumber \\
		\underline{\underline{\Sigma}}^{(\mathrm{samp})}_{XY}\underline{w}_r^{(\nu)} &= \lambda_\nu \underline{w}_r^{(\nu)} , \nonumber \\
		(\underline{w}_l^{(\nu)})^T \underline{w}_r^{(\mu)} &= \delta_{\mu\nu}.	
	\end{align}
	The eigenvectors of the ground truth covariance matrix have similar conventions. 
	
	\emph{Extracting requisite overlaps from the resolvent---}We demonstrate now the equality in Eq.~(\ref{ratio_cleaning}). We first note that when $z = \lambda_\nu$, we have that \cite{neri2016eigenvalue, valigi2025eigenvalue} (via eigenvector decomposition, considering small $\eta$)
	\begin{align}
		\underline{\underline{A}}(\lambda_\nu) &= -\frac{i}{\eta} \underline{w}_r^{(\nu)}(\underline{w}_r^{(\nu)})^T  + O(\eta^0), \nonumber \\
		\underline{\underline{D}}(\lambda_\nu) &= -\frac{i}{\eta} \underline{w}_l^{(\nu)}(\underline{w}_l^{(\nu)})^T  + O(\eta^0).
	\end{align}
	Using that $\partial_{z^\star}\underline{\underline{C}} = - \underline{\underline{D}}\,\underline{\underline{A}}$ [see also Eq.~(\ref{matrix_derivatives})], we thus obtain Eq.~(\ref{ratio_cleaning}), i.e. for small $\eta$
	\begin{align}
		\frac{\partial_{z^\star} \mathrm{Tr}\left[ \underline{\underline{\Sigma}}_{XY}^T\underline{\underline{C}}\right]}{\partial_{z^\star} \mathrm{Tr}\left[ \underline{\underline{C}}\right]} \bigg\vert_{z= \lambda_\nu} \approx  (\underline{w}_r^{(\nu)})^T \underline{\underline{\Sigma}}_{XY} \underline{w}_l^{(\nu)} .
	\end{align}
	
\begin{figure}[t]    \centering\includegraphics[width=\linewidth]{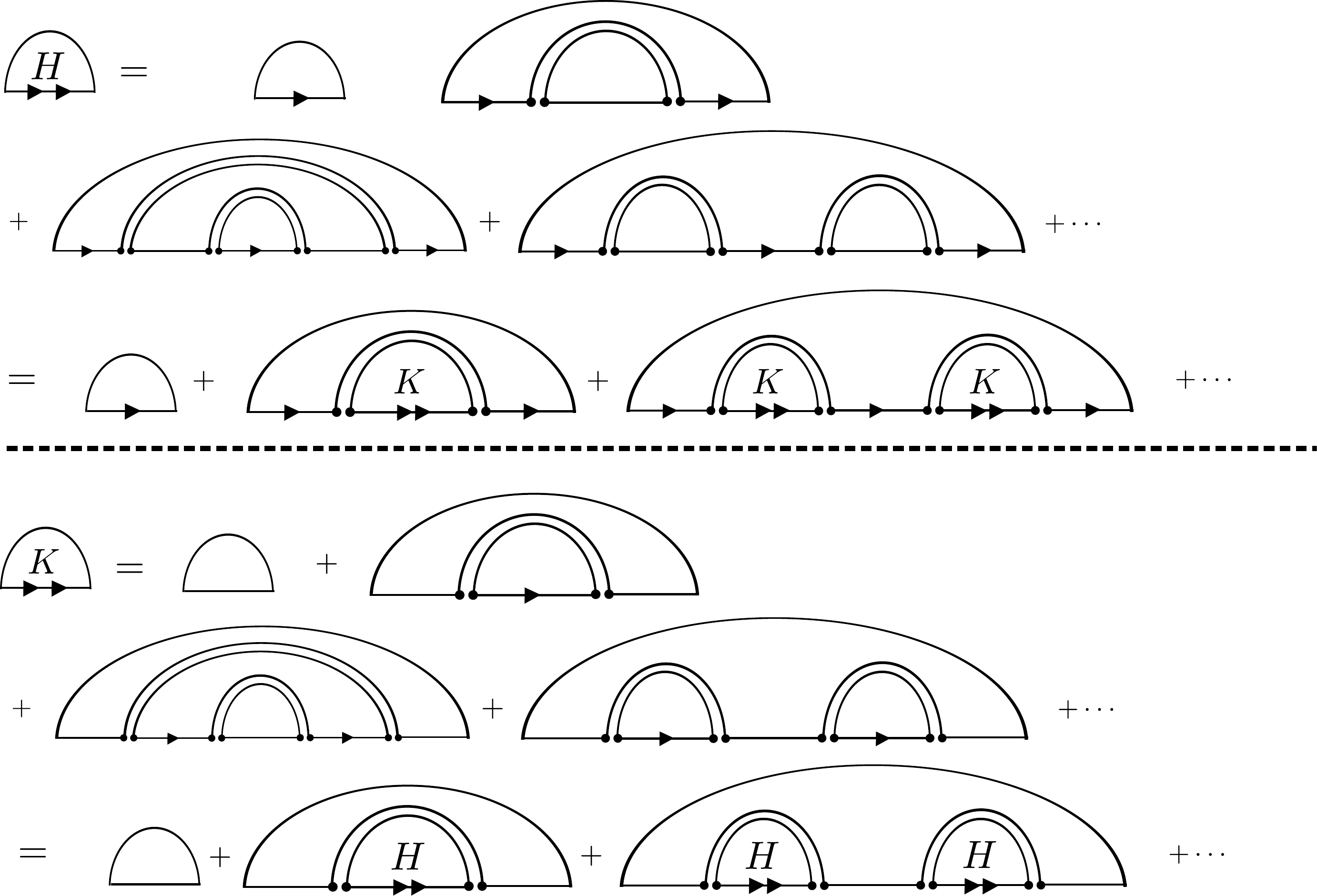}
		\caption{Diagrammatic representation of the non-Hermitian generalised Mar\v{c}enko-Pastur relation.}
		\label{fig:diagrams}
	\end{figure}

	\emph{Diagrammatic series and non-Hermitian Mar\v{c}enko-Pastur relation---}To illustrate the principle of computing $\langle \left[  n^{-1}\underline{\underline{Y}} \underline{\underline{X}}^T\underline{\underline{C}}(z) \right] \rangle$ via diagrammatic series, we first compute the simpler quantity $\langle \underline{\underline{C}}(z)\rangle$. To this end, we use Girko's block construction \cite{girko1985circular, girko1986elliptic} in Eq.~(\ref{hermitisedresolvent}),
	where the $(2,1)$ block of $\underline{\underline{H}}$ yields $\underline{\underline{C}}(z)$. We approach the problem by expanding $\langle \underline{\underline{H}} \rangle$ as a series in products of the sample covariance matrices. We will subsequently evaluate the averages of these each of these products using Wick's theorem. To this end, we define the matrices
	\begin{align}
		\underline{\underline{Z}}_1 = \frac{1}{\sqrt{n}}\begin{bmatrix}
			\underline{\underline{0}} & \underline{\underline{X}} \\
			\underline{\underline{Y}} & \underline{\underline{0}} 
		\end{bmatrix}, & \hspace{1cm} \underline{\underline{Z}}_2 = \frac{1}{\sqrt{n}}\begin{bmatrix}
			\underline{\underline{X}}^T & \underline{\underline{0}} \\
			\underline{\underline{0}} & \underline{\underline{Y}}^T 
		\end{bmatrix} ,   \nonumber \\
		\underline{\underline{Z}}_1' = \frac{1}{\sqrt{n}}\begin{bmatrix}
			\underline{\underline{0}} & \underline{\underline{Y}} \\
			\underline{\underline{X}} & \underline{\underline{0}} 
		\end{bmatrix}, &\hspace{1cm} \underline{\underline{Z}}_2' = \frac{1}{\sqrt{n}}\begin{bmatrix}
			\underline{\underline{Y}}^T & \underline{\underline{0}} \\
			\underline{\underline{0}} & \underline{\underline{X}}^T 
		\end{bmatrix}.
	\end{align}
	We may then write 
	\begin{align}
		\langle \underline{\underline{H}}\rangle = \underline{\underline{H}}_0 + \langle \underline{\underline{H}}_0\underline{\underline{Z}}_1  \underline{\underline{Z}}_2 \underline{\underline{H}}_0 \rangle+ \langle\underline{\underline{H}}_0\underline{\underline{Z}}_1  \underline{\underline{Z}}_2\underline{\underline{H}}_0\underline{\underline{Z}}_1  \underline{\underline{Z}}_2\underline{\underline{H}}_0 \rangle + \cdots .
	\end{align}
	To evaluate all of the terms in this series via Wick's theorem, we employ Feynman diagrams \cite{hertz2016path, brezin1994correlation, baron2026lecture}. In the diagrams in Fig. \ref{fig:diagrams}, factors of $\underline{\underline{H}}_0$ are now represented by a directed edge. Factors of $\underline{\underline{Z}}_1$ are represented by a pair of dots, and are always positioned to the right of a directed edge. Factors of $\underline{\underline{Z}}_2$ are also represented by a pair of dots, but are always to the left of a directed edge. Finally, the identity matrix $\underline{\underline{\id}}_{2n}$ are represented by an undirected edge. Factors of $\underline{\underline{Z}}_1$ and $\underline{\underline{Z}}_2$ that are Wick-paired together are joined together by double arcs. The diagrammatic series of $\langle \underline{\underline{H}}\rangle$ is therefore the first one shown in Fig. \ref{fig:diagrams} (keeping only the planar diagrams, which are the only ones to survive in the limit $N \to \infty$ \cite{brezin1978planar}). 
	
	From these considerations, it naturally emerges that we should consider a conjugate series
	\begin{align}
		\langle \underline{\underline{K}} \rangle &=\left\langle \left[ \underline{\underline{\id}}_{2n} -  \underline{\underline{Z}}_2 \underline{\underline{H}}_0 \underline{\underline{Z}}_1 \right]^{-1} \right\rangle \nonumber \\
		&= \underline{\underline{\id}}_{2n} + \langle \underline{\underline{Z}}_2 \underline{\underline{H}}_0 \underline{\underline{Z}}_1 \rangle +\langle \underline{\underline{Z}}_2 \underline{\underline{H}}_0 \underline{\underline{Z}}_1 \underline{\underline{Z}}_2 \underline{\underline{H}}_0 \underline{\underline{Z}}_1 \rangle + \cdots .
	\end{align}
	Again evaluating the terms in this series using Wick's theorem and representing each pairing with a Feynman diagram, we obtain the diagrammatic series for $\langle \underline{\underline{K}}\rangle$ in Fig. \ref{fig:diagrams}. 
	
	It is possible to group the diagrams for $\langle \underline{\underline{H}}\rangle$ into subseries in which all the diagrams that possess the same number of ‘external arcs’ \cite{baron2026lecture}. That is, all of the possible diagrams whose first two nodes are connected to the last two have 1 external arc. If the first pair of nodes are connected to any other pair than the last, and then the next pair of nodes directly after this is connected to the last, we say that such a diagram has two external arcs, and so on. For example, in the first diagrammatic series in Fig. \ref{fig:diagrams}, we would say that the second and third diagram have a single external arc, while the fourth has two and the first has zero.
	
	One sees that each of these subseries can be written in terms of the conjugate series $\langle \underline{\underline{K}}\rangle$. Similarly, each subseries in $\langle \underline{\underline{K}}\rangle$ can be written in terms of $\langle \underline{\underline{H}}\rangle$. Ultimately, we see that each series is geometric, and we can thus perform a resummation find the following set of self-consistent equations
	\begin{align}
		&\langle \underline{\underline{H}}\rangle =\left[ \underline{\underline{H}}_0^{-1} -  \langle \underline{\underline{Z}}_1 \langle \underline{\underline{K}} \rangle \underline{\underline{Z}}_2 \rangle \right]^{-1} , \nonumber \\
		&\langle \underline{\underline{K}} \rangle = \left[ \underline{\underline{\id}}_n - \langle \underline{\underline{Z}}_2 \langle \underline{\underline{H}} \rangle \underline{\underline{Z}}_1 \rangle \right]^{-1},\label{genmp}
	\end{align}
	where we use the shorthand $\underline{\underline{\Sigma}}_{XX}= \langle n^{-1}\underline{\underline{X}}\underline{\underline{X}}^T \rangle$ and $\underline{\underline{\Sigma}}_{YY}= \langle n^{-1}\underline{\underline{Y}}\underline{\underline{Y}}^T \rangle$. This set of simultaneous equations provides, in principle, a way of computing the eigenvalue spectrum of $n^{-1}\underline{\underline{X}}\underline{\underline{Y}}^T$ given the ground-truth covariance matrix $\underline{\underline{\Sigma}}_{XY}$. In this sense, they constitute a non-Hermitian generalisation of the Mar\v{c}enko-Pastur relation. Indeed, one can recover this classic result in the case $\underline{\underline{X}} = \underline{\underline{Y}}$. We demonstrate this fact in SM Section S2.2. We note that the diagrammatic series in Fig. \ref{fig:diagrams} and the result in Eq.~(\ref{genmp}) are similar to those in Ref. \cite{nowak2017spectra}, although what we write here is more general. 
	
	
	\emph{Diagrammatic series for the cleaning method---}
	As we mentioned in the main text, our tactic to find $\langle \underline{\underline{\Sigma}}^T_{XY} \underline{\underline{C}} \rangle$ in terms only of empirically available quantities is to evaluate $\langle \underline{\underline{Z}}_1' \underline{\underline{Z}}_2' \underline{\underline{H}} \rangle$, which contains $\langle C_{YX^T} \rangle$ as its bottom-right block. As it turns out, we also need to evaluate $\langle \underline{\underline{Z}}_1' \underline{\underline{Z}}_2 \underline{\underline{H}} \rangle$, $\langle \underline{\underline{Z}}_1 \underline{\underline{Z}}_2'\underline{\underline{H}} \rangle$, and $\langle \underline{\underline{Z}}_1 \underline{\underline{Z}}_2 \underline{\underline{H}} \rangle$. Each of these averages can be evaluated again using diagrammatic series, and we obtain 
	\begin{align}
		\langle \underline{\underline{Z}}_1' \underline{\underline{Z}}_2' \underline{\underline{H}} \rangle &=  \left[ \langle \underline{\underline{Z}}_1' \underline{\underline{Z}}_2' \rangle + \langle \underline{\underline{Z}}_1' \underline{\underline{L}}\,\underline{\underline{Z}}_2 \rangle \right] \langle \underline{\underline{H}}\rangle \nonumber \\
		\langle \underline{\underline{Z}}_1' \underline{\underline{Z}}_2 \underline{\underline{H}} \rangle &=   \langle \underline{\underline{Z}}_1' \langle \underline{\underline{K}}\rangle \underline{\underline{Z}}_2 \rangle  \langle \underline{\underline{H}} \rangle  \nonumber \\
		\langle \underline{\underline{Z}}_1 \underline{\underline{Z}}_2' \underline{\underline{H}} \rangle &=  \left[ \langle \underline{\underline{Z}}_1 \underline{\underline{Z}}_2' \rangle + \langle \underline{\underline{Z}}_1 \underline{\underline{L}}\,\underline{\underline{Z}}_2 \rangle \right] \langle \underline{\underline{H}}\rangle \nonumber \\
		\langle \underline{\underline{Z}}_1 \underline{\underline{Z}}_2 \underline{\underline{H}} \rangle &=   \langle \underline{\underline{Z}}_1 \langle \underline{\underline{K}} \rangle \underline{\underline{Z}}_2 \rangle  \langle \underline{\underline{H}} \rangle , 
	\end{align}
	where we define
	\begin{align}
		\underline{\underline{L}} & \equiv\langle \underline{\underline{Z}}_2' \langle \underline{\underline{H}}\rangle \underline{\underline{Z}}_1 \rangle \langle \underline{\underline{K}}\rangle 
	\end{align}
	The diagrammatic series used to obtain these relations again involve the use of rainbow diagrams (in which we ignore non-planar contributions that vanish in the limit $N \to \infty$), and are given in full in the SM. 
	
	As a result, we obtain a set of 16 simultaneous equations relating quantities like $\langle N^{-1}\mathrm{Tr}\left[ \underline{\underline{\Sigma}}_{XY}^T \underline{\underline{C}}\right] \rangle$ (of which there are 16, including all the combinations of $\underline{\underline{\Sigma}}_{XX}$, $\underline{\underline{\Sigma}}_{XY}$, $\underline{\underline{\Sigma}}_{XY}^T$ and $\underline{\underline{\Sigma}}_{YY}$ with $\underline{\underline{A}}$, $\underline{\underline{B}}$, $\underline{\underline{C}}$ and $\underline{\underline{D}}$) to quantities like $(nN)^-1\langle \mathrm{Tr}\left[ \underline{\underline{Y}} \underline{\underline{X}}^T\underline{\underline{C}}\right]\rangle$ (of which there again are 16, including all the combinations of $n^{-1}\underline{\underline{X}} \underline{\underline{X}}^T$, $n^{-1}\underline{\underline{X}} \underline{\underline{Y}}^T$, $n^{-1}\underline{\underline{Y}} \underline{\underline{X}}^T$ and $n^{-1}\underline{\underline{Y}} \underline{\underline{Y}}^T$ with $\underline{\underline{A}}$, $\underline{\underline{B}}$, $\underline{\underline{C}}$ and $\underline{\underline{D}}$). Upon solving these equations, and using the fact that traces such as $N^{-1}\mathrm{Tr}\left[ \underline{\underline{\Sigma}}_{XY}^T \underline{\underline{C}}\right] $ and $(nN)^-1\mathrm{Tr}\left[ \underline{\underline{Y}} \underline{\underline{X}}^T\underline{\underline{C}}\right]$ are equal to their ensemble averages when $N$ is large, we obtain the expression in Eq.~(\ref{oracletrace}) of the main text.
	
	\emph{Full cleaning formula---}Here, we summarise the recipe to construct the cleaned covariance matrix. First, one must evaluate the matrices
	\begin{align}
		\underline{\underline{A}}&= -i \eta \left[ \eta^2 \underline{\underline{\id}} + \left(z \underline{\underline{\id}} - n^{-1}\underline{\underline{X}} \underline{\underline{Y}}^T \right)\left(z^\star \underline{\underline{\id}} - n^{-1}\underline{\underline{Y}} \underline{\underline{X}}^T\right) \right]^{-1} , \nonumber \\
		\underline{\underline{D}}&=-i\eta \left[ \eta^2 \underline{\underline{\id}} + \left(z^\star\underline{\underline{\id}} - n^{-1}\underline{\underline{Y}} \underline{\underline{X}}^T \right)\left(z \underline{\underline{\id}} - n^{-1}\underline{\underline{X}} \underline{\underline{Y}}^T\right) \right]^{-1}, \nonumber \\\underline{\underline{B}} &= \frac{i}{\eta}\left(z \underline{\underline{\id}} - n^{-1}\underline{\underline{X}} \underline{\underline{Y}}^T\right) \underline{\underline{D}}, \nonumber \\
		\underline{\underline{C}} &= \frac{i}{\eta}\left(z^\star \underline{\underline{\id}} - n^{-1}\underline{\underline{Y}} \underline{\underline{X}}^T\right) \underline{\underline{A}} . 
	\end{align}
	The relevant derivatives of these matrices are
	\begin{align}
		\partial_{z^\star} \underline{\underline{A}} &= - \underline{\underline{B}} \underline{\underline{A}}, \nonumber \\
		\partial_{z^\star} \underline{\underline{B}} &= - \underline{\underline{B}} \underline{\underline{B}}, \nonumber \\
		\partial_{z^\star} \underline{\underline{C}} &= - \underline{\underline{D}} \underline{\underline{A}}, \nonumber \\
		\partial_{z^\star} \underline{\underline{D}} &= - \underline{\underline{D}} \underline{\underline{B}},\label{matrix_derivatives}
	\end{align}
	so that $C'_{YX^T} = -(Nn)^{-1}\mathrm{Tr} \left[\underline{\underline{Y}} \underline{\underline{X}}^T\underline{\underline{D}}\underline{\underline{A}}\right]$, and so on. One then evaluates each of the elements $\Lambda_\nu$ of the length-$N$ vector $\underline{\Lambda}$ according to
	\begin{align}
		\Lambda_\nu  
		&= -\frac{C'_{YX^T} - \gamma\,\frac{\mathcal N'\,\mathcal D - \mathcal N\,\mathcal D'}{\mathcal D^2}}{ \mathrm{Tr}\left( \underline{\underline{D}}\underline{\underline{A}}\right)/N}\bigg\vert_{z = \lambda_\nu}  ,
	\end{align}
	where we have
	\begin{align}
		\mathcal N &= D_{YX^T}\,\alpha + C_{XX^T}\,\beta,\nonumber \\
		\alpha &= A_{YX^T}(1+\gamma C_{XY^T}) - \gamma A_{XX^T}C_{YY^T},\nonumber\\
		\beta &= C_{YY^T}(1+\gamma B_{YX^T}) - \gamma A_{YX^T}D_{YY^T},\nonumber\\
		\mathcal D &= (1+\gamma C_{XY^T})(1+\gamma B_{YX^T}) - \gamma^2 A_{XX^T}D_{YY^T}, \nonumber \\
		\mathcal N' &= D'_{YX^T}\,\alpha + D_{YX^T}\,\alpha' + C'_{XX^T}\,\beta + C_{XX^T}\,\beta',\nonumber\\
		\alpha' &= A'_{YX^T}(1+\gamma C_{XY^T}) + \gamma A_{YX^T}C'_{XY^T} \nonumber \\
		&\,\,- \gamma\big(A'_{XX^T}C_{YY^T} + A_{XX^T}C'_{YY^T}\big),\nonumber\\
		\beta' &= C'_{YY^T}(1+\gamma B_{YX^T}) + \gamma C_{YY^T}B'_{YX^T} \nonumber \\
		&\,\,- \gamma\big(A'_{YX^T}D_{YY^T} + A_{YX^T}D'_{YY^T}\big),\nonumber \\
		\mathcal D' &= \gamma C'_{XY^T}(1+\gamma B_{YX^T}) + \gamma(1+\gamma C_{XY^T})B'_{YX^T} \nonumber \\
		&\,\,- \gamma^2\big(A'_{XX^T}D_{YY^T} + A_{XX^T}D'_{YY^T}\big).
	\end{align}
	The vector $\underline{\Lambda}$ is then inserted into Eq.~(\ref{shrunken_eigenvalues}) to yield the optimally shrunken eigenvalues. Finally, these shrunken eigenvalues are inserted into Eq.~(\ref{rie_def}) to yield the RIE.

\end{document}


\title{Optimal complex eigenvalue shrinkage for cleaning asymmetric covariance matrices and time-series data\\ \medskip \medskip{\Large--- Supplemental Material ---}}
	\author{Joseph W. Baron}
	\email{jwb96@bath.ac.uk}
	\affiliation{Department of Mathematical Sciences, University of Bath, Bath, BA2 7AY, UK}
	
	\author{Pietro Valigi}
	\email{pv484@bath.ac.uk}
	\affiliation{Department of Mathematical Sciences, University of Bath, Bath, BA2 7AY, UK}
	
	\author{Tim Rogers}
	\email{ma3tcr@bath.ac.uk}
	\affiliation{Department of Mathematical Sciences, University of Bath, Bath, BA2 7AY, UK}
	
	\maketitle

	\onecolumngrid
	\tableofcontents
	
	\newpage
	
	\section{Overview}
	
	In this document, we provide a more detailed derivation of the non-Hermitian cleaning formula, as well as additional derivations of existing alternative cleaning methods, a prescription for estimating the optimal regulariser, and further tests of the methods against synthetic data. 
	
	More specifically, in Section \ref{section:nonhermshrinkage}, we derive the optimal nonlinear shrinkage of the complex eigenvalues of asymmetric covariance matrices. This is accomplished using the tools of non-Hermitian random matrix theory and series expansions involving Feynman diagrams. A non-Hermitian analogue of the generalised Mar\v{c}enko-Pastur law is also derived as a stepping stone to the cleaning formula. In Section \ref{section:alt_methods}, we demonstrate how previous cleaning methods can be recovered `for free' from the same diagrammatic series that were used to obtain the new non-Hermitian cleaning method. In Section \ref{section:regulariser}, we discuss a rudimentary algorithm for estimating the best value for the single free parameter in the cleaning method (the regulariser). In Section \ref{section:examples}, we test the cleaning method against different examples of synthetic datasets. Finally, in Section \ref{section:realdata}, we test the non-Hermitian covariance matrix cleaning method on time-lagged covariance matrices constructed from real datasets, namely, the S\&P500 and wikipedia page view time series.  
	
	\section{Non-Hermitian cleaning method: complex eigenvalue shrinkage}\label{section:nonhermshrinkage}
	\subsection{Set-up}
	We here introduce a new method of covariance matrix cleaning, which aims to provide the best estimate of an asymmetric covariance matrix directly via complex eigenvalue shrinkage. More specifically, we imagine that we have a pair of correlated random vectors of length $N$, and we take $n$ independent samples of this pair to obtain our data $\{X_i^\alpha, Y_i^{\alpha}\}$, where $i = 1, \cdots, N$, and $\alpha = 1, \cdots, n$. We will mostly concern ourselves with the case of lagged covariance matrices, where $X_i^\alpha = v_i(t_\alpha + \tau)$ and $Y_i^{\alpha} = v_i(t_\alpha)$, and $\{t_\alpha\}$ are sufficiently widely spaced so that $\langle v_i(t_{\alpha+1}) v_i(t_\alpha) \rangle = 0$. 
	
	We wish to obtain an optimal rotationally invariant estimator of the ground truth covariance matrix, which we label
	\begin{align}
		\underline{\underline{\Sigma}}_{XY} = \frac{1}{n} \langle \underline{\underline{X}}\, \underline{\underline{Y}}^T \rangle
	\end{align}
	where angular braces indicate an average over realisations of the randomness. To do this, we first construct a na\"ive estimate, the \textit{sample} covariance matrix
	\begin{align}
		\underline{\underline{\Sigma}}_{XY}^\mathrm{(samp)} = \frac{1}{n} \underline{\underline{X}} \underline{\underline{Y}}^T.
	\end{align}
	We use $\underline{w}_r^{(\nu)}$ and $\underline{w}_l^{(\nu)}$ to denote the right and left eigenvectors of the eigenvalue $\lambda_\nu$ of the sample covariance matrix respectively, and we adopt the following conventions 
	\begin{align}
		(\underline{w}_l^{(\nu)})^T\underline{\underline{\Sigma}}^{(\mathrm{samp})} &= \lambda_\nu (\underline{w}_l^{(\nu)})^T, \nonumber \\
		\underline{\underline{\Sigma}}^{(\mathrm{samp})}\underline{w}_r^{(\nu)} &= \lambda_\nu \underline{w}_r^{(\nu)} , \nonumber \\
		(\underline{w}_l^{(\nu)})^T \underline{w}_r^{(\mu)} &= \delta_{\mu\nu}.	
	\end{align}
	Let us now construct the optimal rotationally invariant estimator (RIE). Without making any prior assumptions on the structure of the ground truth, it turns out that the best we can do is to fix the directions of the eigenvectors provided to us by the sample covariance matrix, and change its eigenvalues \cite{bun2017cleaning}. This can be understood in the context of Bayesian estimation as a flat prior in the space of eigenvectors. It is in this sense that our improved estimate is rotationally invariant-- we do not privilege any particular eigenvector direction. With this in mind, we construct the RIE as
	\begin{align}
		\underline{\underline{\Sigma}}^{(\mathrm{RIE})}_{XY} = \sum_{\nu} \xi_\nu \underline{w}_r^{(\nu)} (\underline{w}_l^{(\nu)})^T ,\label{rie_def}
	\end{align}
	and we choose the set of $\{\xi_\nu\}$ which minimises the distance to the population covariance matrix $\underline{\underline{\Sigma}}_{XY} \equiv \langle n^{-1} \underline{\underline{X}}\underline{\underline{Y}}^T\rangle$.
	That is, we wish to minimise the following Frobenius distance
	\begin{align}
		&\vert \vert \underline{\underline{\Sigma}}^{(\mathrm{RIE})}_{XY} - \underline{\underline{\Sigma}}_{XY} \vert \vert^2 = \mathrm{Tr}\left[ \left(\underline{\underline{\Sigma}}^{(\mathrm{RIE})}_{XY} - \underline{\underline{\Sigma}}_{XY}\right) \left(\underline{\underline{\Sigma}}^{(\mathrm{RIE})}_{XY} - \underline{\underline{\Sigma}}_{XY}\right)^T \right]  \nonumber \\
		&= \sum_{\mu\nu} \left[\xi_\nu \xi_\mu \left((\underline{w}_l^{(\nu)})^T \underline{w}_l^{(\mu)}\right)\left((\underline{w}_r^{(\nu)})^T \underline{w}_r^{(\mu)}\right) \right]+ \mathrm{Tr}\left(\underline{\underline{\Sigma}}_{XY} \underline{\underline{\Sigma}}_{XY}^T \right)\nonumber \\
		&- 2 \sum_\nu \xi_\nu  (\underline{w}_r^{(\nu)})^T \underline{\underline{\Sigma}}_{XY}\underline{w}_l^{(\nu)}\bigg] . \label{frobeniusnonherm}
	\end{align}
	Minimising this (noting that $\{\xi_\nu\}$ are now complex quantities), we find
	\begin{align}
		\xi_\nu =\left[\left( \underline{\underline{Q}}^{(ww)} \right)^{-1} \underline{\Lambda}\right]_\nu, \label{shrunken_eigenvalues}
	\end{align}
	where we define the elements of a matrix and vector 
	\begin{align}
		Q^{(ww)}_{\nu \mu} &= \left((\underline{w}_l^{(\nu)})^T \underline{w}_l^{(\mu)}\right)\left((\underline{w}_r^{(\nu)})^T \underline{w}_r^{(\mu)}\right) , \nonumber \\
		\Lambda_\nu &= (\underline{w}_r^{(\nu)})^T \underline{\underline{\Sigma}}_{XY}\underline{w}_l^{(\nu)} . \label{xi_ingredients}
	\end{align}
	The matrix $\underline{\underline{Q}}^{(ww)} $ is available to us from the empirical sample covariance matrix. We note that, in the symmetric case where $\underline{\underline{X}} = \underline{\underline{Y}}$, we have simply $\underline{\underline{Q}}^{(ww)} = \underline{\underline{\id}}$. The question now is whether we can obtain the objects $\underline{\Lambda}$ using information available from the data only (i.e. without using the ground truth $\underline{\underline{\Sigma}}_{XY}$. 
	
	To find $\underline{\Lambda}$ using the tools of random matrix theory, we exploit the so-called \textit{Hermitised resolvent} \cite{janik1997non, nowak2018probing, feinberg1997non} 
	\begin{align}
		\underline{\underline{H}} \equiv \begin{bmatrix}
			i \eta \underline{\underline{\id}}_N & z \underline{\underline{\id}}_N - \frac{1}{n}\underline{\underline{X}} \underline{\underline{Y}}^T \\
			z^\star \underline{\underline{\id}}_N - \frac{1}{n}\underline{\underline{Y}} \underline{\underline{X}}^T &   i \eta \underline{\underline{\id}}_N
		\end{bmatrix}^{-1} = \begin{bmatrix}
			\underline{\underline{A}} & \underline{\underline{B}}  \\
			\underline{\underline{C}} &  \underline{\underline{D}}
		\end{bmatrix} .\label{hermitisedresolvent}
	\end{align}
	Indeed, one can see by block-wise inversion that 
	\begin{align}
		\underline{\underline{A}}&= -i \eta \left[ \eta^2 \underline{\underline{\id}} + \left(z \underline{\underline{\id}} - n^{-1}\underline{\underline{X}} \underline{\underline{Y}}^T \right)\left(z^\star \underline{\underline{\id}} - n^{-1}\underline{\underline{Y}} \underline{\underline{X}}^T\right) \right]^{-1} , \nonumber \\
		\underline{\underline{B}} &= \left(z \underline{\underline{\id}} - n^{-1}\underline{\underline{X}} \underline{\underline{Y}}^T\right) \left[ \eta^2 \underline{\underline{\id}} + \left(z^\star\underline{\underline{\id}} - n^{-1}\underline{\underline{Y}} \underline{\underline{X}}^T \right)\left(z\underline{\underline{\id}} - n^{-1}\underline{\underline{X}} \underline{\underline{Y}}^T\right) \right]^{-1}, \nonumber \\
		\underline{\underline{C}} &= \left(z^\star \underline{\underline{\id}} - n^{-1}\underline{\underline{Y}} \underline{\underline{X}}^T\right) \left[ \eta^2 \underline{\underline{\id}} + \left(z \underline{\underline{\id}} - n^{-1}\underline{\underline{X}} \underline{\underline{Y}}^T \right)\left(z^\star \underline{\underline{\id}} - n^{-1}\underline{\underline{Y}} \underline{\underline{X}}^T\right) \right]^{-1} , \nonumber \\
		\underline{\underline{D}}&=-i\eta \left[ \eta^2 \underline{\underline{\id}} + \left(z^\star\underline{\underline{\id}} - n^{-1}\underline{\underline{Y}} \underline{\underline{X}}^T \right)\left(z \underline{\underline{\id}} - n^{-1}\underline{\underline{X}} \underline{\underline{Y}}^T\right) \right]^{-1}. \label{resolventblocks}
	\end{align}
	We note that we can extract the eigenvalue density of the sample covariance matrix from the (2,1) block of the Hermitised resolvent
	\begin{align}
		\rho(z) = \frac{1}{N} \sum_\nu \delta(z - \lambda_\nu) =  N^{-1} \lim_{\eta \to 0} \partial_{z^\star}\mathrm{Tr} \left[\underline{\underline{C}} \right].\label{eigenvaluedensity}
	\end{align}
	Observing the following relationships
	\begin{align}
		\partial_{z^\star}\underline{\underline{C}} &= - \underline{\underline{D}}\underline{\underline{A}}, \nonumber \\
		\underline{\underline{D}}(\lambda_\nu) &= -i\eta^{-1} \underline{w}^{(\nu)}_r(\underline{w}^{(\nu)}_r)^\dagger + O(\eta^0), \nonumber \\
		\underline{\underline{A}}(\lambda_\nu)  &= -i\eta^{-1} (\underline{w}^{(\nu)}_l)^\star(\underline{w}^{(\nu)}_l)^T + O(\eta^0),
	\end{align}
	where the last two relations follow from spectral decomposition, we therefore see that $\underline{\Lambda}$, the object that we desire, can be obtained from the Hermitised resolvent as follows
	\begin{align}
		\Lambda_\nu = \frac{\partial_{z^\star}N^{-1}\mathrm{Tr} \left[ \underline{\underline{\Sigma}}^T_{XY}\underline{\underline{C}}(z) \right] }{\partial_{z^\star}N^{-1}\mathrm{Tr} \underline{\underline{C}}(z)} \bigg\vert_{z = \lambda_\nu} + O(\eta^{-1}). \label{ratio_cleaning}
	\end{align}
	Unfortunately, we see that $N^{-1}\mathrm{Tr} \left[ \underline{\underline{\Sigma}}^T_{XY}\underline{\underline{C}}(z) \right]$ still depends explicitly on the ground truth. We wish to express this object in terms only of quantities that are available from empirical data. While this might sound impossible \textit{prima facie}, random matrix theory does in fact provide us a means to do this. Essentially, all we need to do is exploit the fact that the normalised traces of large matrices are self-averaging.

	\subsection{Diagrammatic convention and non-Hermitian generalised Mar\v{c}enko-Pastur law}
	We are now tasked with expressing $	\underline{\Lambda}$ in terms of quantities available from the sample data only. To accomplish this, we use Feynman diagrams. More specifically, we expand the ensemble average of the Hermitised resolvent defined in Eq.~(\ref{hermitisedresolvent}), $\langle \underline{\underline{H}}\rangle$ as a series. Using Wick's theorem, we then evaluate the average of each term in the series. Each particular Wick contraction is represented by a Feynman diagram. We then use the self-similarity of the series to perform a resummation. Ultimately, we are able to obtain expressions that relate properties of the sample data to those of the ground truth. 
	
	First, we obtain a relation that is a non-Hermitian generalisation of the celebrated Mar\v{c}enko-Pastur law. This in principle would allow us to related the eigenvalues of the sample covariance matrix with those of the ground truth. Subsequently, we use this relation to obtain $\underline{\Lambda}$ in terms of objects that are available only from the sample data.
	
	To assist us, we define the following $2N \times 2N$ block matrices 
	\begin{align}
		\underline{\underline{Z}}_1 = \frac{1}{\sqrt{n}}\begin{bmatrix}
			\underline{\underline{0}} & \underline{\underline{X}} \\
			\underline{\underline{Y}} & \underline{\underline{0}} 
		\end{bmatrix}, & \hspace{1cm} \underline{\underline{Z}}_2 = \frac{1}{\sqrt{n}}\begin{bmatrix}
			\underline{\underline{X}}^T & \underline{\underline{0}} \\
			\underline{\underline{0}} & \underline{\underline{Y}}^T 
		\end{bmatrix} \nonumber \\
		\underline{\underline{Z}}_1' = \frac{1}{\sqrt{n}}\begin{bmatrix}
			\underline{\underline{0}} & \underline{\underline{Y}} \\
			\underline{\underline{X}} & \underline{\underline{0}} 
		\end{bmatrix}, &\hspace{1cm} \underline{\underline{Z}}_2' = \frac{1}{\sqrt{n}}\begin{bmatrix}
			\underline{\underline{Y}}^T & \underline{\underline{0}} \\
			\underline{\underline{0}} & \underline{\underline{X}}^T 
		\end{bmatrix} .\end{align}
	We can use these matrices to construct the Hermitised resolvent, and a related $\underline{\underline{K}}$ that we will also find useful to consider
	\begin{align}
		\underline{\underline{H}}_0^{-1} &= \begin{bmatrix}
			i\eta\underline{\underline{\id}}_{N} & z \underline{\underline{\id}}_{N} \\
			z^\star \underline{\underline{\id}}_{N} & i \eta \underline{\underline{\id}}_{N} 
		\end{bmatrix}, \nonumber \\
		\underline{\underline{H}} &=\left[ \underline{\underline{H}}_0^{-1} -  \underline{\underline{Z}}_1  \underline{\underline{Z}}_2 \right]^{-1} \equiv \begin{bmatrix}
			\underline{\underline{A}} & \underline{\underline{B}} \\
			\underline{\underline{C}} & \underline{\underline{D}} 
		\end{bmatrix}, \nonumber \\
		\underline{\underline{K}} &=\left[ \underline{\underline{\id}}_{2n} -  \underline{\underline{Z}}_2 \underline{\underline{H}}_0 \underline{\underline{Z}}_1 \right]^{-1}. \label{hermitisedresolvents}
	\end{align}
	One notes that the $(2,1)$ block of $\underline{\underline{H}}$ is $\underline{\underline{C}}$. For convenience, we write $\underline{\underline{H}}^{ab}$ to represent the $(a,b)$ $N \times N$ block of the Hermitised resolvent. For example, we have $\underline{\underline{H}}^{21} = \underline{\underline{C}}$ [c.f. Eq.~(\ref{resolventblocks})].
	
	To begin, we simply derive a non-Hermitian version of generalised Mar\v{c}enko-Pastur law by evaluating the disorder average of $\underline{\underline{H}}$ as a series. We have
	\begin{align}
		\langle \underline{\underline{H}}\rangle = \underline{\underline{H}}_0 + \langle \underline{\underline{H}}_0\underline{\underline{Z}}_1  \underline{\underline{Z}}_2 \underline{\underline{H}}_0 \rangle+ \langle\underline{\underline{H}}_0\underline{\underline{Z}}_1  \underline{\underline{Z}}_2\underline{\underline{H}}_0\underline{\underline{Z}}_1  \underline{\underline{Z}}_2\underline{\underline{H}}_0 \rangle + \cdots .
	\end{align}
	To evaluate all of the terms in this series, we employ Wick's theorem. that is, the average of products of the $\underline{\underline{Z}}$-matrices are equal to the sum of every combination of the variables averaged in pairs. So, we have
	\begin{align}
		\langle \underline{\underline{H}}\rangle =& \underline{\underline{H}}_0 +  \underline{\underline{H}}_0\langle\underline{\underline{Z}}^{(1)}_1  \underline{\underline{Z}}^{(1)}_2 \rangle\underline{\underline{H}}_0  + \underline{\underline{H}}_0\langle \underline{\underline{Z}}^{(1)}_1  \langle \underline{\underline{Z}}^{(2)}_2 \underline{\underline{H}}_0\underline{\underline{Z}}^{(2)}_1  \rangle _2\underline{\underline{Z}}^{(1)}_2\rangle_1\underline{\underline{H}}_0  + \underline{\underline{H}}_0 \langle\underline{\underline{Z}}_1^{(1)}  \underline{\underline{Z}}_2^{(1)} \rangle_1 \underline{\underline{H}}_0\langle \underline{\underline{Z}}_1^{(2)}  \underline{\underline{Z}}_2^{(2)} \rangle_2\underline{\underline{H}}_0   \nonumber \\
		&+\underline{\underline{H}}_0\langle\underline{\underline{Z}}^{(1)}_1  \langle\underline{\underline{Z}}^{(2)}_2\underline{\underline{H}}_0\underline{\underline{Z}}^{(1)}_1\rangle_1   \underline{\underline{Z}}^{(2)}_2\rangle_2\underline{\underline{H}}_0 \rangle + \cdots , \label{wickpairings}
	\end{align}
	where here we introduce additional superscripts to indicate pairs of matrices that are averaged together. Listing and evaluating all such pairings quickly becomes tedious. For this reason, we employ Feynman diagrams 
	\begin{figure}[H]
		\centering\includegraphics[width=0.8\linewidth]{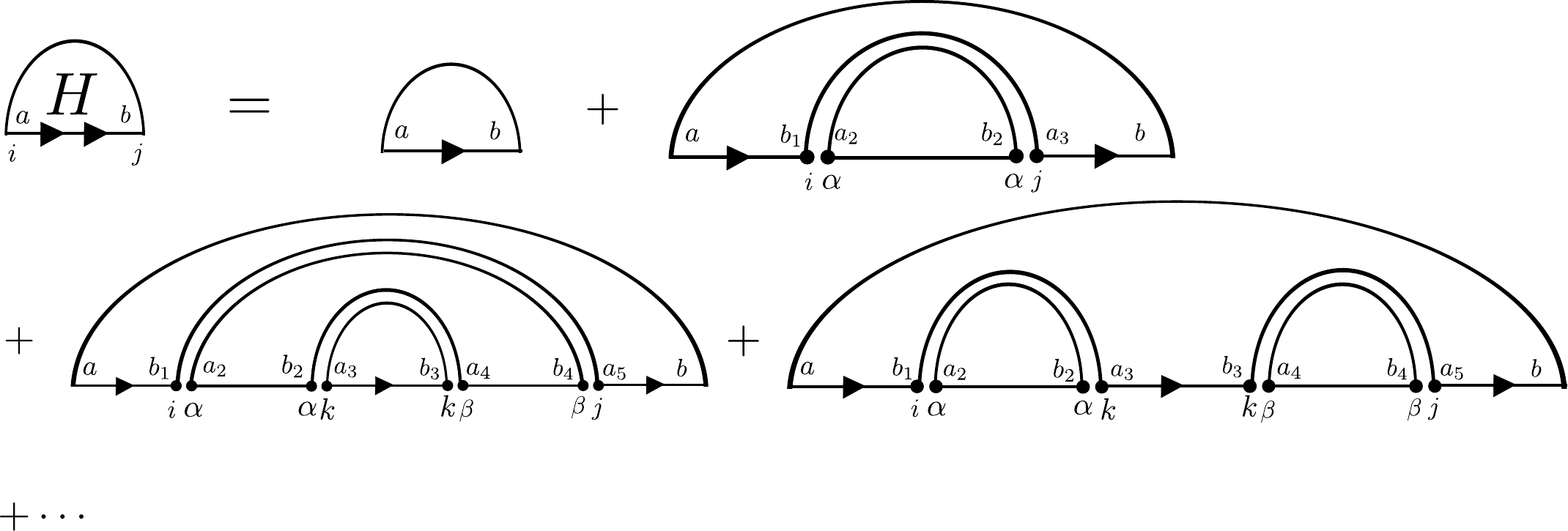}
		\label{fig:Hseries}
	\end{figure}
	Each term in Eq.~(\ref{wickpairings}) is now represented by a diagram (with the exception of the last term, for reasons we state momentarily). Factors of $\underline{\underline{H}}_0$ are represented by a directed edge. Factors of $\underline{\underline{Z}}_1$ are represented by a pair of dots, and are always positioned to the right of a directed edge. Factors of $\underline{\underline{Z}}_2$ are also represented by a pair of dots, but are always to the left of a directed edge. Finally, the identity matrix $\underline{\underline{\id}}_{2n}$ are represented by an undirected edge. Factors of $\underline{\underline{Z}}_1$ and $\underline{\underline{Z}}_2$ that are Wick-paired together are joined together by double arcs. This convention is very similar to that used in Refs. \cite{janik1997non, nowak2017spectra, kuczala2016eigenvalue}.
	
	As can be understood from topological arguments \cite{brezin1978planar, baron2025path, baron2026lecture}, only diagrams with non-crossing arcs (so-called planar diagrams) are non-vanishing in the limit $N \to \infty$. The last term in Eq.~(\ref{wickpairings}) corresponds to such a pairing, and is therefore negligible. 
	
	For the sake of resumming the above series, it is very useful to examine the analogous diagrammatic series for $\langle \underline{\underline{K}}\rangle$. This is given by 
	\begin{figure}[H]
		\centering\includegraphics[width=0.8\linewidth]{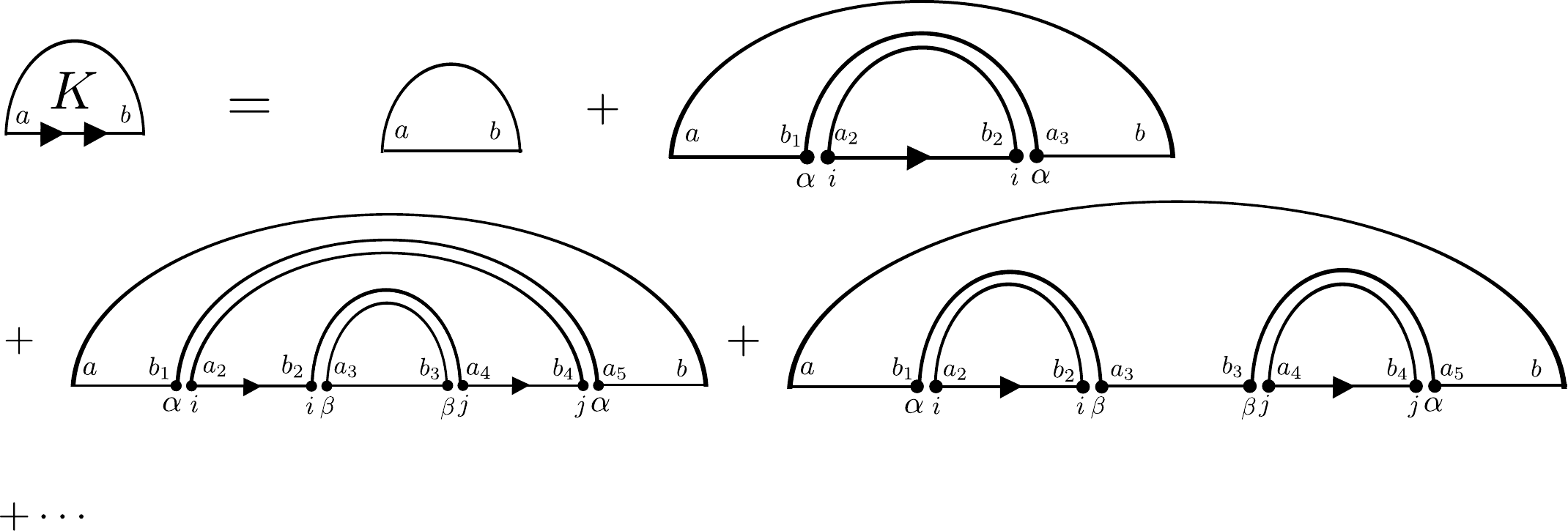}
		\label{fig:Kseries}
	\end{figure}
	Crucially, we notice that these two series can be written in terms of each other. This can be seen by arranging each series into subseries. 
	
	We group diagrams in the series for $\langle \underline{\underline{H}} \rangle$ and $\langle \underline{\underline{K}} \rangle$ by the number of arcs that one must traverse if one follows only connected horizontal edges and arcs from one side of the diagram to the other. For example, in the first diagram of $\langle \underline{\underline{H}} \rangle$, there are zero arcs that one must cross, in the second there is one, in the third there is also one, and in the fourth there are two. 
	
	Summing all of the diagrams in each of the subseries, one sees that the series for $\langle \underline{\underline{K}}\rangle$ appears in the series for $\langle \underline{\underline{H}}\rangle$ and vice versa. More precisely, we have
	\begin{figure}[H]
		\centering\includegraphics[width=0.8\linewidth]{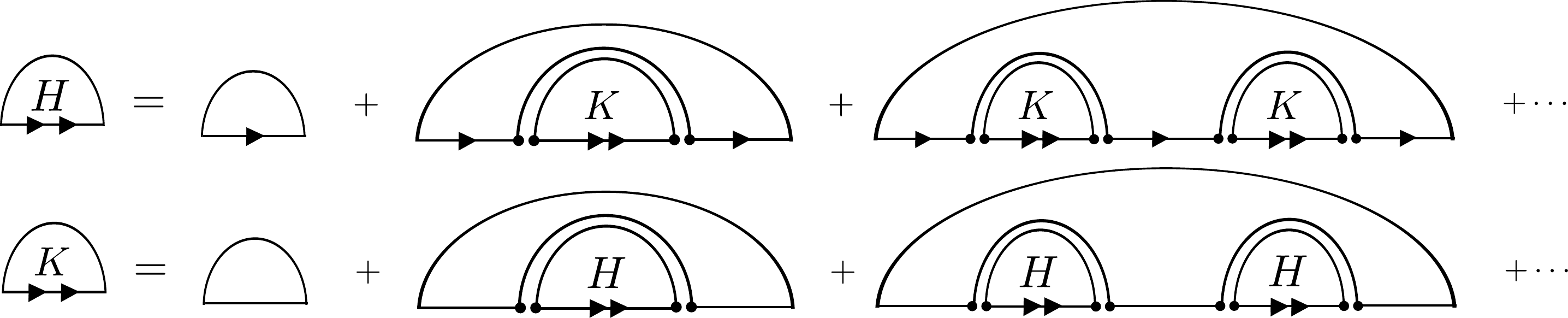}
		\label{fig:Kseries}
	\end{figure}
	Summing these geometric series, we obtain 
	\begin{align}
		\langle \underline{\underline{H}}\rangle &=\left[ \underline{\underline{H}}_0^{-1} -  \langle \underline{\underline{Z}}_1 \langle \underline{\underline{K}} \rangle \underline{\underline{Z}}_2 \rangle \right]^{-1} , \nonumber \\
		&= \begin{bmatrix}
			i \eta \underline{\underline{\id}}_N - K^{(21)} \underline{\underline{\Sigma}}_X & z \underline{\underline{\id}}_N - K^{(22)} \underline{\underline{\Sigma}}_{XY} \\
			z^\star \underline{\underline{\id}}_N - K^{(11)} \underline{\underline{\Sigma}}_{XY}^{T} & i \eta \underline{\underline{\id}}_N - K^{(12)} \underline{\underline{\Sigma}}_Y
		\end{bmatrix}^{-1}\nonumber \\
		\langle \underline{\underline{K}} \rangle &= \left[ \underline{\underline{\id}}_{2n} - \langle \underline{\underline{Z}}_2 \langle \underline{\underline{H}} \rangle \underline{\underline{Z}}_1 \rangle \right]^{-1} \nonumber \\
		&= \begin{bmatrix}
			\underline{\underline{\id}}_n\left(1 - \frac{\gamma}{N} \mathrm{Tr}\left(\underline{\underline{\Sigma}}^T_{XY}\underline{\underline{B}}\right) \right)  & -\underline{\underline{\id}}_n\frac{\gamma}{N} \mathrm{Tr}\left(\underline{\underline{\Sigma}}_{X}\underline{\underline{A}}\right)  \\
			-\underline{\underline{\id}}_n\frac{\gamma}{N} \mathrm{Tr}\left(\underline{\underline{\Sigma}}_{Y}\underline{\underline{D}}\right)  & \underline{\underline{\id}}_n\left(1 - \frac{\gamma}{N} \mathrm{Tr}\left(\underline{\underline{\Sigma}}_{XY}\underline{\underline{C}}\right) \right)
		\end{bmatrix}^{-1}, \label{nonhermMP}
	\end{align}
	where we use the shorthand $\underline{\underline{\Sigma}}_{X}= \langle n^{-1}\underline{\underline{X}}\underline{\underline{X}}^T \rangle$ and $\underline{\underline{\Sigma}}_{Y}= \langle n^{-1}\underline{\underline{Y}}\underline{\underline{Y}}^T \rangle$. 
	
	We have thus succeeded in expressing the disorder average of $\underline{\underline{H}}$ in terms of the ground truth covariance matrices $\underline{\underline{\Sigma}}_X$, $\underline{\underline{\Sigma}}_Y$, and $\underline{\underline{\Sigma}}_{XY}$. This means that, given the ground truth, we can predict the eigenvalue density of the sample covariance matrix in the limit $N \to \infty$. This is because, since the block-wise traces are self-averaging for large $N$ i.e. $N^{-1}\mathrm{Tr} \underline{\underline{C}} \approx N^{-1}\mathrm{Tr} \langle \underline{\underline{C}} \rangle $, we can extract the eigenvalue value density of the sample asymmetric covariance matrix via Eq.~(\ref{eigenvaluedensity}). Therefore, Eq.~(\ref{nonhermMP}) constitutes a general non-Hermitian extension of the generalised Mar\v{c}enko-Pastur law \cite{marvcenko1967distribution, silverstein1995empirical, bai2010spectral} to asymmetric covariance matrices. We note that special cases of this relation have been derived previously \cite{akemann2021non, baron2025path, nowak2017spectra}.
	
	In the case where $\underline{\underline{X}} = \underline{\underline{Y}}$, and thus $\underline{\underline{\Sigma}}_X = \underline{\underline{\Sigma}}_Y = \underline{\underline{\Sigma}}_{XY}$, we may recover the classic generalised Mar\v{c}enko-Pastur law. In this case, we take the limit $\eta \to 0$, keeping $z$ complex. The object $C(z) \equiv N^{-1} \mathrm{Tr} \underline{\underline{C}}$ is then the usual Stieltjes transform, such that the eigenvalue density on the real line is given by $\rho(\omega) =  \frac{1}{\pi} \lim_{\epsilon \to 0^+}\lim_{\eta \to 0}C(\omega - i\epsilon) $. Also in this case, one finds that $A(z), D(z) \to 0$ as $\eta \to 0$ as long as $z$ is not real (i.e. away from any regions of non-zero eigenvalue density). One thus obtains from Eqs.~(\ref{nonhermMP}) (where we implicitly evaluate at $\eta = 0$)
	\begin{align}
		\underline{\underline{C}} &= \left[z \underline{\underline{\id}}_N - K^{(22)}\underline{\underline{\Sigma}}_X \right]^{-1}, \nonumber\\
		C(z) &= \frac{1}{N} \mathrm{Tr} \left[ \frac{1}{z \underline{\underline{\id}}_N - K^{(22)} \underline{\underline{\Sigma}}_{X}}\right] = \int d\omega \frac{\rho_\Sigma(\omega)}{z - \omega K^{(22)}}, \nonumber \\
		K^{(22)}&= \frac{1}{1 - \gamma N^{-1} \mathrm{Tr} \left( \underline{\underline{\Sigma}}_X\underline{\underline{C}}\right)},
	\end{align}
	where $\rho_\Sigma(\omega)$ is the eigenvalue density of $\underline{\underline{\Sigma}}_X$. Observing that $N^{-1} \mathrm{Tr} \left( \underline{\underline{\Sigma}}_X\underline{\underline{C}}\right) = (z C - 1)/K^{(22)}$, we find that $K^{(22)} = 1 - \gamma + \gamma z C$. We thus recover the classic generalised Mar\v{c}enko-Pastur relation for symmetric covariance matrices 
	\begin{align}
		C(z) = \int d\omega \frac{\rho_\Sigma(\omega)}{z - \omega [1 - \gamma + \gamma z C(z)]} .
	\end{align}
	
	\subsection{Diagrammatic series for cleaning method}\label{section:diagrams}
	Now, we wish to obtain the quantity $N^{-1} \mathrm{Tr}\left[\underline{\underline{\Sigma}}^T_{XY} \underline{\underline{C}}\right]$. This is closely related to $(nN)^{-1} \mathrm{Tr}\left[\underline{\underline{Y}}\,\underline{\underline{X}}^T \underline{\underline{C}}\right]$, which consists only of empirical quantities. Since this trace is also a self-averaging quantity, we examine $\langle \underline{\underline{Z}}_1' \underline{\underline{Z}}_2' \underline{\underline{H}} \rangle$. The trace of the $(1,1)$ block of this object (which is an $N \times N$ matrix) thus yields $(nN)^{-1} \langle\mathrm{Tr}\left[\underline{\underline{Y}}\,\underline{\underline{X}}^T \underline{\underline{C}}\right]\rangle$, which we assume to be equal to $(nN)^{-1} \mathrm{Tr}\left[\underline{\underline{Y}}\,\underline{\underline{X}}^T \underline{\underline{C}}\right]$ for large $N$. 
	
	Once again, we can evaluate $\langle \underline{\underline{Z}}_1' \underline{\underline{Z}}_2' \underline{\underline{H}}\rangle$ using diagrammatic series, again keeping only the planar/non-crossing diagrams. However, we now denote the matrices $\underline{\underline{Z}}_1'$ and $\underline{\underline{Z}}_2'$ using pairs of upward and downward facing triangles respectively. The appropriate series is given by
	
	\begin{figure}[H]
		\centering\includegraphics[width=0.8\linewidth]{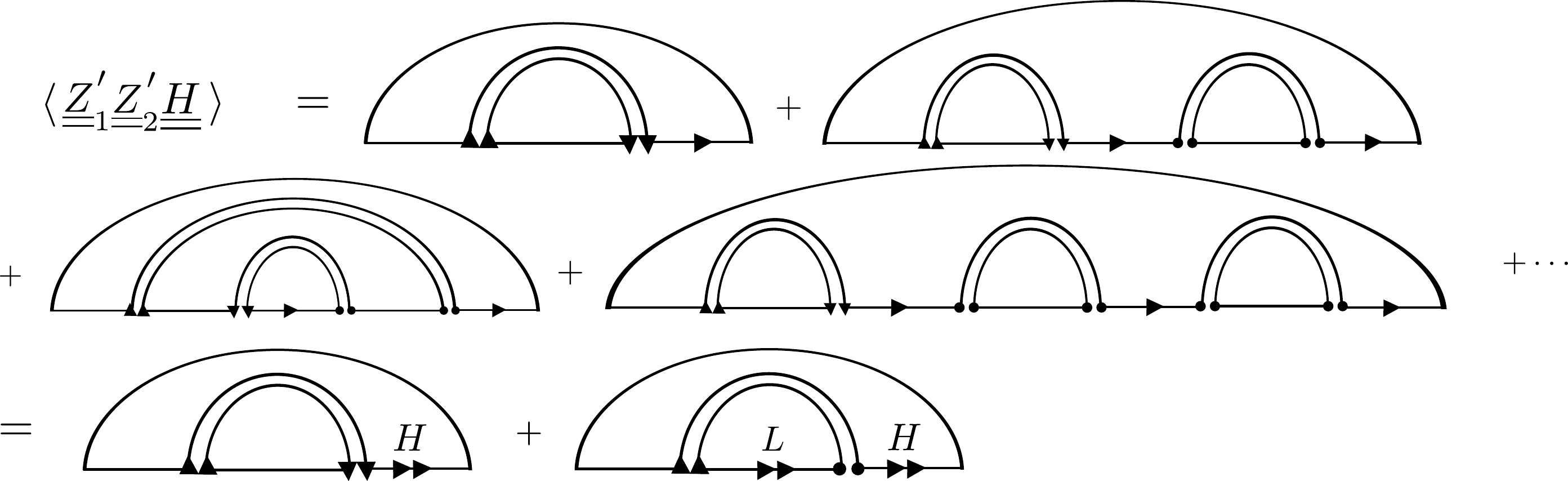}
		\label{fig:traceseries1}
	\end{figure}
	In the second line here, we have arranged the diagrams into two subseries, and resummed those series. The first series involves only diagrams in which $\underline{\underline{Z}}_1'$ and $\underline{\underline{Z}}_2'$ are Wick-paired together. In the second series, they are paired with other matrices. The subseries $\underline{\underline{L}}$ is therefore 
	\begin{figure}[H]
		\centering\includegraphics[width=0.8\linewidth]{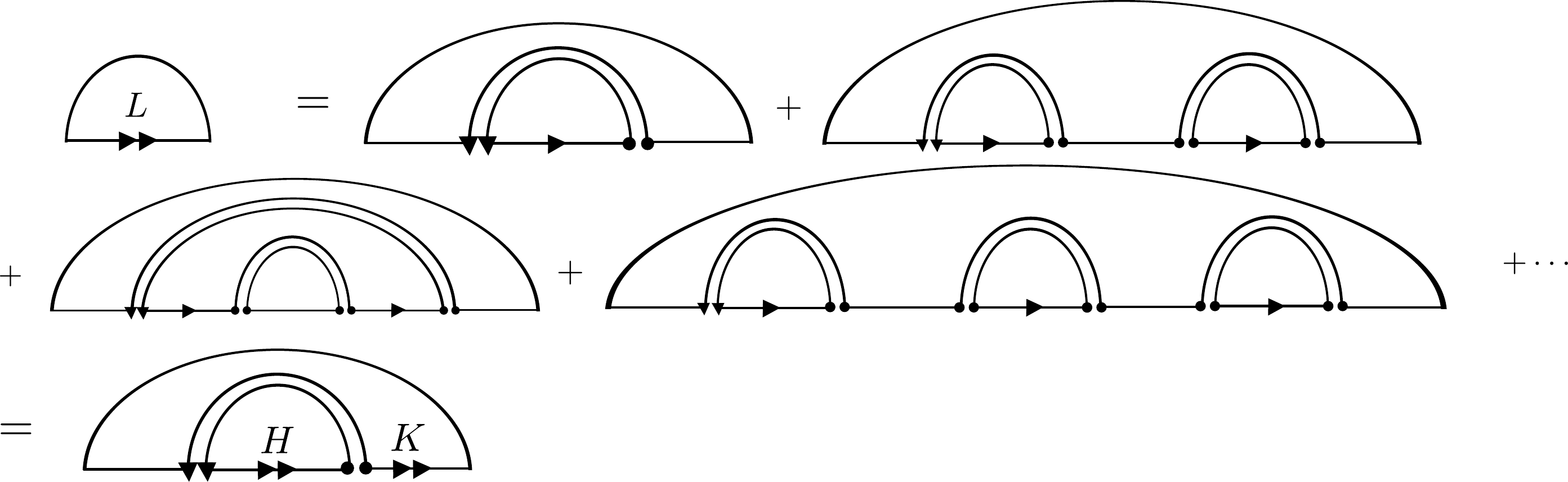}
		\label{fig:Lseries}
	\end{figure}
	Writing this result out algebraically, we have
	\begin{align}
		\langle \underline{\underline{Z}}_1' \underline{\underline{Z}}_2' \underline{\underline{H}} \rangle &=  \left[ \langle \underline{\underline{Z}}_1' \underline{\underline{Z}}_2' \rangle + \langle \underline{\underline{Z}}_1' \underline{\underline{L}}\underline{\underline{Z}}_2 \rangle \right] \langle \underline{\underline{H}}\rangle \nonumber \\
		\underline{\underline{L}} &= \langle \underline{\underline{Z}}_2' \langle \underline{\underline{H}}\rangle \underline{\underline{Z}}_1 \rangle \langle \underline{\underline{K}}\rangle . \label{firstsimult}
	\end{align}
	One notes that, like $\langle \underline{\underline{K}}\rangle$, the blocks of $\underline{\underline{L}}$ are each proportional to the identity matrix $\underline{\underline{\id}}_n$. The right-hand side of the first of these equations contains the quantity that we desire in the $(1,1)$ block of $\langle \underline{\underline{Z}}_1' \underline{\underline{Z}}_2' \rangle \langle \underline{\underline{H}}\rangle$. Unfortunately, from these equations alone, we are unable to solve for $N^{-1} \mathrm{Tr} \left(\underline{\underline{\Sigma}}^T_{XY} \underline{\underline{C}} \right)$ in terms of only empirical quantities, since the right-hand side of Eq.~(\ref{firstsimult}) contains other quantities such as $N^{-1} \mathrm{Tr} \left(\underline{\underline{\Sigma}}_{XY}\, \underline{\underline{C}} \right)$ and $N^{-1} \mathrm{Tr} \left(\underline{\underline{\Sigma}}_{X}\, \underline{\underline{C}} \right)$. Because there are 16 such quantities in total (all the combinations of $\underline{\underline{\Sigma}}_{X}$, $\underline{\underline{\Sigma}}_{XY}$, $\underline{\underline{\Sigma}}_{XY}^T$ and $\underline{\underline{\Sigma}}_{Y}$ with $\underline{\underline{A}}$, $\underline{\underline{B}}$, $\underline{\underline{C}}$ and $\underline{\underline{D}}$), we should therefore seek to generate 16 simultaneous equations that equate expressions involving these quantities with those available to us empirically. We therefore compute, in addition to $\langle \underline{\underline{Z}}_1' \underline{\underline{Z}}_2' \underline{\underline{H}}\rangle$, expressions for $\langle \underline{\underline{Z}}_1' \underline{\underline{Z}}_2 \underline{\underline{H}}\rangle$, $\langle \underline{\underline{Z}}_1 \underline{\underline{Z}}_2' \underline{\underline{H}}\rangle$ and $\langle \underline{\underline{Z}}_1 \underline{\underline{Z}}_2 \underline{\underline{H}}\rangle$ using diagrammatic series as above. We obtain 
	\begin{figure}[H]
		\centering\includegraphics[width=1\linewidth]{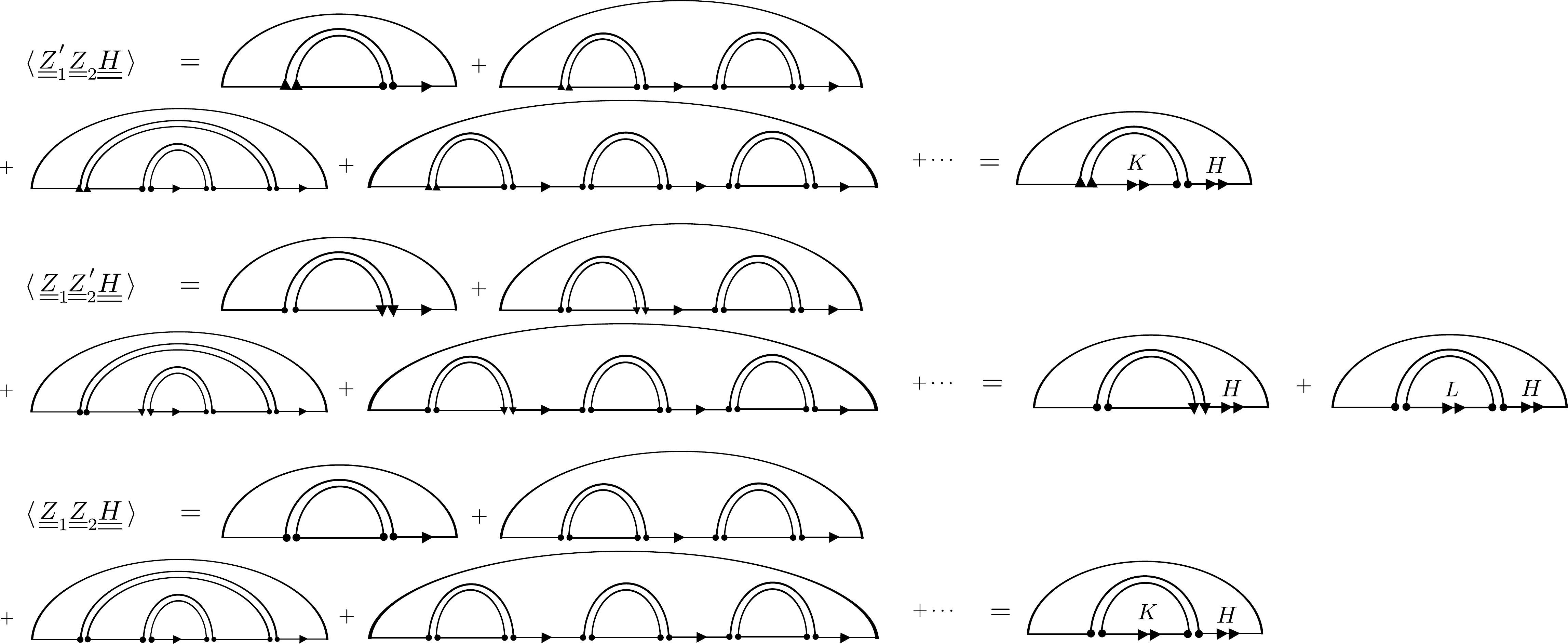}
		\label{fig:traceseries234}
	\end{figure}
	Algebraically, these results can be written as
	\begin{align}
		\langle \underline{\underline{Z}}_1' \underline{\underline{Z}}_2 \underline{\underline{H}} \rangle &=   \langle \underline{\underline{Z}}_1' \langle \underline{\underline{K}}\rangle \underline{\underline{Z}}_2 \rangle  \langle \underline{\underline{H}} \rangle  \nonumber \\
		\langle \underline{\underline{Z}}_1 \underline{\underline{Z}}_2' \underline{\underline{H}} \rangle &=  \left[ \langle \underline{\underline{Z}}_1 \underline{\underline{Z}}_2' \rangle + \langle \underline{\underline{Z}}_1 \underline{\underline{L}}\,\underline{\underline{Z}}_2 \rangle \right] \langle \underline{\underline{H}}\rangle \nonumber \\
		\langle \underline{\underline{Z}}_1 \underline{\underline{Z}}_2 \underline{\underline{H}} \rangle &=   \langle \underline{\underline{Z}}_1 \langle \underline{\underline{K}} \rangle \underline{\underline{Z}}_2 \rangle  \langle \underline{\underline{H}} \rangle . \label{simultnonherm}
	\end{align}
	By taking block-wise traces of the left- and right-hand sides of these equations and Eq.~(\ref{firstsimult}), and recalling that $(nN)^{-1}\mathrm{Tr}(\underline{\underline{X}}\,\underline{\underline{Y}}^T \underline{\underline{C}}) \approx \langle (nN)^{-1}\mathrm{Tr}(\underline{\underline{X}}\,\underline{\underline{Y}}^T \underline{\underline{C}})\rangle$ and so on for large $N$, we are thus able to solve the resulting 16 simultaneous equations to find $N^{-1}\mathrm{Tr}(\underline{\underline{\Sigma}}^T_{XY} \underline{\underline{C}})$ in terms of quantities like $(nN)^{-1}\mathrm{Tr}\left(\underline{\underline{Y}}\underline{\underline{X}}^T \underline{\underline{C}}\right)$ and $(nN)^{-1}\mathrm{Tr}\left(\underline{\underline{X}}\,\underline{\underline{X}}^T\underline{\underline{A}}\right)$, which are all available from data alone. For the sake of brevity, we introduce the shorthands
	\begin{align}
		C_{YX^T} \equiv \frac{1}{nN} \mathrm{Tr}\left( \underline{\underline{Y}}\underline{\underline{X}}^T \underline{\underline{C}}\right), \hspace{1cm} C_{\Sigma_{XY}^T} \equiv \frac{1}{N} \mathrm{Tr}\left( \underline{\underline{\Sigma}} _{XY}^T\underline{\underline{C}}\right) ,
	\end{align}
	and so on for the other 30 quantities. The set of 16 simultaneous equations that we must solve can therefore be written
	\begin{align}
		\begin{bmatrix}
			C_{YX^T} & D_{YX^T} \\
			A_{XY^T} & B_{XY^T}
		\end{bmatrix} &= 
		\begin{bmatrix}
			C_{\Sigma_{XY}^T} + C_L A_{\Sigma_{XY}^T} + D_L C_{\Sigma_{Y}} & D_{\Sigma_{XY}^T} + C_L B_{\Sigma_{XY}^T} + D_L D_{\Sigma_{Y}} \\
			A_{\Sigma_{XY}} + A_L A_{\Sigma_{X}} + B_L C_{\Sigma_{XY}} & B_{\Sigma_{XY}} + A_L B_{\Sigma_{X}} + B_L D_{\Sigma_{XY}}
		\end{bmatrix},\nonumber \\
		\begin{bmatrix}
			C_{YY^T} & D_{YY^T} \\
			A_{XX^T} & B_{XX^T}
		\end{bmatrix} &= \begin{bmatrix}
			C_K A_{\Sigma_{XY}^T} + D_K C_{\Sigma_{Y}} & C_K B_{\Sigma_{XY}^T} + D_K D_{\Sigma_{Y}} \\
			A_K A_{\Sigma_{X}} + B_K C_{\Sigma_{XY}} &  A_K B_{\Sigma_{X}} + B_K D_{\Sigma_{XY}}
		\end{bmatrix},\nonumber \\
		\begin{bmatrix}
			C_{XX^T} & D_{XX^T} \\
			A_{YY^T} & B_{YY^T}
		\end{bmatrix} &= \begin{bmatrix}
			C_{\Sigma_{X}} + C_L A_{\Sigma_{X}} + D_L C_{\Sigma_{XY}} & D_{\Sigma_{X}} + C_L B_{\Sigma_{X}} + D_L D_{\Sigma_{XY}} \\
			A_{\Sigma_{Y}} + A_L A_{\Sigma_{XY}^T} + B_L C_{\Sigma_{Y}} & B_{\Sigma_{Y}} + A_L B_{\Sigma_{XY}^T} + B_L D_{\Sigma_{Y}}
		\end{bmatrix},\nonumber \\
		\begin{bmatrix}
			C_{XY^T} & D_{XY^T} \\
			A_{YX^T} & B_{YX^T}
		\end{bmatrix} &= \begin{bmatrix}
			C_K A_{\Sigma_{X}} + D_K C_{\Sigma_{XY}} &  C_K B_{\Sigma_{X}} + D_K D_{\Sigma_{XY}} \\
			A_K A_{\Sigma_{XY}^T} + B_K C_{\Sigma_{Y}} &  A_K B_{\Sigma_{XY}^T} + B_K D_{\Sigma_{Y}}
		\end{bmatrix},  \label{simult}      
	\end{align}   
	where $A_L$, $B_L$, $C_L$, $D_L$, $A_K$, $B_K$, $C_K$, and $D_K$ can also be written in terms of quantities like $C_{\Sigma_{Y}}$ and $B_{\Sigma_{XY}^T}$ 
	\begin{align}
		\begin{bmatrix}
			A_K & B_K \\
			C_K & D_K
		\end{bmatrix} &= \begin{bmatrix}
			1- \gamma B_{\Sigma_{XY}^T} & - \gamma A_{\Sigma_{X}} \\
			- \gamma D_{\Sigma_{Y}} & 1- \gamma C_{\Sigma_{XY}}
		\end{bmatrix}^{-1}\nonumber \\
		\begin{bmatrix}
			A_L & B_L \\
			C_L & D_L
		\end{bmatrix} &= \gamma \begin{bmatrix}
			B_{\Sigma_Y} & A_{\Sigma_{XY}} \\
			D_{\Sigma_{XY}^T} & C_{\Sigma_X}
		\end{bmatrix} \begin{bmatrix}
			1- \gamma B_{\Sigma_{XY}^T} & - \gamma A_{\Sigma_{X}} \\
			- \gamma D_{\Sigma_{Y}} & 1- \gamma C_{\Sigma_{XY}}
		\end{bmatrix}^{-1}
	\end{align}
	Inverting these equations, one finally arrives at
	\begin{align}
		& C_{\Sigma_{XY}^T}\equiv\frac{1}{N} \mathrm{Tr}\left( \underline{\underline{\Sigma}}_{XY}^T \underline{\underline{C}}\right) = C_{YX^T} \nonumber \\
		&- \frac{\gamma\left\{D_{YX^T} \left[ A_{YX^T} \left(1 + \gamma C_{XY^T} \right) - \gamma A_{XX^T}C_{YY^T}\right] + C_{XX^T} \left[C_{YY^T} \left( 1 + \gamma B_{YX^T}\right) - \gamma A_{YX^T} D_{YY^T}\right]\right\}}{\left( 1 + \gamma C_{XY^T}\right)\left( 1 + \gamma B_{YX^T}\right) - \gamma^2 A_{XX^T}D_{YY^T}}, \label{traceexpression}
	\end{align}
	We have thus succeeded in writing the quantity $\frac{1}{N} \mathrm{Tr}\left( \underline{\underline{\Sigma}}_{XY}^T \underline{\underline{C}}\right)$, which contains information about the population covariance matrix, in terms only of quantities available from empirical sampled data. We emphasise that this result is valid only in the limit $N \to \infty$. Corrections to this result are of the order $1/N$ (see Section \ref{section:corrections}).
	
	We note that the analogous result for $\frac{1}{N} \mathrm{Tr}\left( \underline{\underline{\Sigma}}_{XY}^T \underline{\underline{B}}\right)$, again obtained from solving Eq.~(\ref{simult}), has relevance for the singular-value cleaning algorithm, as we discuss in Section \ref{section:svd} below.
	
	\subsection{Final expression for the optimal rotationally invariant estimator}\label{section:finalcleaningmethod}
	All that remains now is to differentiate the expression in Eq.~(\ref{traceexpression}), insert it into Eq.~(\ref{ratio_cleaning}) and combine this result with Eqs.~(\ref{shrunken_eigenvalues}) and (\ref{rie_def}) to obtain the best rotationally invariant estimate of $\underline{\underline{\Sigma}}_{XY}$. First, it is helpful to note again the expressions
	\begin{align}
		\underline{\underline{A}}&= -i \eta \left[ \eta^2 \underline{\underline{\id}} + \left(z \underline{\underline{\id}} - n^{-1}\underline{\underline{X}} \underline{\underline{Y}}^T \right)\left(z^\star \underline{\underline{\id}} - n^{-1}\underline{\underline{Y}} \underline{\underline{X}}^T\right) \right]^{-1} , \nonumber \\
		\underline{\underline{B}} &= \left(z \underline{\underline{\id}} - n^{-1}\underline{\underline{X}} \underline{\underline{Y}}^T\right) \left[ \eta^2 \underline{\underline{\id}} + \left(z^\star\underline{\underline{\id}} - n^{-1}\underline{\underline{Y}} \underline{\underline{X}}^T \right)\left(z\underline{\underline{\id}} - n^{-1}\underline{\underline{X}} \underline{\underline{Y}}^T\right) \right]^{-1}, \nonumber \\
		\underline{\underline{C}} &= \left(z^\star \underline{\underline{\id}} - n^{-1}\underline{\underline{Y}} \underline{\underline{X}}^T\right) \left[ \eta^2 \underline{\underline{\id}} + \left(z \underline{\underline{\id}} - n^{-1}\underline{\underline{X}} \underline{\underline{Y}}^T \right)\left(z^\star \underline{\underline{\id}} - n^{-1}\underline{\underline{Y}} \underline{\underline{X}}^T\right) \right]^{-1} , \nonumber \\
		\underline{\underline{D}}&=-i\eta \left[ \eta^2 \underline{\underline{\id}} + \left(z^\star\underline{\underline{\id}} - n^{-1}\underline{\underline{Y}} \underline{\underline{X}}^T \right)\left(z \underline{\underline{\id}} - n^{-1}\underline{\underline{X}} \underline{\underline{Y}}^T\right) \right]^{-1}. 
	\end{align}
	The relevant derivatives of these matrices are
	\begin{align}
		\partial_{z^\star} \underline{\underline{A}} &= - \underline{\underline{B}} \underline{\underline{A}}, \nonumber \\
		\partial_{z^\star} \underline{\underline{B}} &= - \underline{\underline{B}} \underline{\underline{B}}, \nonumber \\
		\partial_{z^\star} \underline{\underline{C}} &= - \underline{\underline{D}} \underline{\underline{A}}, \nonumber \\
		\partial_{z^\star} \underline{\underline{D}} &= - \underline{\underline{D}} \underline{\underline{B}}.
	\end{align}
	We therefore have
	\begin{align}
		\Lambda_\nu = 
		\partial_{z^\star} \left[ \frac{1}{N} \mathrm{Tr}\left( \underline{\underline{\Sigma}}_{XY}^T \underline{\underline{C}}\right) \right] \bigg\vert_{z = \lambda_\nu}= C'_{YX^T} - \gamma\,\frac{\mathcal N'\,\mathcal D - \mathcal N\,\mathcal D'}{\mathcal D^2}\bigg\vert_{z = \lambda_\nu}  , \label{shrunken1}
	\end{align}
	with
	\begin{align}
		\mathcal N &= D_{YX^T}\,\alpha + C_{XX^T}\,\beta,\\
		\alpha &= A_{YX^T}(1+\gamma C_{XY^T}) - \gamma A_{XX^T}C_{YY^T},\\
		\beta &= C_{YY^T}(1+\gamma B_{YX^T}) - \gamma A_{YX^T}D_{YY^T},\\
		\mathcal D &= (1+\gamma C_{XY^T})(1+\gamma B_{YX^T}) - \gamma^2 A_{XX^T}D_{YY^T}, \nonumber \\
		\mathcal N' &= D'_{YX^T}\,\alpha + D_{YX^T}\,\alpha' + C'_{XX^T}\,\beta + C_{XX^T}\,\beta',\\[2pt]
		\alpha' &= A'_{YX^T}(1+\gamma C_{XY^T}) + \gamma A_{YX^T}C'_{XY^T} - \gamma\big(A'_{XX^T}C_{YY^T} + A_{XX^T}C'_{YY^T}\big),\\[2pt]
		\beta' &= C'_{YY^T}(1+\gamma B_{YX^T}) + \gamma C_{YY^T}B'_{YX^T} - \gamma\big(A'_{YX^T}D_{YY^T} + A_{YX^T}D'_{YY^T}\big),\\[2pt]
		\mathcal D' &= \gamma C'_{XY^T}(1+\gamma B_{YX^T}) + \gamma(1+\gamma C_{XY^T})B'_{YX^T} - \gamma^2\big(A'_{XX^T}D_{YY^T} + A_{XX^T}D'_{YY^T}\big).
	\end{align}
	The above expression for $ \underline{\Lambda}$ is then inserted into the following to obtain the optimally shrunken eigenvalues
	\begin{align}
		\xi_\nu &=\left[\left( \underline{\underline{Q}}^{(ww)} \right)^{-1}  \underline{\Lambda}\right]_\nu, \nonumber \\
		Q^{(ww)}_{\nu \mu} &= \left((\underline{w}_l^{(\nu)})^T \underline{w}_l^{(\mu)}\right)\left((\underline{w}_r^{(\nu)})^T \underline{w}_r^{(\mu)}\right).\label{shrunken2}
	\end{align}
	Finally, the shrunken eigenvalues $\xi_\nu$ are inserted into the following spectral decomposition to obtain the best rotationally invariant estimator   
	\begin{align}
		\underline{\underline{\Sigma}}^{(\mathrm{RIE})}_{XY} = \sum_{\nu} \xi_\nu \underline{w}_r^{(\nu)} (\underline{w}_l^{(\nu)})^T .
	\end{align}
	
	\subsection{Fluctuations of shrunken eigenvalues and self-averaging}\label{section:corrections}
	The cleaning procedure outlined above relies on the objects $\Lambda_\nu$ being self-averaging. That is, we require their fluctuations to vanish as $N \to \infty$. We briefly show here that the fluctuations about the ensemble average of the shrunken eigenvalues go as $1/N$. This finding once again follows from diagrammatic considerations. We thus see that the cleaning procedure (which uses objects only available from data), ought to approach the optimum rotationally invariant estimator for large $N$. 
	
	We remark that while the cleaning procedure approaches the optimal RIE with certainty as $N \to \infty$, this does not mean that the ground truth is reached as $N \to \infty$ if $\gamma$ is held constant. Although the cleaning method in general can reduce the Frobenius distance of the sample covariance matrix from the ground truth dramatically (see Section \ref{section:examples}), one still requires $\gamma \to 0$ for the ground truth to be reached. 
	
	To understand how close the shrunken eigenvalues produced by the formula in Eqs.~(\ref{shrunken1}) and (\ref{shrunken2}) are to those produced using the ground truth [i.e. using Eqs.~(\ref{shrunken_eigenvalues}) and (\ref{xi_ingredients}) directly], we study the variance of $C_{\Sigma_{XY}^T}$ [see Eq.~(\ref{traceexpression})]. Since we expect the fluctuations of this object to be small, one can access them by studying the fluctuations of the objects $C_{XY^T}$, etc. These fluctuations can be understood by studying the following connected averages
	\begin{align}
		\left\langle \frac{1}{N^2}\sum_{ij}\left(\underline{\underline{Z}}_1 \underline{\underline{Z}}_2 \underline{\underline{H}}\right)_{ii}^{ab}\left(\underline{\underline{Z}}_1 \underline{\underline{Z}}_2 \underline{\underline{H}}\right)_{jj}^{cd}\right\rangle_C \equiv&  \left\langle \frac{1}{N^2}\sum_{ij}\left(\underline{\underline{Z}}_1 \underline{\underline{Z}}_2 \underline{\underline{H}}\right)_{ii}^{ab}\left(\underline{\underline{Z}}_1 \underline{\underline{Z}}_2 \underline{\underline{H}}\right)_{jj}^{cd}\right\rangle \nonumber \\
		&\hspace{1cm}- \left\langle \frac{1}{N}\sum_{i}\left(\underline{\underline{Z}}_1 \underline{\underline{Z}}_2 \underline{\underline{H}}\right)_{ii}^{ab} \right\rangle \left\langle \frac{1}{N} \sum_j \left(\underline{\underline{Z}}_1 \underline{\underline{Z}}_2 \underline{\underline{H}}\right)_{jj}^{cd}\right\rangle.
	\end{align}
	Correlators like this can be evaluated using so-called \textit{ladder diagrams}. All separable diagrams vanish and one is left only with a series of \textit{connected} diagrams of the type in Refs. \cite{brezin1994correlation, baron2025classes}. In this case, the remaining diagrams scale as $N^{-2}$, just as they do for the GOE and GUE 2-point Green's functions. 
	
\begin{figure}[H]
		\centering\includegraphics[width=0.45\linewidth]{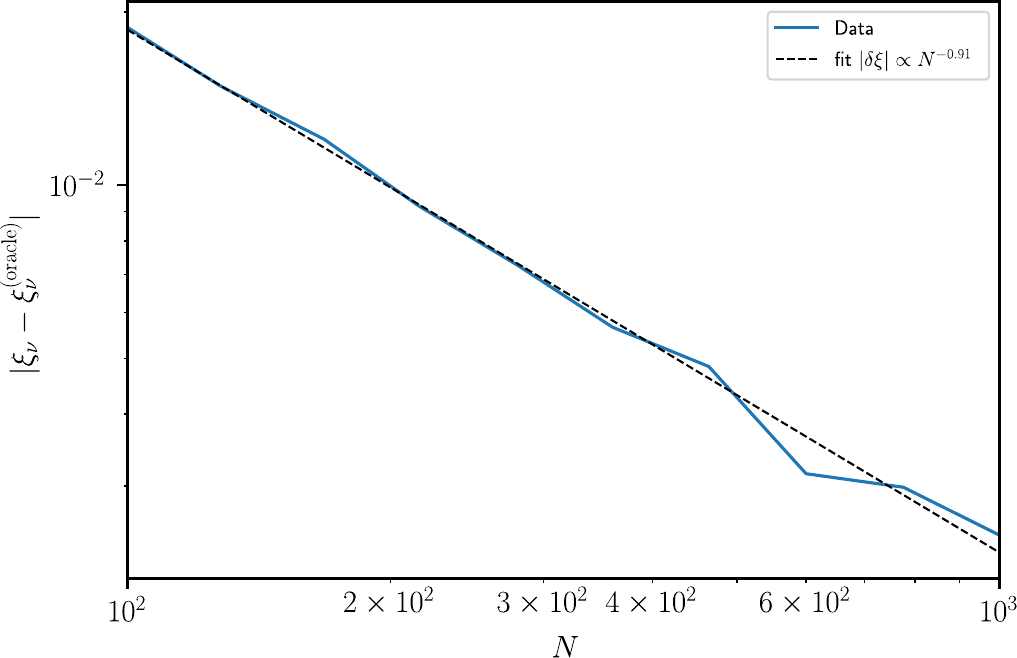}
		\caption{Average distance of the shrunken eigenvalues from their oracle counterparts (computed using the ground truth). Here, we use the same ground-truth covariance matrix as in Figs. \ref{fig:twoblobsevalues} and \ref{fig:twoblobserror}, and the regulariser is determined using the procedure detailed in Section \ref{section:regulariser}. The best-fit line is $\propto N^{-0.91}$. }
		\label{fig:evalueerrorvsN}
	\end{figure}

	For this reason, we expect the average distance of $\xi_\nu$ [the shrunken eigenvalue computed using Eqs.~(\ref{shrunken1}) and (\ref{shrunken2})] from that using the ground truth $\xi_\nu^\mathrm{(oracle)}$ [i.e. using Eqs.~(\ref{shrunken_eigenvalues}) and (\ref{xi_ingredients}) directly] to go as $1/N$. This is verified in Fig. \ref{fig:evalueerrorvsN}. We recognise that this simple picture may not extend to eigenvalues outside the centre of the bulk spectrum, hence the slight discrepancy of the exponent in the figure below.
	
	\section{Recovering other cleaning formulae from the diagrammatic approach}\label{section:alt_methods}
	Here, we discuss two existing approaches for cleaning asymmetric covariance matrices. One uses the method by Ledoit, Wolf and P\'ech\'e (LWP) \cite{ledoit2011eigenvectors, ledoit2012nonlinear, ledoit2015spectrum} for cleaning symmetric covariance matrices, and the other uses the singular-value shrinkage method by Benaych-Georges, Bouchaud and Potters (BGBP) and are discussed in Ref. \cite{benaych2023optimal}. 
	
	Both of these methods produce rotationally invariant estimators, as does ours, but each is rotationally invariant in a different sense. While our method preserves the eigenvectors of the asymmetric sample covariance matrix, the method of BGBP preserves its singular vectors, and that of LWP preserves the eigenvectors of a larger symmetric covariance matrix. In Section \ref{section:examples}, we demonstrate that our method provides a better estimate of the ground truth asymmetric covariance matrix, owing to this fact. 
	
	In this section, we discuss these two alternative methods, and we show how they can be derived from the same diagrammatic series that were used in Section \ref{section:diagrams} [more specifically, Eqs.~(\ref{simult})]. This serves to demonstrate the power and flexibility of the diagrammatic approach, as well as to verify our results. 
	
	\subsection{Ledoit-Wolf-P\'ech\'e cleaning method for Hermitian matrices}\label{section:hermitian_method}
	Perhaps the most natural way \textit{a priori} to obtain a rotationally invariant estimate of the ground-truth covariance matrix $n^{-1} \langle \underline{\underline{X}}\underline{\underline{Y}}^T\rangle$, and certainly the simplest/easiest way algebraically, is to construct a larger $2N \times 2N$ sample covariance matrix of which the corresponding sample covariance matrix is a submatrix. More specifically, we construct
	\begin{align}
		\underline{\underline{S}} = \begin{bmatrix}
			n^{-1}\underline{\underline{X}}\underline{\underline{X}}^T & n^{-1}\underline{\underline{X}}\underline{\underline{Y}}^T \\
			n^{-1}\underline{\underline{Y}}\underline{\underline{X}}^T & n^{-1}\underline{\underline{Y}}\underline{\underline{Y}}^T
		\end{bmatrix}
	\end{align}
	We refer to this as the joint sample covariance matrix. The best rotationally invariant estimator (RIE) of the population joint covariance matrix is defined as the matrix $\underline{\underline{S}}^{(\mathrm{RIE})}$ (which we note is symmetric) with the same eigenvectors as the sample covariance matrix but with eigenvalues that are chosen so as to minimise the Frobenius distance between $\underline{\underline{S}}^{(\mathrm{RIE})}$ and the true population joint covariance matrix $\langle \underline{\underline{S}} \rangle$. In finding the optimal RIE, we follow \cite{bun2016rotational, bun2017cleaning}. More precisely, we write
	\begin{align}
		\underline{\underline{S}}^{(\mathrm{RIE})} = \sum_{\nu} \xi_\nu \underline{w}^{(\nu)} (\underline{w}^{(\nu)})^T .
	\end{align}
	Here, $\underline{w}^{(\nu)}$ are the eigenvectors of the sample joint covariance matrix. The `optimally shrunken' $\xi_\nu$ minimise the Frobenius norm
	\begin{align}
		\vert \vert \underline{\underline{S}}^{(\mathrm{RIE})} - \langle \underline{\underline{S}} \rangle \vert \vert^2 &= \mathrm{Tr}\left[ \left(\underline{\underline{S}}^{(\mathrm{RIE})} - \langle \underline{\underline{S}} \rangle\right) \left(\underline{\underline{S}}^{(\mathrm{RIE})} - \langle \underline{\underline{S}} \rangle\right)^T \right] = \mathrm{Tr}\left[ \left(\underline{\underline{S}}^{(\mathrm{RIE})} - \langle \underline{\underline{S}}\rangle\right)^2\right] \nonumber \\
		&= \sum_\nu \left(\xi_\nu^2 + (\omega_\nu)^2 \right) - 2 \sum_{\nu \mu} \xi_\nu\omega_\mu  [(\underline{w}^{(\nu)})^T \underline{v}^{(\mu)}]^2 , \label{frobenius}
	\end{align}
	where $\omega_\nu$ are the eigenvalues of the ground truth joint covariance matrix $\langle \underline{\underline{S}} \rangle$. The optimally shrunken eigenvalues of the joint matrix are therefore 
	\begin{align}
		\xi_\nu = \sum_{ \mu} \omega_\mu [ (\underline{w}^{(\nu)})^T \underline{v}^{(\mu)}]^2 .
	\end{align}
	We once again exploit the resolvent so that we can use random matrix theory to obtain the shrunken eigenvalues. Specifically, we write
	\begin{align}
		\xi_\nu = \lim_{\epsilon\to 0}\frac{\mathrm{Im} (2N)^{-1}\sum_\mu \omega_\mu \, (\underline{v}^{(\mu)})^T \underline{\underline{G}}(\lambda_\nu-i\epsilon) \underline{v}^{(\mu)} }{\mathrm{Im}  (2N)^{-1}\mathrm{Tr}\underline{\underline{G}}(\lambda_\nu-i\epsilon) } ,
	\end{align}
	where here $\lambda_\nu$ are the eigenvalues of the sample joint covariance matrix and we use the resolvent
	\begin{align}
		\underline{\underline{G}}(z) = \left[z \underline{\underline{\id}}_N -  \underline{\underline{S}} \right]^{-1}.
	\end{align}
	Using free probability arguments or generalised Mar\v{c}enko-Pastur relations, one finds that \cite{bun2016rotational, bun2017cleaning,bun2018optimal, ledoit2011eigenvectors, ledoit2012nonlinear, ledoit2015spectrum}
	\begin{align}
		\frac{1}{N} \sum_\mu \omega_\mu \, (\underline{v}^{(\mu)})^T \underline{\underline{G}}(z_\nu) \underline{v}^{(\mu)}  = \frac{1}{\gamma_S} \left[1 - \frac{1}{1 - \gamma_S + \gamma_S z_\nu G(z_\nu)} \right] . \label{ctraceherm}
	\end{align}
	where $\gamma_S = 2N/n$ and $z_\nu = \lambda_\nu - i \eta$. Finally, taking the imaginary part of this expression, we arrive at an expression for the optimally shrunk eigenvalues in terms of quantities that are all obtainable from the empirical covariance matrix
	\begin{align}
		\xi_\nu = \frac{\lambda_\nu}{\vert 1 - \gamma + \gamma z_\nu G(z_\nu) \vert^2} .
	\end{align}
	We now show that the formula for the asymmetric covariance matrix that we derived in Eq.~(\ref{traceexpression}) reduces to Eq.~(\ref{ctraceherm}). For vanishing $\eta$, away from any eigenvalues of the sample covariance matrix (which are all real), we make  the substitutions $\underline{\underline{X}} \to \underline{\underline{S}}$, $\underline{\underline{Y}} \to \underline{\underline{S}}$, and $N \to 2N$ in Eq.~(\ref{traceexpression}) and find
	\begin{align}
		&\frac{1}{N} \mathrm{Tr}\left( \langle \underline{\underline{S}}\rangle\underline{\underline{G}}\right)  = \frac{1}{\gamma}\left[1-\frac{1}{1 + \gamma G_{SS^T}} \right].
	\end{align}
	where we have used that $\underline{\underline{C}} \to \underline{\underline{G}}$ and $A(z) = D(z) = O(\eta) \to 0$ when $z$ is away from the real line in this case. Again taking $\eta \to 0$, we also have
	\begin{align}
		G_{SS^T} = \frac{1}{nN} \mathrm{Tr} \left[ \underline{\underline{S}}\underline{\underline{S}}^T \underline{\underline{G}}\right] =  \frac{1}{nN} \mathrm{Tr} \left[ \underline{\underline{S}}\underline{\underline{S}}^T \left( z \underline{\underline{\id}}_N - n^{-1} \underline{\underline{S}}\underline{\underline{S}}^T\right)^{-1}\right] = z G - 1.
	\end{align}
	We thus recover Eq.~(\ref{ctraceherm}).
	
	\subsection{Singular value cleaning method}\label{section:svd}
	Here, we re-derive the method of Benaych-Georges, Bouchaud and Potters (BGBP) \cite{benaych2023optimal}. Instead of considering the eigenvalue decomposition of the matrix $n^{-1}\underline{\underline{X}}\,\underline{\underline{Y}}^T$, as we do in the method discussed in Section \ref{section:nonhermshrinkage} that follows this discussion, we instead consider the singular value decomposition (SVD). As such, for the sake of generality, we assume that $\underline{\underline{X}}$ and $\underline{\underline{Y}}$ have dimensions $N_X\times n$ and $N_Y \times n$ respectively. The SVD of the sample covariance matrix is given by
	\begin{align}
		\underline{\underline{\Sigma}}_{XY}^{(\mathrm{samp})}=\frac{1}{n}\underline{\underline{X}} \,\underline{\underline{Y}}^T = \sum_{\nu}\underline{l}^{(\nu)} s_\nu (\underline{r}^{(\nu)})^T,
	\end{align}
	where $\underline{l}^{(\nu)}$ and $(\underline{r}^{(\nu)})$ are the left-singular and right-singular vectors corresponding to the singular value $s_\nu$ respectively. The singular values and singular vectors can be understood as the square roots of the eigenvalues of the square of the sample covariance matrix and their corresponding eigenvectors, respectively. That is,
	\begin{align}
		\underline{\underline{\Sigma}}_{XY}^{(\mathrm{samp})} (\underline{\underline{\Sigma}}_{XY}^{(\mathrm{samp})})^T \underline{l}^{(\nu)} &= s_\nu^2 \underline{l}^{(\nu)}, \nonumber \\
		(\underline{\underline{\Sigma}}_{XY}^{(\mathrm{samp})})^T \underline{\underline{\Sigma}}_{XY}^{(\mathrm{samp})} \underline{r}^{(\nu)} &= s_\nu^2 \underline{r}^{(\nu)}
	\end{align}
	We note that we follow the convention for normalisation
	\begin{align}
		(\underline{l}^{(\mu)})^T \underline{l}^{(\nu)} = (\underline{r}^{(\mu)})^T \underline{r}^{(\nu)} = \delta_{\mu \nu}.
	\end{align}
	One notes that while our new method applies only to square matrices, the singular-value decomposition method applies also to rectangular matrices. However, we demonstrate (see Section \ref{section:examples}) that the complex eigenvalue shrinkage approach more effectively approximates the ground truth. This owes to the fact that while our method preserves the eigenvectors of asymmetric covariance matrices, the singular-value shrinkage method instead preserves the singular vectors. 
	
	Following the method of BGBP, one performs a similar minimisation to that in Eq.~(\ref{frobenius}) to yield
	\begin{align}
		\sigma_{\nu} = (\underline{l}^{(\nu)})^T \underline{\underline{\Sigma}}_{XY} \underline{r}^{(\nu)}. 
	\end{align}
	To compute the shrunken singular values, one once again exploits the Hermitised resolvent in Eq.~(\ref{hermitisedresolvents}). This time however, we use an alternative version of $\underline{\underline{H}}_0$ such that
	\begin{align}
		\underline{\underline{H}}_0^{-1} &= \begin{bmatrix}
			z\underline{\underline{\id}}_{N_X} &  \underline{\underline{0}} \\
			\underline{\underline{0}} & z \underline{\underline{\id}}_{N_Y} 
		\end{bmatrix} ,
	\end{align}
	so that the blocks of the Hermitised resolevnt are now
	\begin{align}
		\underline{\underline{A}}&= z \left[ z^2 \underline{\underline{\id}} -  n^{-2}\underline{\underline{X}} \underline{\underline{Y}}^T \underline{\underline{Y}} \underline{\underline{X}}^T \right]^{-1} , \nonumber \\
		\underline{\underline{B}} &= n^{-1}\underline{\underline{X}} \underline{\underline{Y}}^T \left[ z^2 \underline{\underline{\id}} - n^{-2}\underline{\underline{Y}} \underline{\underline{X}}^T\underline{\underline{X}} \underline{\underline{Y}}^T \right]^{-1}, \nonumber \\
		\underline{\underline{C}} &=  n^{-1}\underline{\underline{Y}} \underline{\underline{X}}^T \left[z^2 \underline{\underline{\id}} - n^{-2}\underline{\underline{X}} \underline{\underline{Y}}^T \underline{\underline{Y}} \underline{\underline{X}}^T \right]^{-1} , \nonumber \\
		\underline{\underline{D}}&=z \left[z^2 \underline{\underline{\id}} -  n^{-2}\underline{\underline{Y}} \underline{\underline{X}}^T \underline{\underline{X}} \underline{\underline{Y}}^T \right]^{-1}. 
	\end{align}
	Focussing on the blocks $\underline{\underline{A}}$ and $\underline{\underline{B}}$, we see that they have the singular value decompositions
	\begin{align}
		\underline{\underline{A}} = \sum_\nu \underline{l}^{(\nu)}\frac{z}{z^2 - s_\nu^2} (\underline{l}^{(\nu)})^T, \hspace{1cm}\underline{\underline{B}} = \sum_\nu \underline{l}^{(\nu)}\frac{s_\nu}{z^2 - s_\nu^2} (\underline{r}^{(\nu)})^T. 
	\end{align}
	One thus sees that the shrunken singular values that we desire are given by 
	\begin{align}
		\sigma_\nu = \lim_{\eta \to 0} \frac{\mathrm{Im}\left\{N_X^{-1}\mathrm{Tr}[\underline{\underline{B}}(z)\, \underline{\underline{\Sigma}}_{XY}^T]\right\}}{\mathrm{Im}\left\{N_{X}^{-1}\mathrm{Tr}[\underline{\underline{A}}(z)]\right\}} \bigg \vert_{z = s_\nu + i \eta} .\label{shrunken_sv}
	\end{align}
	Just as with the non-Hermitian cleaning method of Section \ref{section:nonhermshrinkage}, we may extract the object $N_x^{-1}\mathrm{Tr}[\underline{\underline{B}}(z)\, \underline{\underline{\Sigma}}_{XY}^T]$ using diagrammatic series. In fact, exactly the same diagrammatic series applies, since all we have changed here is the definition of $\underline{\underline{H}}_0$. As such, we simply solve Eqs.~(\ref{firstsimult}) and (\ref{simultnonherm}) once again to yield
	\begin{align}
		N_X^{-1}\mathrm{Tr}[\underline{\underline{B}}(z)\, \underline{\underline{\Sigma}}_{XY}^T] = \frac{B_{YX^T}(1 + \gamma_Y C_{XY^T}) - \gamma_Y A_{XX^T} D_{YY^T} }{(1 + \gamma_X B_{Y X^T})(1  + \gamma_Y C_{XY^T})  - \gamma_X \gamma_Y A_{XX^T} D_{YY^T} } , \label{svdcleaning}
	\end{align}
	where $\gamma_X = N_X/n$ and $\gamma_Y = N_Y/n$ and the traces are normalised according to the dimension of their arguments (e.g. $B_{YX^T} = (nN_X)^{-1}\mathrm{Tr}[\underline{\underline{B}}(z)\, \underline{\underline{Y}}  \underline{\underline{X}}^T]$ and $C_{XY^T} = (nN_Y)^{-1}\mathrm{Tr}[\underline{\underline{C}}(z)\, \underline{\underline{X}}  \underline{\underline{Y}}^T]$). Combined with Eq.~(\ref{shrunken_sv}) and noting that $\gamma_Y C_{XY^T} = \gamma_X B_{YX^T}$, we see that Eq.~(\ref{svdcleaning}) is exactly the same formula found in Algorithm 1 in Ref. \cite{benaych2023optimal}, albeit in different notation. 
	
	\section{Procedure for estimating the optimal value of the regulariser $\eta$}\label{section:regulariser}
	The cleaning method summarised in Section \ref{section:finalcleaningmethod} is fully general in the sense that we do not have to alter it depending on the nature of the ground truth, for the most part. However, there is one free parameter. This is the regulariser $\eta$. 
	
	The regulariser must take a value that is small enough for the relation in Eq.~(\ref{ratio_cleaning}) to apply, but it must also be large enough that self-averaging occurs for finite $N$. For other cleaning methods, such a trade-off has been used to derive an order of magnitude scaling for $\eta$ in terms of $N$ and $\gamma$. However, we find that it is important to obtain a more precise estimate than a broad order of magnitude, as can be seen from the figures in the next section. We therefore provide a simple method to approximate the optimal value of $\eta$, which should minimise the distance to true oracle eigenvalues in Eq.~(\ref{shrunken_eigenvalues}) of the shrunken eigenvalues provided by the cleaning method in Eq.~(\ref{shrunken2}). 
	
	To summarise, we wish to find a value of $\eta$ that adequately `smears' the delta functions corresponding to the eigenvalues of the sample covariance matrix, yet is small enough not to bias the observables. To this end, we construct an `ersatz' ground truth that has similar spectral properties to the data, and we generate some `ersatz' data from this ground truth. We then find the value of $\eta$ that minimises the distance of the cleaned estimate using the ersatz data to the RIE that one obtains using the ersatz ground truth. The salient spectral properties that we wish the ersatz data to capture are the size of the bulk region of the eigenvalue spectrum of the sample covariance matrix and the number and approximate magnitude of the outlier eigenvalues. This can be achieved by using an ersatz ground truth that has the same diagonal as the actual sample covariance matrix that we wish to clean, as well as a low-rank contribution that captures its outliers. 
	
	\begin{itemize}
		\item Construct the sample covariance matrices $\underline{\underline{\Sigma}}_{X}^\mathrm{(samp)} = n^{-1} \underline{\underline{X}} \underline{\underline{X}}^T$, $\underline{\underline{\Sigma}}_{XY}^\mathrm{(samp)} = n^{-1} \underline{\underline{X}} \underline{\underline{Y}}^T$ and $\underline{\underline{\Sigma}}_{Y}^\mathrm{(samp)} = n^{-1} \underline{\underline{Y}} \, \underline{\underline{Y}}^T$. 
		\item For each of these matrices, compute their eigenvalues, and identify their respective outlier eigenvalues (see below for a suitable criterion).
		\item Construct a set of `ersatz' ground truth matrices: 
		\begin{align}(\underline{\underline{\Sigma}}_{X}^\mathrm{(ers)})_{ij} &= (\underline{\underline{\Sigma}}_{X}^\mathrm{(samp)})_{ii}\delta_{ij} + \sum_{\nu \in \mathrm{outliers}} \lambda^{(X)}_\nu\underline{w}^{(\nu)}_{X}(\underline{w}^{(\nu)}_{X})^T, \nonumber \\ (\underline{\underline{\Sigma}}_{XY}^\mathrm{(ers)})_{ij} &= (\underline{\underline{\Sigma}}_{XY}^\mathrm{(samp)})_{ii}\delta_{ij} + \sum_{\nu \in \mathrm{outliers}} \lambda_\nu\underline{w}^{(\nu)}_{r}(\underline{w}^{(\nu)}_{l})^T,  \nonumber \\
			(\underline{\underline{\Sigma}}_{Y}^\mathrm{(ers)})_{ij} &= (\underline{\underline{\Sigma}}_{Y}^\mathrm{(samp)})_{ii}\delta_{ij} + \sum_{\nu \in \mathrm{outliers}} \lambda^{(Y)}_\nu\underline{w}^{(\nu)}_{Y}(\underline{w}^{(\nu)}_{Y})^T.
		\end{align}
		\item Construct the following matrix and its spectral decomposition $\underline{\underline{\Sigma}}^\mathrm{ers} = \begin{bmatrix}
			\underline{\underline{\Sigma}}_{X}^\mathrm{(ers)} & \underline{\underline{\Sigma}}_{XY}^\mathrm{(ers)} \\
			(\underline{\underline{\Sigma}}_{XY}^\mathrm{(ers)})^T & \underline{\underline{\Sigma}}_{Y}^\mathrm{(ers)}
		\end{bmatrix} \equiv \underline{\underline{V}} \,\underline{\underline{E}} \,\underline{\underline{V}}^T $. If any of the eigenvalues $E_\mu$ are negative, set them to zero.
		\item Using the ersatz ground truth, draw $n$ samples of the vectors $\underline{x}$ and $\underline{y}$ to construct the ersatz data matrices $\underline{\underline{X}}^\mathrm{(ers)}$ and $\underline{\underline{Y}}^\mathrm{(ers)}$. 
		\item Using the cleaning method of Section \ref{section:finalcleaningmethod}, identify the value of $\eta$ that yields the minimal Frobenius distance of the RIE of $\underline{\underline{\Sigma}}_{XY}^\mathrm{(ers)}$ from the ersatz ground truth. 
	\end{itemize}
	
	To identify the outlier eigenvalues, we compute the euclidean distance of each each eigenvalue to its nearest neighbours, writing $d_\nu(k)$ for the distance of of eigenvalue $\lambda_\nu$ to its $k^\mathrm{th}$ neighbour. We then compute $d_\nu(3)$ for each eigenvalue. We consider the 3rd nearest neighbour so that pairs of complex conjugate eigenvalues that are close to the real axis are still treated as outliers. For each outlier, we then find the median $d_\mu(3)$ ($\mu \neq \nu$) of its 10 nearest neighbours and compute the ratio $d_\nu(3)/d_\mathrm{median}(3)$. If we find that $d_\nu(3)/d_\mathrm{median}(3)>3$, then we designate $\lambda_\nu$ an outlier.
	
	We emphasise that this is merely a rudimentary protocol to gain an approximation of the optimal regularisation. More sophisticated routines could certainly be concocted, for instance, by choosing a different value of $\eta$ for each eigenvalue. 
	
	\section{Tests against synthetic data from an Ornstein-Uhlenbeck process}\label{section:examples}
	We now provide some examples of the cleaning method in action. In each case, we demonstrate that the non-Hermitian cleaning method is more successful than the Hermitian cleaning method of Section \ref{section:hermitian_method} and the singular value cleaning method of Section \ref{section:svd}. We also exhibit how the accuracy of the cleaning method depends on the regulariser $\eta$, and we verify that the method of choosing $\eta$ of Section \ref{section:regulariser} is effective.
	
	Specifically, we consider an Ornstein-Uhlenbeck process
	\begin{align}
		\dot x_i = \sum_j J_{ij} x_j + \xi_i(t), \label{ouprocess}
	\end{align}
	where $i = 1, \cdots N$. We imagine that the noise $\xi_i(t)$ is white, but possibly correlated, such that
	\begin{align}
		\left\langle \xi_i(t) \xi_j(t') \right\rangle = Q_{ij} \delta(t-t') ,
	\end{align}
	where $\langle \cdot \rangle_\xi$ indicates an average over the noise. We wish to obtain the best estimate of the time-lagged covariance matrix, which we define as
	\begin{align}
		\Sigma_{ij}(\tau) = \lim_{t \to \infty} \langle x_i(t+\tau) x_j(t) \rangle \rangle_\xi .
	\end{align}
	More precisely, we now suppose that we generate an estimate of $\Sigma_{ij}(\tau)$ from finite time-series data. That is, we have a set of measurements $\{x_i(t_\alpha)\}$ and $\{x_i(t_\alpha + \tau)\}$, where the times $t_\alpha$ (where $\alpha = 1, \cdots, n$) are assumed to be sufficiently well-spaced that $\langle x_i(t_\alpha) x_i(t_{\beta}) \rangle_\xi = 0$ for $\alpha\neq \beta$. The na\"{i}ve estimate of the lagged covariance matrix to which we apply the cleaning method is
	\begin{align}
		\Sigma^{(\mathrm{samp})}_{ij}(\tau) = \frac{1}{n} \sum_{\alpha= 1}^n x_i(t_\alpha + \tau) x_j(t_\alpha).  \label{empirical}
	\end{align}
	Below, we demonstrate the cleaning method for various choices of the matrices $\underline{\underline{J}}$ and $\underline{\underline{B}}$. In each case, we show the eigenvalue spectra of the ground truth $\underline{\underline{\Sigma}}(\tau)$ and the measured $\underline{\underline{\Sigma}}^\mathrm{(samp)}(\tau)$, as well as the optimally shrunken eigenvalues. We also plot the scaled squared Frobenius distance of the various cleaned estimate from the ground truth, showing that the non-Hermitian method of Section \ref{section:finalcleaningmethod} outperforms the Hermitian method of Section \ref{section:hermitian_method} and the singular-value cleaning method of Section \ref{section:svd}. Finally, we demonstrate that the non-Hermitian cleaning method is best-suited to producing estimates of the model parameters $\underline{\underline{J}}$, which can be obtained via
	\begin{align}
		\underline{\underline{J}}_\mathrm{est} = \tau^{-1}\log \left[ \underline{\underline{\Sigma}}^\mathrm{(RIE)}(\tau) [\underline{\underline{\Sigma}}^\mathrm{(RIE)}(0)]^{-1} \right] . \label{jest}
	\end{align}
	
	\subsection{Rank-2 interactions}
\begin{figure}[H]
		\centering\includegraphics[width=0.45\linewidth]{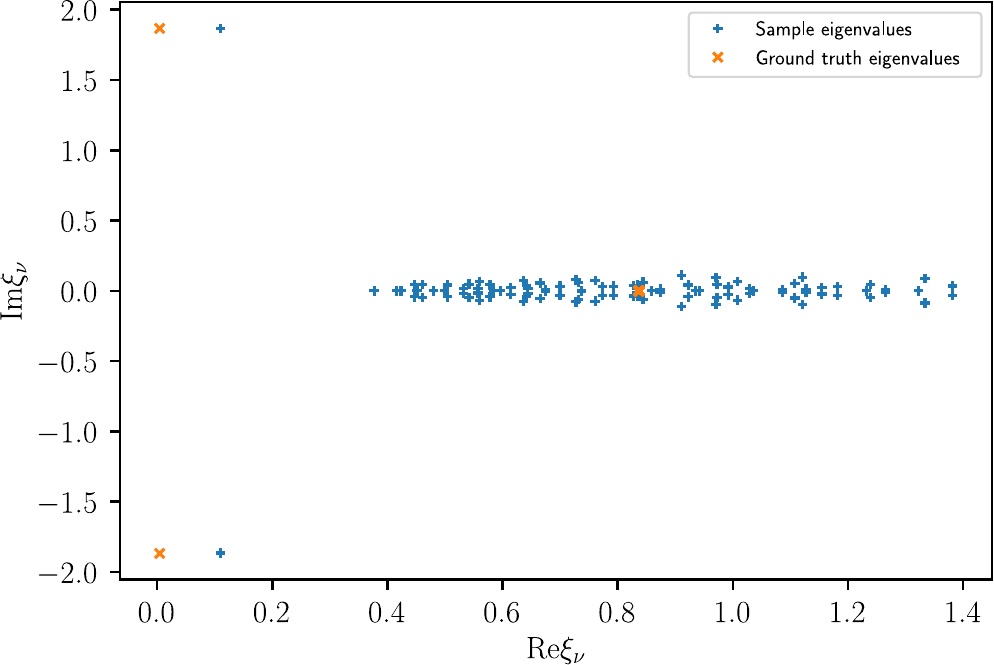}
		\hspace{1cm}\includegraphics[width=0.45\linewidth]{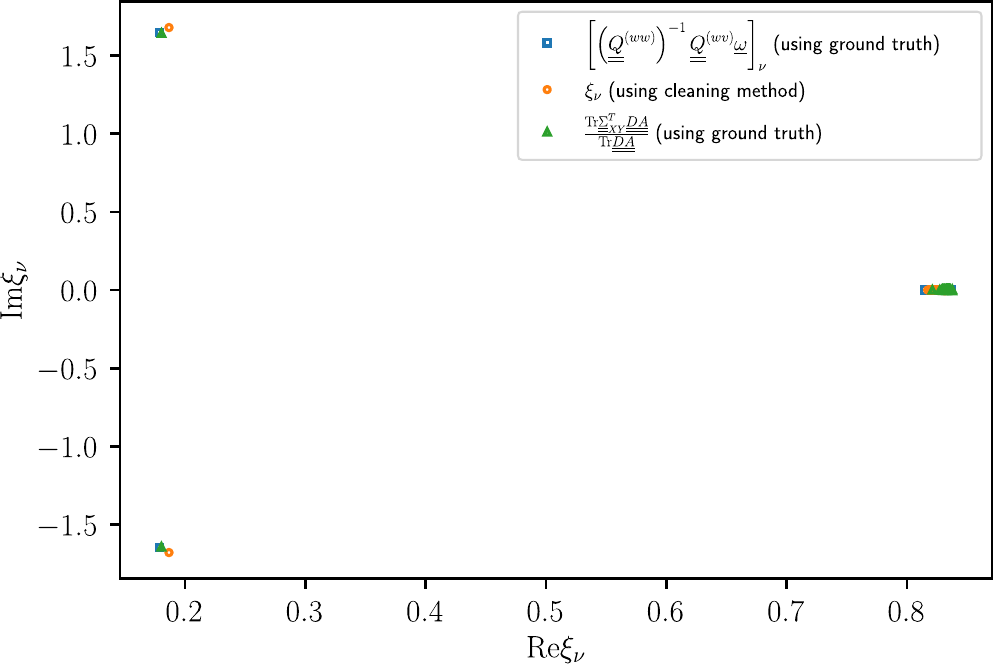}
		\caption{Example lagged covariance matrix cleaning with rank-2 interactions. (Left) Eigenvalue spectra of the ground truth and the sample lagged covariance matrices. (Right) Optimally shrunken eigenvalues. Parameters:  $\gamma = 0.1$, $N = 100$, $r= 1$, $\tau = 0.176$, $T = 1$. The regulariser $\eta$ is determined via the method in Section \ref{section:regulariser}.}
		\label{fig:rank2evalues}
	\end{figure}

	We begin with a simple example first in which the interaction matrix is given by 
	\begin{align}
		\underline{\underline{J}} = - r\underline{\underline{\id}} + \sum_{a,b} \underline{u}^{(a)} M^{ab} (\underline{u}^{(b)})^T, \label{lowrankJ}
	\end{align}
	with 
	\begin{align}
		(\underline{u}^{(1)} )^T &= \frac{1}{\sqrt{N/2}}\left( 1,1,\cdots, 1,0,0, \cdots ,0\right), \nonumber \\
		(\underline{u}^{(2)} )^T &= \frac{1}{\sqrt{N/2}}\left( 0,0,\cdots, 0,1,1, \cdots ,1\right).
	\end{align}
	The noise correlator is given by
	$\underline{\underline{Q}} = 2 T \underline{\underline{\id}}$.  For the matrix $\underline{\underline{M}}$ we use
	\begin{align}
		\underline{\underline{M}} = \begin{bmatrix}
			-2 & 8 \\
			-10 & -3
		\end{bmatrix} 
	\end{align}
	In Fig. \ref{fig:rank2evalues}, we plot in the left-hand panel the eigenvalues of the ground-truth $\underline{\underline{\Sigma}}(\tau)$ and also those of the sample estimate $\underline{\underline{\Sigma}}^\mathrm{(samp)}(\tau)$. We see that the spectrum of the sample covariance matrix has two contributions: a bulk region and two outliers. The bulk region corresponds to the diagonal part of the ground truth, while the outliers are due to the low-rank contribution. 
	
	In the right-hand panel of Fig. \ref{fig:rank2evalues}, we plot the optimally shrunken eigenvalues. As a check of the cleaning formula, we plot three versions of the optimally shrunken eigenvalues. The orange circles are those calculated from the sample data only, using Eq.~(\ref{shrunken2}). The green triangles are calculated using the ground truth, but involve the regulariser $\eta$ [i.e. they are computed using Eq.~(\ref{ratio_cleaning})]. Finally, the blue squares are computed using the ground truth directly via Eq.~(\ref{shrunken_eigenvalues}). Our reason for plotting all three of these is so that we can distinguish errors that arise from the non-zero regulariser $\eta$ from those that arise from fluctuations about the $N \to \infty$ limit (i.e. imperfect self-averaging). We see that, in this simple case, all three more-or-less agree.

\begin{figure}[H]
		\centering\includegraphics[width=0.45\linewidth]{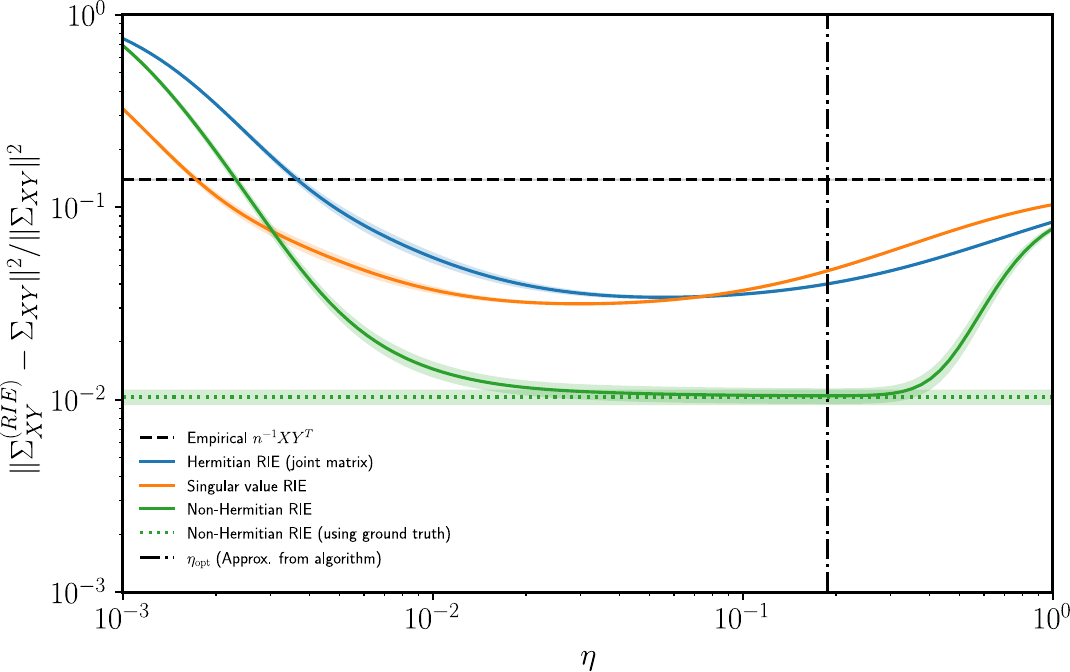}
		\hspace{1cm}\includegraphics[width=0.45\linewidth]{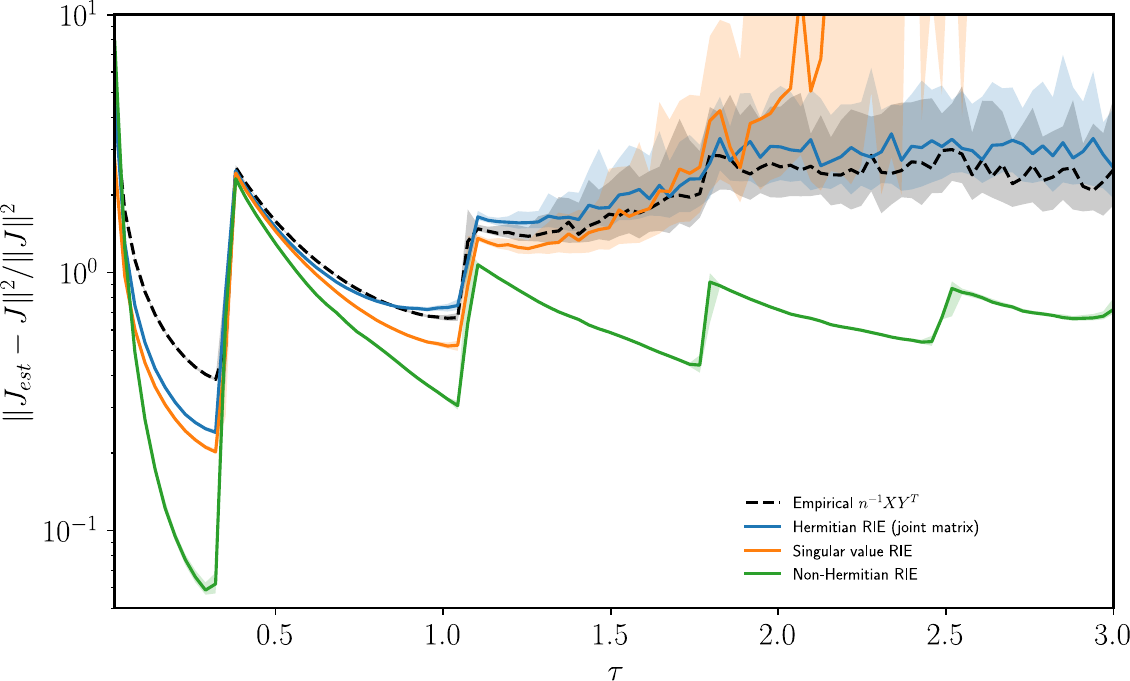}
		\caption{Example lagged covariance matrix cleaning with rank-2 interactions. (Left) Relative error of the RIE lagged covariance matrix vs regulariser $\eta$ for $\tau = 0.176$. (Right) Relative error of the estimate of $\underline{\underline{J}}$ vs time lag $\tau$ with the regulariser $\eta$ is determined via the method in Section \ref{section:regulariser}. Parameters: $\gamma = 0.1$, $N = 100$, $r= 1$, $T = 1$.  }
		\label{fig:rank2error}
	\end{figure}

	In Fig. \ref{fig:rank2error}, in the left-hand panel, we plot the scaled distance of the cleaned estimate $\underline{\underline{\Sigma}}^\mathrm{(RIE)}(\tau)$ from the population covariance matrix $\underline{\underline{\Sigma}}(\tau)$ as a function of the regulariser $\eta$. We see that when the Frobenius distance is minimised, the RIE obtained from sample data alone approaches the optimal RIE obtained using the ground truth, as it should. As was discussed in Section \ref{section:corrections}, the discrepancy scales as $1/N^2$. We see that the non-Hermitian method outperforms the two existing methods.

	\subsection{Rank-4 interactions}\label{section:rank4}
\begin{figure}[H]
		\centering\includegraphics[width=0.45\linewidth]{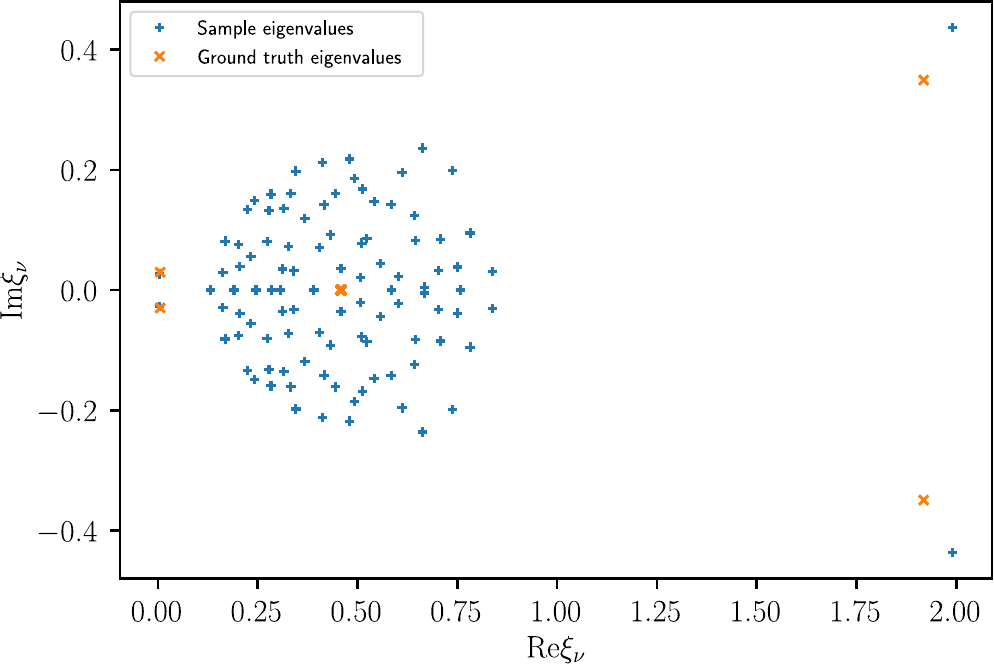}
		\hspace{1cm}\includegraphics[width=0.45\linewidth]{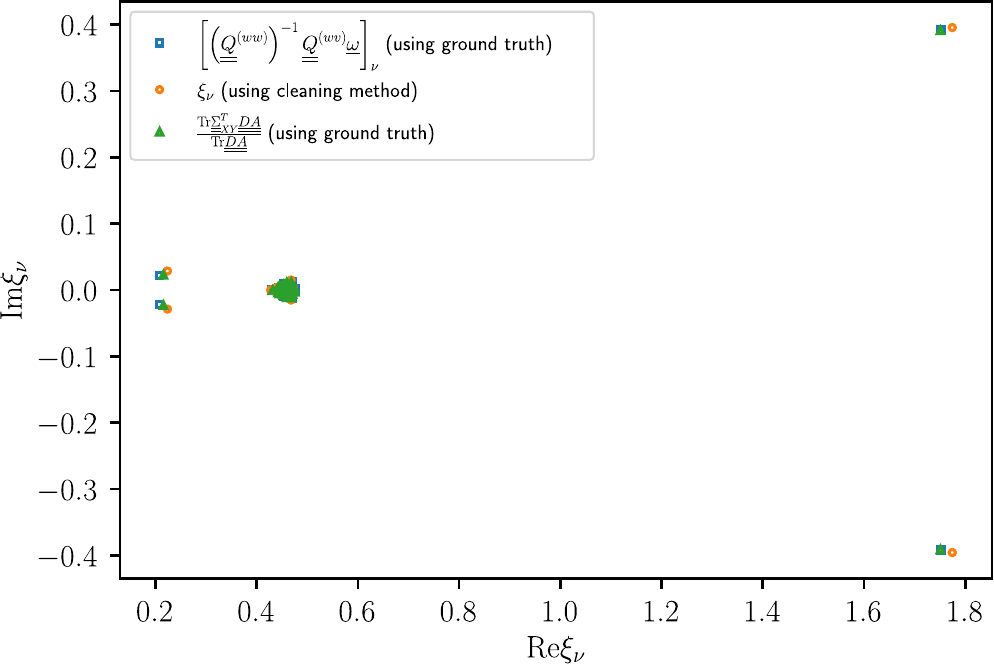}
		\caption{Example lagged covariance matrix cleaning with rank-4 interactions. (Left) Eigenvalue spectra of the ground truth and the sample lagged covariance matrices. (Right) Optimally shrunken eigenvalues. Parameters:  $\gamma = 0.1$, $N = 100$, $r= 1$, $\tau = 0.78$, $T = 1$. The regulariser $\eta$ is determined via the method in Section \ref{section:regulariser}. }
		\label{fig:rank4evalues}
	\end{figure}

\begin{figure}[H]
		\centering\includegraphics[width=0.45\linewidth]{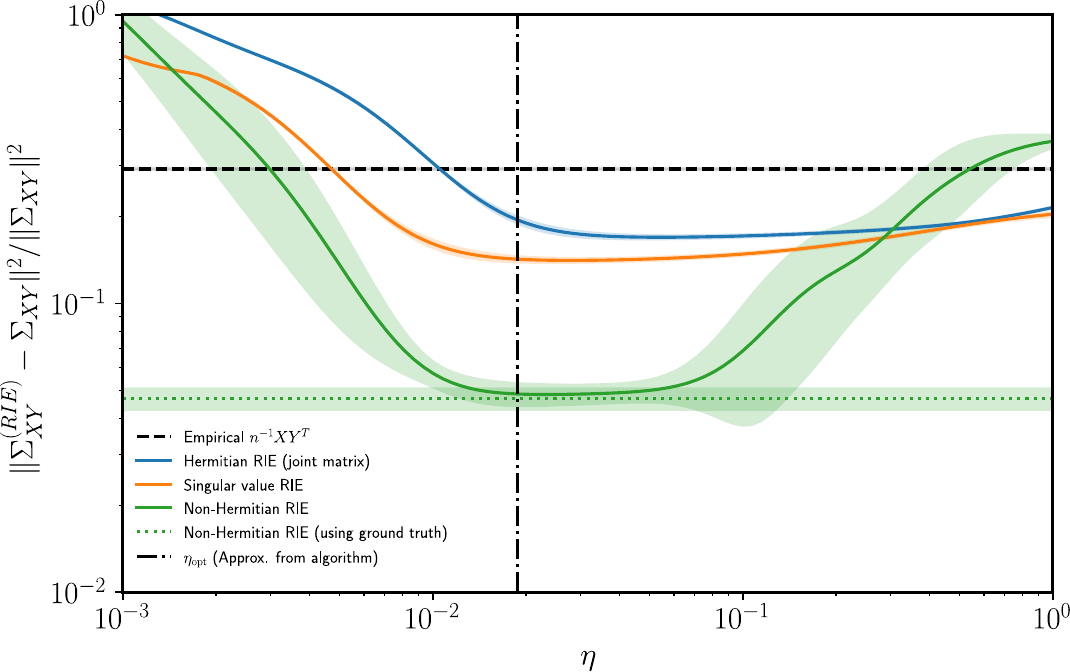}
		\hspace{1cm}\includegraphics[width=0.45\linewidth]{J_vs_tau_4blocks_v2.pdf}
		\caption{Example lagged covariance matrix cleaning with rank-4 interactions. (Left) Relative error vs regulariser $\eta$ for $\tau = 0.78$. (Right)  Relative error of the estimate of $\underline{\underline{J}}$ vs time lag $\tau$ with the regulariser $\eta$ is determined via the method in Section \ref{section:regulariser}. Parameters:  $\gamma = 0.1$, $N = 100$, $r= 1$, $T = 1$. }
		\label{fig:rank4error}
	\end{figure}

	We now investigate a slightly more complicated example with a greater number of outlier eigenvalues. In this case, we use the same matrix $\underline{\underline{Q}}$ as in the previous example, but now we use 
	\begin{align}
		(\underline{u}^{(1)} )^T &= \frac{1}{\sqrt{N/4}}\left( \underline{u}_0^T, \underline{0}^T, \underline{0}^T,\underline{0}^T  \right), \nonumber \\
		(\underline{u}^{(2)} )^T &= \frac{1}{\sqrt{N/4}}\left( \underline{0}^T,\underline{u}_0^T,  \underline{0}^T,\underline{0}^T  \right), \nonumber \\
		(\underline{u}^{(3)} )^T &= \frac{1}{\sqrt{N/4}}\left( \underline{0}^T,\underline{0}^T,\underline{u}_0^T,  \underline{0}^T\right), \nonumber \\
		(\underline{u}^{(4)} )^T &= \frac{1}{\sqrt{N/4}}\left( \underline{0}^T,\underline{0}^T, \underline{0}^T, \underline{u}_0^T\right),
	\end{align}
	where $\underline{u}_0^T$ is a vector of length $N/4$ containing only $1$s, and $\underline{0}^T$ is also a vector of length $N/4$ containing only $0$s. In this case, we use a matrix $\underline{\underline{J}}$ of the form in Eq.~(\ref{lowrankJ})
	\begin{align}
		\underline{\underline{M}} = \frac{1}{2}\begin{bmatrix}
			-2 & 3 & 0 & 3 \\
			-3 & -3 & -2 & -3 \\
			5 & 7 & -1 & 3 \\
			-3 & -3 & 4 & 1/2
		\end{bmatrix}  .\label{m4}
	\end{align}
	We test the cleaning method for this example in Figs. \ref{fig:rank4evalues} and \ref{fig:rank4error}, plotting the same quantities as in Figs. \ref{fig:rank2evalues} and \ref{fig:rank4error} respectively. Once again, we find that the non-Hermitian cleaning method both accurately obtains the optimally shrunken eigenvalues and outperforms the hermitian and singular-value cleaning methods.
	
	\subsection{Rank-4 interactions and two noise magnitudes}
	In this case, we test the cleaning method in the case where the bulk eigenvalue spectrum is more complicated, which comes as a consequence of using inhomogeneous diagonal elements. To this end, we use the same matrix $\underline{\underline{J}}$ as in the previous example. However, we now use a noise matrix $\underline{\underline{Q}}$ that is diagonal, with the first $N/2$ entries being $7/2$ and the remaining $N/2$ being 1. Indeed, this gives rise to a more complicated bulk region of the eigenvalue spectra, but the non-Hermitian cleaning method still captures correctly the optimally shrunken eigenvalues and again outperforms the other methods. 
	
	\begin{figure}[H]
		\centering\includegraphics[width=0.48\linewidth]{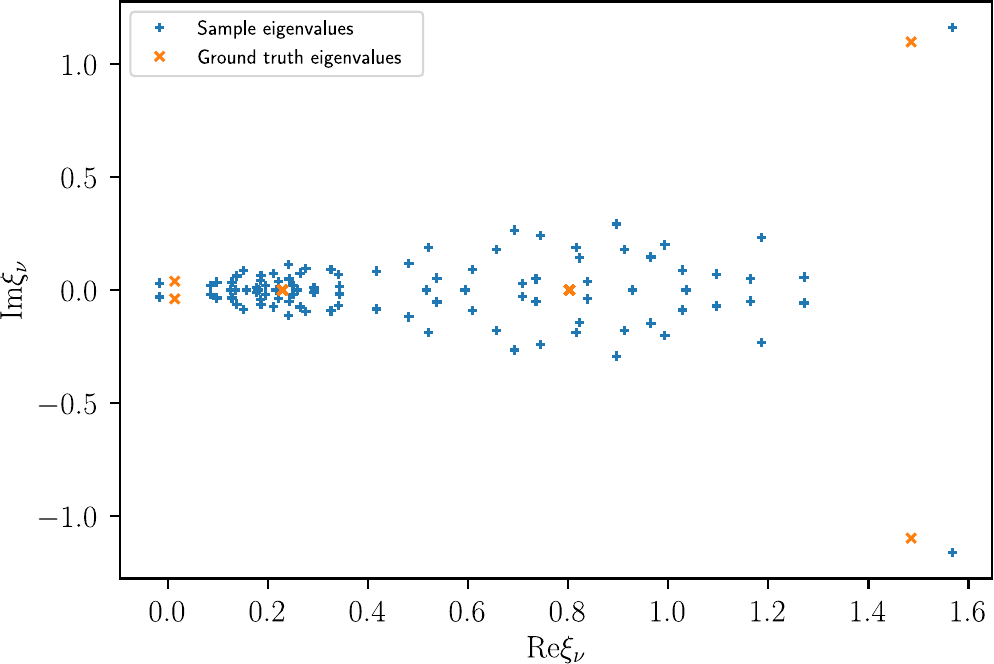}
		\hspace{1cm}\includegraphics[width=0.45\linewidth]{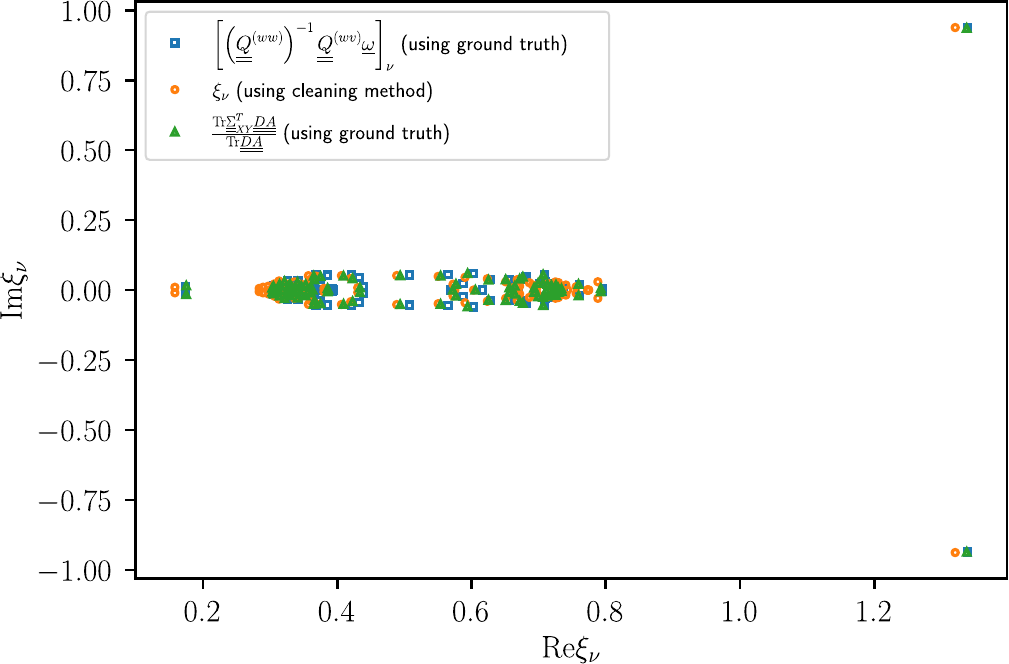}
		\caption{ Example lagged covariance matrix cleaning with rank-4 interactions and heterogenous noise magnitudes. (Left) Eigenvalue spectra of the ground truth and the sample lagged covariance matrices. (Right) Optimally shrunken eigenvalues. Parameters:  $\gamma = 0.1$, $N = 100$, $r= 1$, $\tau = 0.78$. The regulariser $\eta$ is determined via the method in Section \ref{section:regulariser}.}
		\label{fig:twoblobsevalues}
	\end{figure}
	
	\begin{figure}[H]
		\centering\includegraphics[width=0.48\linewidth]{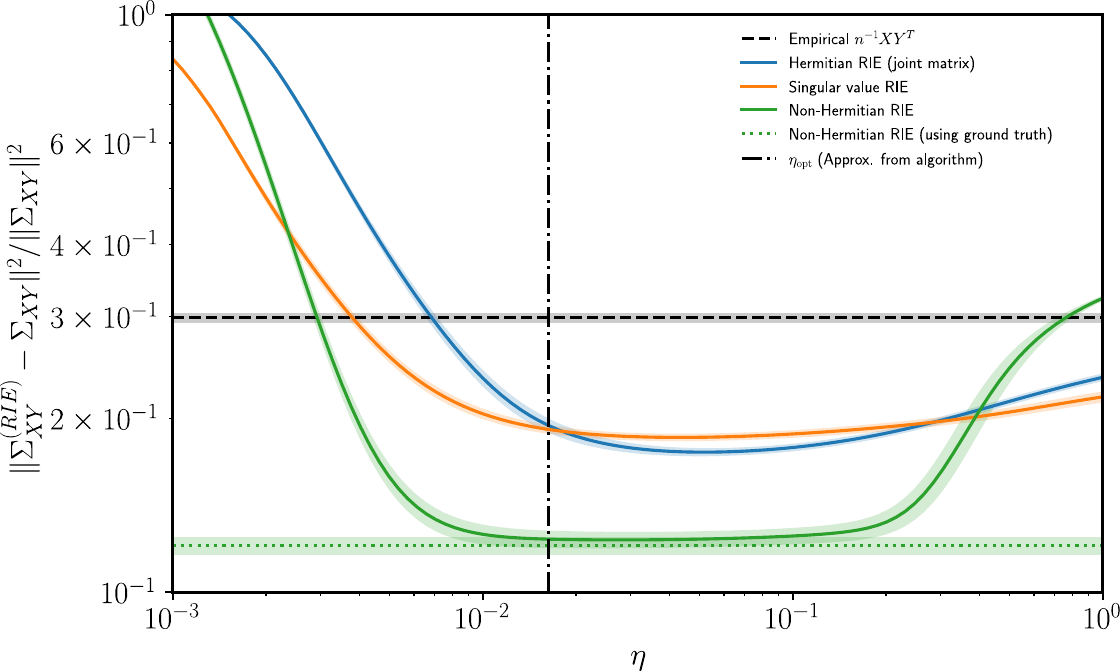}
		\hspace{1cm}\includegraphics[width=0.45\linewidth]{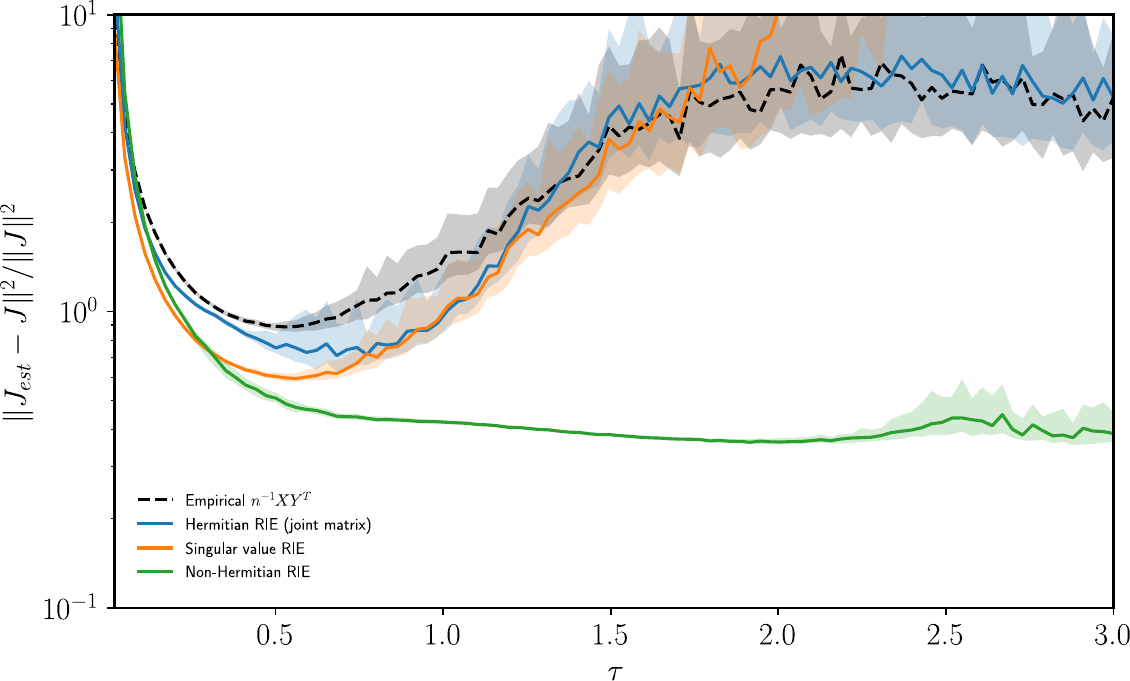}
		\caption{ Example lagged covariance matrix cleaning with rank-4 interactions and heterogenous noise magnitudes. (Left) Relative error vs regulariser $\eta$ for $\tau = 0.78$. (Right)  Relative error of the estimate of $\underline{\underline{J}}$ vs time lag $\tau$ with the regulariser $\eta$ is determined via the method in Section \ref{section:regulariser}. Parameters:  $\gamma = 0.1$, $N = 100$, $r= 1$. }
		\label{fig:twoblobserror}
	\end{figure}
	
	\subsection{Disordered interactions with $4 \times 4$ block structure and two noise magnitudes}
	So far, the forms of $\underline{\underline{J}}$ and $\underline{\underline{Q}}$ have had a perfect diagonal-plus-low-rank structure, which also carries through to the ground-truth lagged covariance matrix $\underline{\underline{\Sigma}}(\tau)$. To test whether the cleaning method still works under less contrived circumstances, we add random noise to the ground truth itself. 
	
	We use the same noise correlator $\underline{\underline{Q}}$ as in the previous example. However, we now introduce disorder to the interaction matrix $\underline{\underline{J}}$ so that
	\begin{align}
		\underline{\underline{J}} = - r\underline{\underline{\id}} + \sum_{a,b} \underline{u}^{(a)} M^{ab} (\underline{u}^{(b)})^T + a_{ij} , \label{lowrankJdisorder}
	\end{align}
	where the elements $a_{ij}$ are each i.i.d. Gaussian random numbers with mean $0$ and variance $1/(4N)$.
	
	In this case, the eigenvalue spectrum of the ground truth lagged covariance matrix has a non-trivial bulk spectrum. Even so, the non-Hermitian cleaning method remains effective. With that being said, due to the in homogeneous nature of the spectrum, some eigenvalues are better fitted than others. It is for this reason that an inhomogeneous $\eta$ would be helpful in some cases. 
	
	\begin{figure}[H]
		\centering\includegraphics[width=0.45\linewidth]{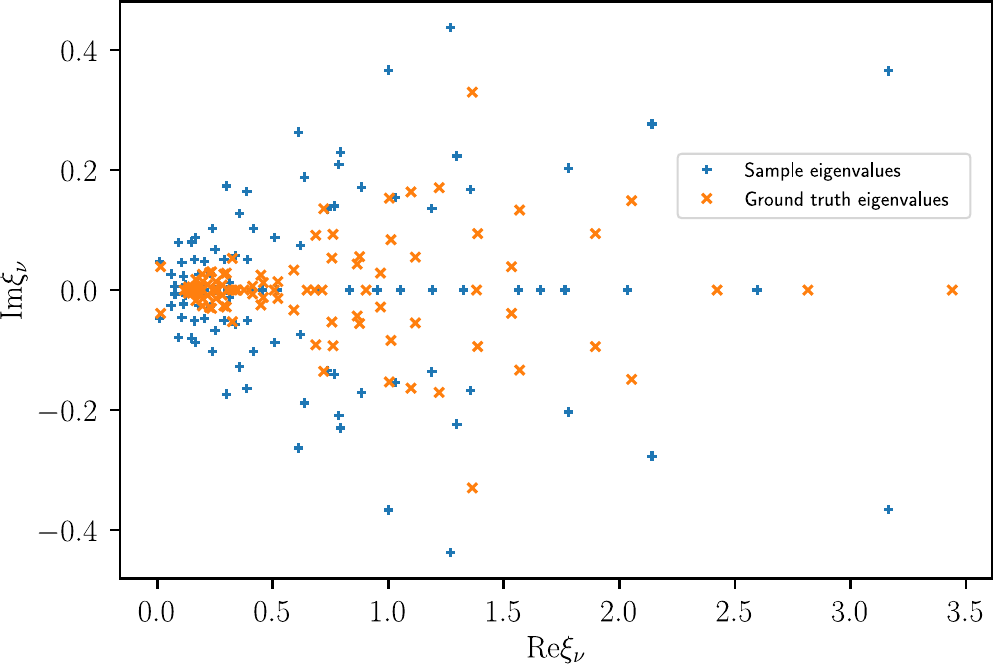}
		\hspace{1cm}\includegraphics[width=0.45\linewidth]{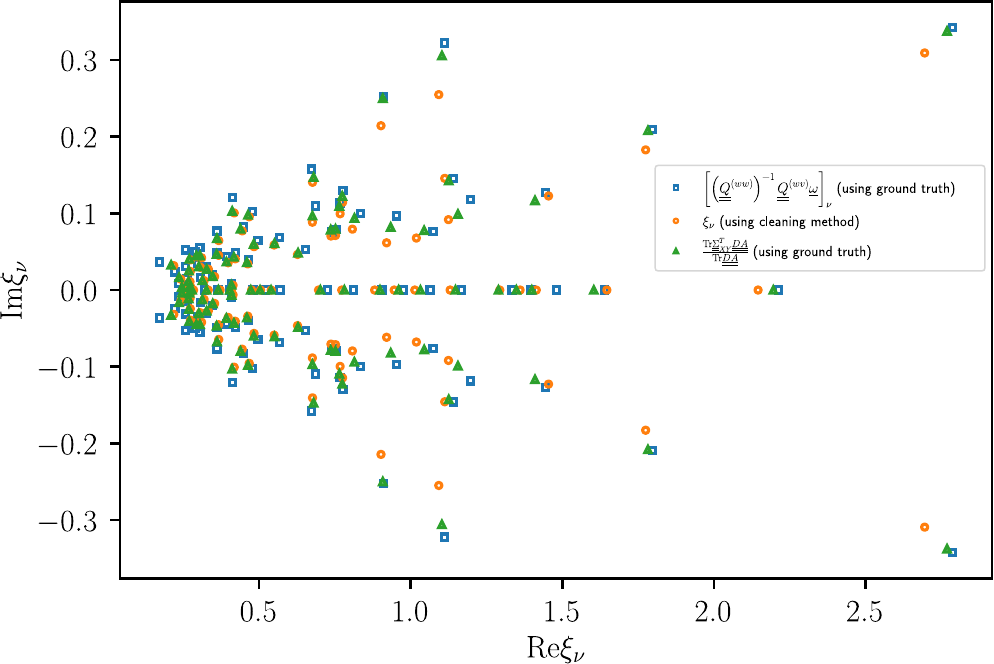}
		\caption{ Example lagged covariance matrix cleaning with disordered interactions with $4\times 4$ block structure and heterogeneous noise magnitudes. (Left) Eigenvalue spectra of the ground truth and the sample lagged covariance matrices. (Right) Optimally shrunken eigenvalues. Parameters:  $\gamma = 0.1$, $N = 100$, $r= 1$, $\tau = 0.78$. The regulariser $\eta$ is determined via the method in Section \ref{section:regulariser}.}
		\label{fig:disorderevalues}
	\end{figure}
	
	\begin{figure}[H]
		\centering\includegraphics[width=0.45\linewidth]{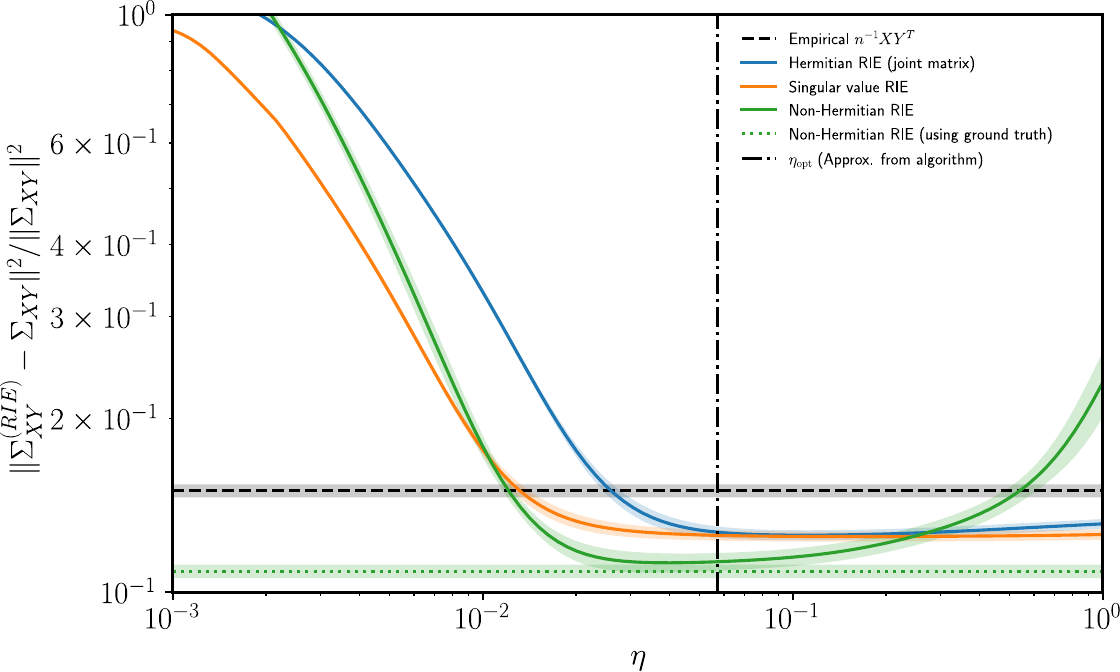}
		\hspace{1cm}\includegraphics[width=0.45\linewidth]{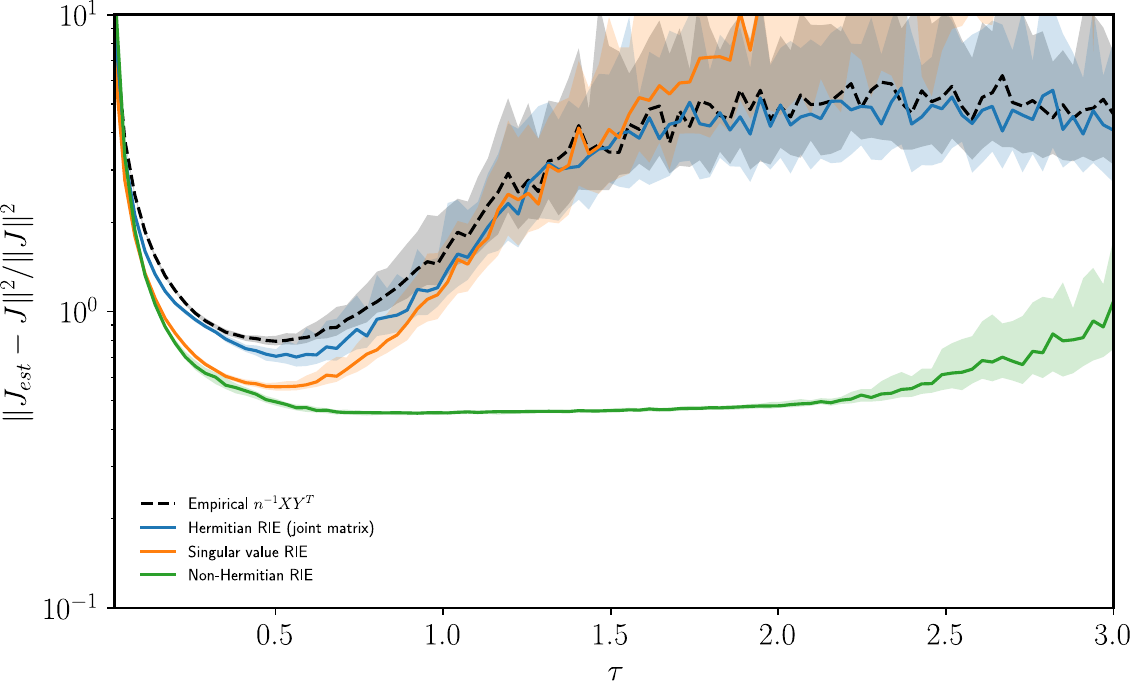}
		\caption{ Example lagged covariance matrix cleaning with disordered interactions with $4\times 4$ block structure and heterogeneous noise magnitudes. (Left) Relative error vs regulariser $\eta$ for $\tau = 0.78$. (Right)  Relative error of the estimate of $\underline{\underline{J}}$ vs time lag $\tau$ with the regulariser $\eta$ is determined via the method in Section \ref{section:regulariser}. Parameters:  $\gamma = 0.1$, $N = 100$, $r= 1$.  }
		\label{fig:disordererror}
	\end{figure}
	
	\subsection{Sparse interaction matrix with one well-connected node}
	Finally, we consider the case where the noise matrix is again $\underline{\underline{Q}} = 2 T \underline{\underline{\id}}_N$, but now the interaction matrix is a sparse network, with one single well-connected hub. That is, the off-diagonal elements $\{J_{ij}, J_{ji}\}$ (unless $i = N$ or $j = N$) are drawn as independent pairs from a distribution
	\begin{align}
		P(J_{ij}, J_{ji}) = \left( 1 - \frac{p}{N}\right) \delta(J_{ij}) \delta(J_{ji}) + \frac{p}{N} \pi(J_{ij}, J_{ji}),
	\end{align}
	where the distribution $\pi(\cdot, \cdot)$ is chosen to be
	\begin{align}
		\pi(J_{ij}, J_{ji}) =& \frac{1+\Gamma}{4}\left[\delta(J_{ij} -1/\sqrt{p})\delta(J_{ji} -1/\sqrt{p}) + \delta(J_{ij} +1/\sqrt{p})\delta(J_{ji} +1/\sqrt{p})  \right] \nonumber \\
		&+  \frac{1-\Gamma}{4}\left[\delta(J_{ij} -1/\sqrt{p})\delta(J_{ji} +1/\sqrt{p}) + \delta(J_{ij} +1/\sqrt{p})\delta(J_{ji} -1/\sqrt{p})  \right].
	\end{align}
	The diagonal elements are chosen to be $J_{ii} = -r$. In the case of the final row and column, we instead choose $c$ of the pairs $\{J_{iN}, J_{Ni}\}$ to be non-zero, and we also draw their values from the distribution $\pi(J_{iN}, J_{Ni})$. 
	
	Once again, the eigenvalue spectrum of the ground truth has a non-trivial structure. Due to the disordered off-diagonal entries of $\underline{\underline{J}}$, the bulk of the eigenvalue spectrum is extended, while the well-connected hub gives rise to a single large eigenvalue. We again see that the non-Hermitian cleaning method is effective to a greater extent than the other methods.
	
	\begin{figure}[H]
		\centering\includegraphics[width=0.45\linewidth]{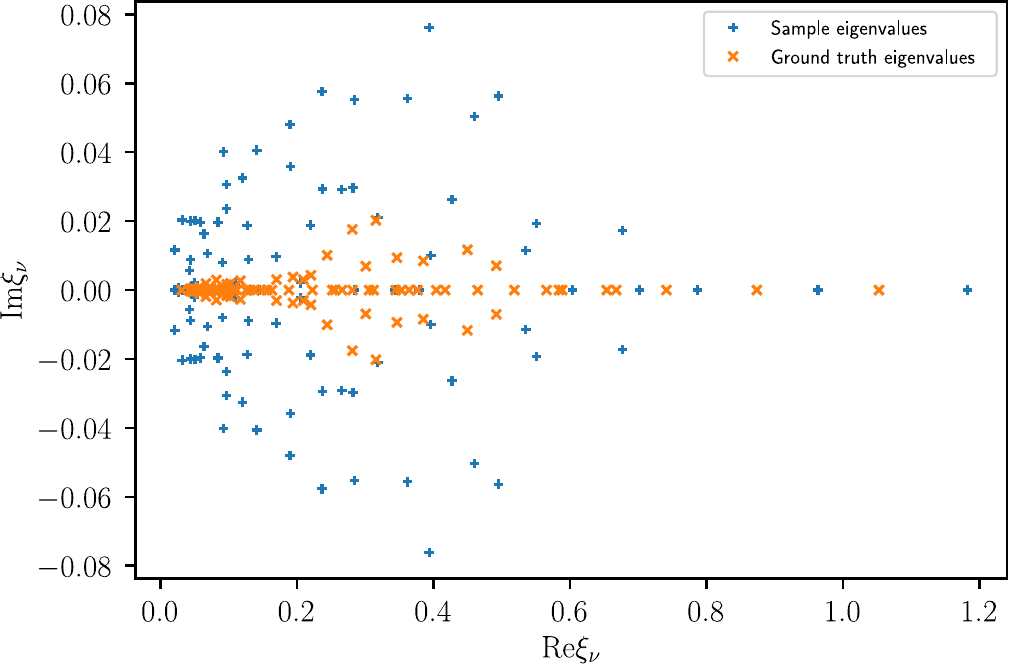}
		\hspace{1cm}\includegraphics[width=0.45\linewidth]{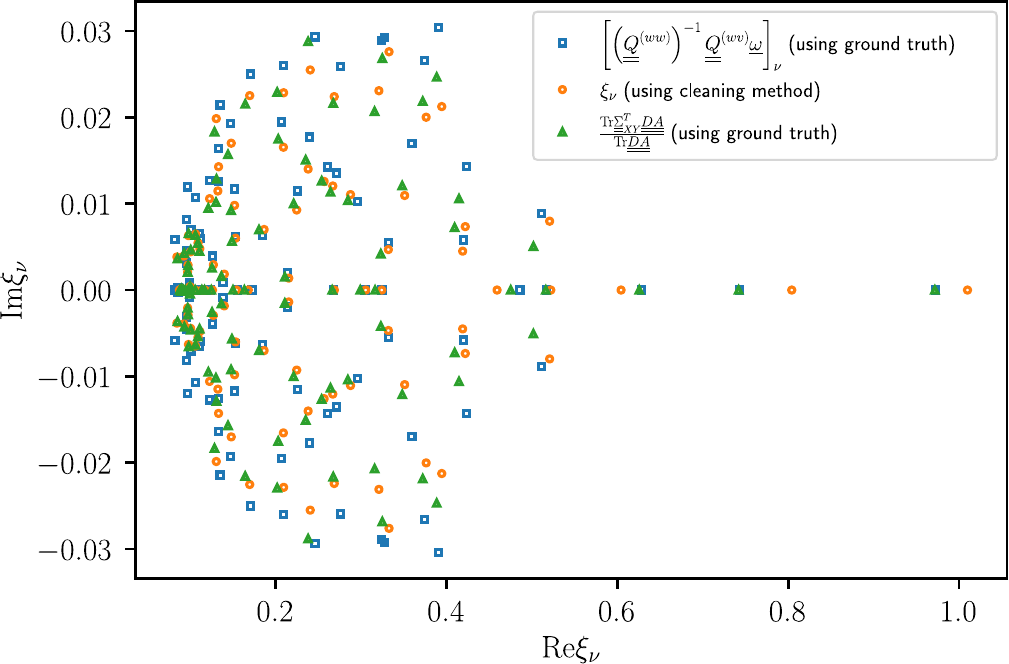}
		\caption{Example lagged covariance matrix cleaning with sparse interactions and one well-connected component. (Left) Eigenvalue spectra of the ground truth and the sample lagged covariance matrices. (Right) Optimally shrunken eigenvalues. Parameters:  $\gamma = 0.1$, $N = 100$, $r= 1$, $\tau = 0.8$, $p = 7$ and $c =40$. The regulariser $\eta$ is determined via the method in Section \ref{section:regulariser}.}
		\label{fig:sparseevalues}
	\end{figure}
	
	\begin{figure}[H]
		\centering\includegraphics[width=0.45\linewidth]{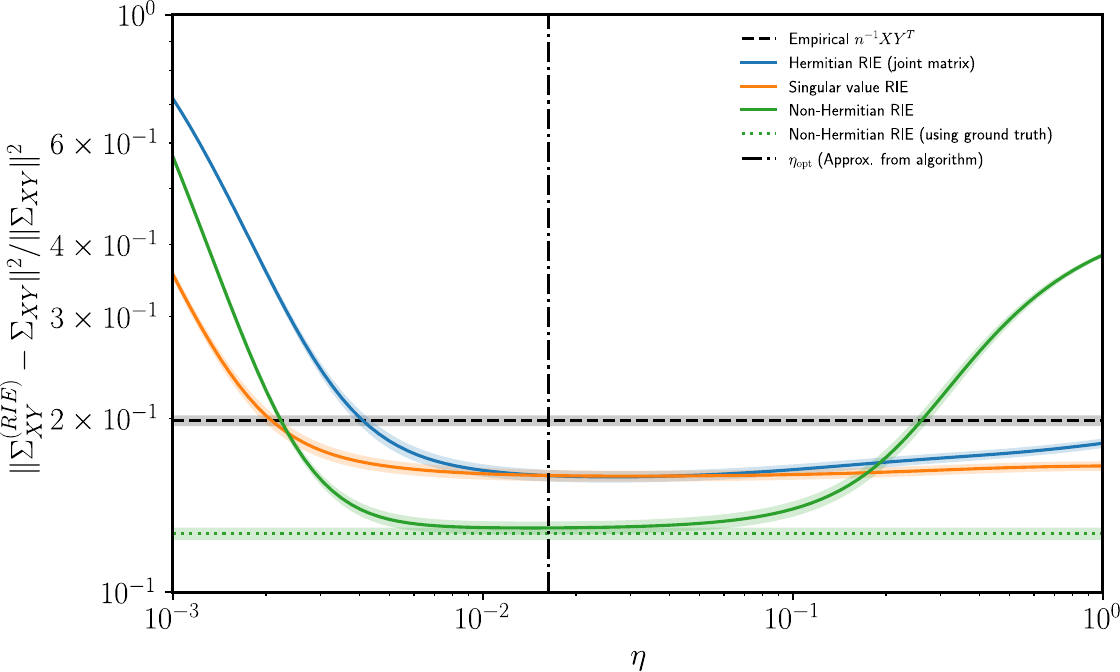}
		\hspace{1cm}\includegraphics[width=0.45\linewidth]{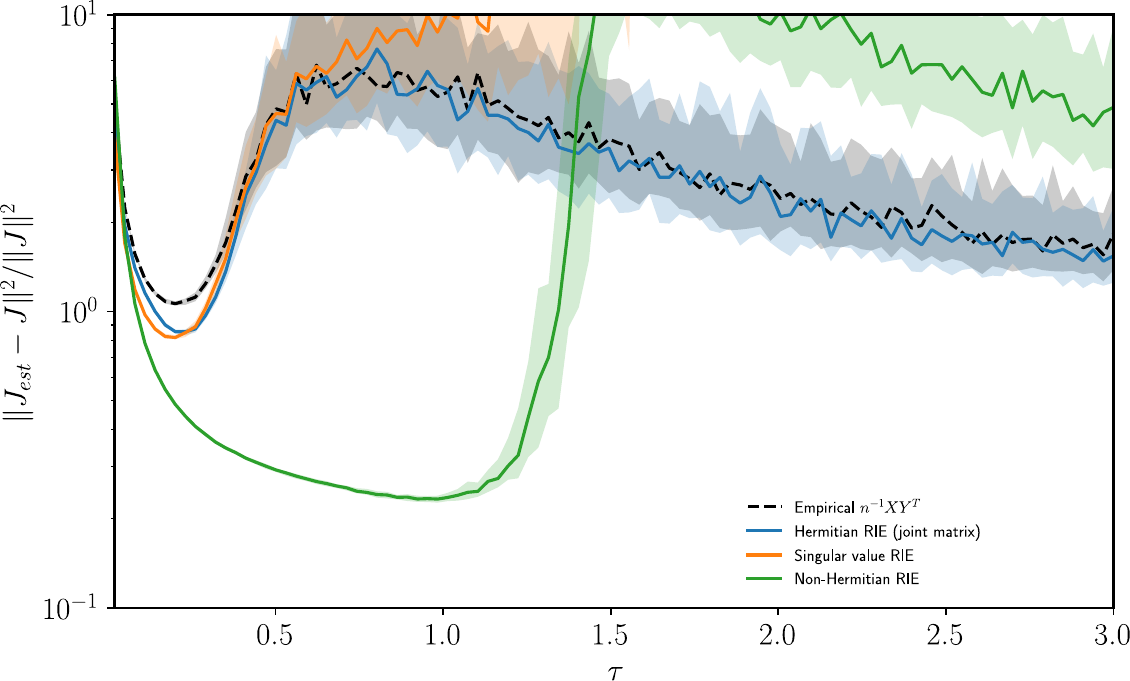}
		\caption{Example lagged covariance matrix cleaning with sparse interactions and one well-connected component. (Left) Relative error vs regulariser $\eta$ for $\tau = 0.8$. (Right)  Relative error of the estimate of $\underline{\underline{J}}$ vs time lag $\tau$ with the regulariser $\eta$ is determined via the method in Section \ref{section:regulariser}. Parameters:  $\gamma = 0.1$, $N = 100$, $r= 1$, $\eta = 0.05$, $p = 7$ and $c =40$. }
		\label{fig:sparseerror}
	\end{figure}
	
	\section{Real data sets}\label{section:realdata}

	\subsection{Standard \& Poor 500 financial time series} \label{sm:SP500}
	
	\subsubsection{Data}
	
	We use daily prices of the constituents of the S\&P~500 index, downloaded from Yahoo Finance with the Python package \texttt{yfinance} (version 1.7.0) on 2 November 2026. For each stock and trading day the data contain the opening ($O$), highest ($H$), lowest ($L$) and closing ($C$) price, and the traded volume. The sample contains only companies that belong to the index today and is subject to survivorship bias: firms that left the index, were acquired or failed earlier are absent.
	
	The window runs from 3 January 1990 to 2 November 2026, $T = 9276$ trading days. Of the 503 shares on the list we discard 3 second shares of companies listed twice, the 266 stocks that miss at least one day in the window (mostly companies listed after 1990), and 7 stocks whose high $H$ equals their low $L$ on more than $5\%$ of the days, for which the GK estimator described below vanishes. Among the remaining 227 stocks we keep the $N = 100$ with the largest average daily traded value (closing price times volume, averaged over the window).
	They belong to 10 sectors: Industrials (18), Information Technology (17), Health Care (14), Energy (12), Financials (11), Consumer Staples (10), Consumer Discretionary (8), Communication Services (4), Utilities (4) and Materials (2).
	
	On the face of it, perhaps one might think that the most natural quantities to study are the daily returns of each stock $C_i(t) - O_i(t)$. However, it is known \cite{grau2001long} that the temporal correlations of returns quickly decay to zero. This is due to the market rapidly compensating for arbitrage opportunities. For this reason, we consider the volatilities of each stock, which have far more persistent temporal correlations. 
	
	For each stock $i$ and day $t$ we estimate the \emph{volatility} (variance of the log-price) over the trading session with the Garman--Klass estimator~\cite{garman1980estimation},
	\begin{equation}
		\hat\sigma^2_{i}(t) \;=\; \frac12 \left[\ln\frac{H_i(t)}{L_i(t)}\right]^2
		\;-\; (2\ln 2 - 1)\left[\ln\frac{C_i(t)}{O_i(t)}\right]^2 .
		\label{eq:gk_def}
	\end{equation}
	Since the distribution of the GK estimator has a heavy right tail, we work with the log-volatility
	$z_i(t) = \ln \hat\sigma^2_i(t)$, in order to prevent a handful of extreme
	days from dominating the covariance estimate. On the rare occasions where $H = L$, for which
	Eq.~\eqref{eq:gk_def} vanishes, $\hat\sigma^2_i(t)$ is replaced by the smallest positive value of the same stock in the window.
	
	Each sample is a pair of days $(t_k, t_k + \tau)$ with lag $\tau = 1$ trading day: $y_k$ collects the
	log-volatilities of the $N$ stocks on the earlier day $t_k$, and $x_k$ those on the later day $t_k + \tau$. A new pair starts every $\Delta t$ trading days, $t_k = k\,\Delta t$. The RIE assumes independent samples, while volatility has a very strong memory, so consecutive pairs must be spaced. To choose $\Delta t$ we looked, on the whole data set, at the spectrum of the lagged matrix between consecutive pairs (lag $\Delta t$). As $\Delta t$ grows, its bulk moves towards the origin, which we take as an indication that consecutive samples become closer to independent. Since a larger $\Delta t$ also means fewer samples, $n \simeq T/\Delta t$, we take $\Delta t = 6$ as a compromise between independence and the amount of data available, which gives $n = 1546$ pairs. Given the strong memory of volatility, the samples remain weakly dependent.
	
	\subsubsection{Training and test sets}
	
	In order to provide a quantitative test for our cleaning method we divide the full dataset into two disjoint subsets: a 'training' set, containing the majority of the pairs, and a 'test' set. We use the training set to estimate the 'ground truth' and the test set to obtain the sample estimate on which we perform the RIE cleaning.
	
	In order to have the two sets well interleaved over the whole time period we build them as follows.
	The $n$ pairs, in chronological order, are grouped into blocks of $B = 2$ consecutive pairs. We then group the blocks into groups of $m = 6$: in each group the $s$-th block goes to the test set, while the others go to the training set.
	The index $s = 0, \dots, m-1$ labels $m = 6$ different splits, and across the splits every pair belongs to the test set exactly once. Each test set contains $n_{\rm test} = 258$ pairs and each training set $n_{\rm train} = 1288$. 
	
	Within each set, training and test separately, the series of every stock is standardised to zero mean and unit variance over the pairs of that set, separately for the earlier days $y_k$ and the later days $x_k$.
	
	\subsubsection{Removal of the market mode and cleaning}
	
	The volatility of all stocks rises and falls together, and this common component, known as \emph{market mode}, dominates the matrices. In order to better appreciate the other components of the matrices
	we remove the theoretical market mode, namely the uniform vector
	\[\underline{u} = 1 / \sqrt N\,(1, \dots, 1)^T , \]
	which is the direction along which all stocks respond equally to a common factor. Let $\underline{\underline{P}}$ be an $N \times (N-1)$ matrix with orthonormal columns, all orthogonal to $\underline{u}$. After the standardisation every day is projected, $x_k \to \matrixbroc{P}^T x_k$ and $y_k \to \matrixbroc{P}^T y_k$, so that every matrix becomes $\matrixbroc{P}^T \matrixbroc{\Sigma} \, \matrixbroc{P}$, of size $(N-1) \times (N-1)$. Because $u$ is fixed a priori rather than estimated, the same projection is applied to both sets, to both days of a pair and to rows and columns, and it carries no information from either set. The cleaning procedure takes place in the remaining $N - 1 = 99$ directions, and the ratios are therefore computed as $\gamma = (N-1)/n$.
	
	The projected test matrix $\matrixbroc{\Sigma_{XY}^{\rm test}}$ is cleaned with the non-Hermitian RIE of Sec.~\ref{section:finalcleaningmethod}, with $\gamma_{\rm test} = 99/258 \simeq 0.38$ and regulariser $\eta$. The cleaning keeps the right and left eigenvectors of $\matrixbroc{\Sigma_{XY}^{\rm test}}$ and replaces each eigenvalue $\lambda_\nu$ with the cleaned value $\xi_\nu$. The Hermitian RIE of the joint matrix and the singular-value RIE, shown for comparison in Fig.~3 of the main text, are applied to the same projected test matrices, with the same number of samples and the same $\eta$. Since the 'true' lagged covariance is unknown, as its proxy we use the raw training matrix $\matrixbroc{\Sigma_{XY}^{\rm train}}$, which is built from days the cleaning never saw, with $\gamma_{\rm train} = 99/1288 \simeq 0.077$. The pseudo-oracle eigenvalues $\xi_\nu^\mathrm{pseudo}$ are computed with respect to $\matrixbroc{\Sigma_{XY}^{\rm train}}$ by computing $\underline{\xi}^\mathrm{pseudo} = (\underline{\underline{Q}}^{(ww)})^{-1} \underline{\Lambda}$ where here $\Lambda_\nu = (\underline{w}_r^{(\nu)})^T \, \matrixbroc{\Sigma_{XY}^{\rm train}} \; \underline{w}_l^{(\nu)}$ [c.f. Eqs.~(\ref{shrunken_eigenvalues}) and (\ref{xi_ingredients})].
	
\begin{figure}[t]
		\includegraphics[width=0.8\linewidth]{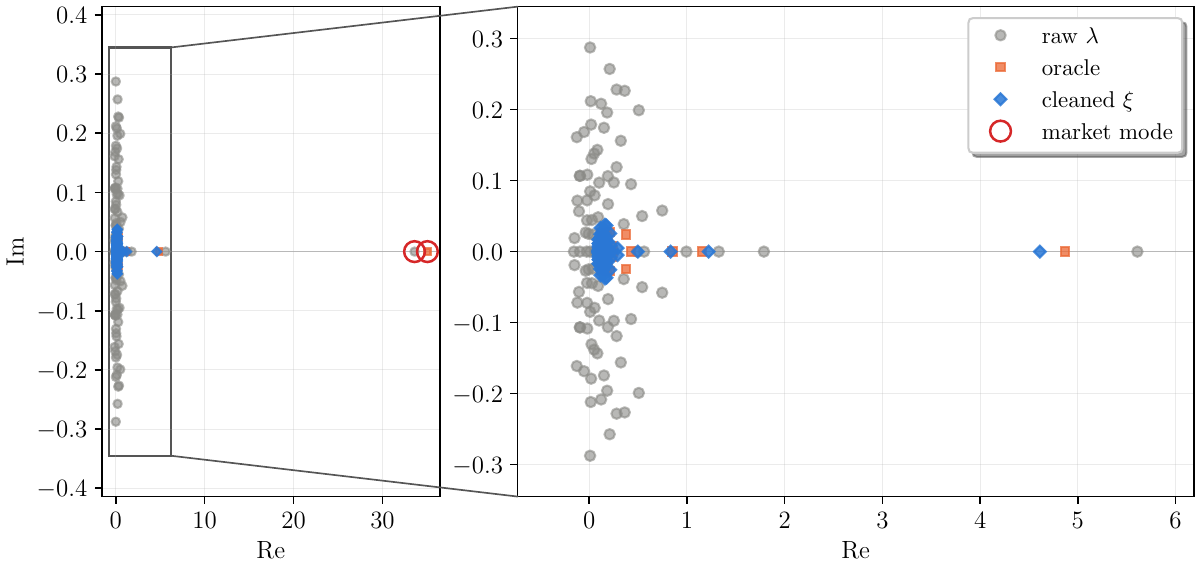}
		\caption{Eigenvalues in the complex plane of the lagged ($\tau = 1$) matrix of S\&P~500 log-volatilities ($\Delta t = 6$, split $s = 0$), after removal of the market mode: raw test matrix (grey circles), cleaned with the non-Hermitian RIE at $\eta = 0.1$ (blue diamonds) and pseudo-oracle (orange squares). On the left: all eigenvalues, with red circles marking the empirical market mode (largest eigenvalue of the matrices before the projection), raw and pseudo-oracle. On the right: zoom on the bulk.}
		\label{fig:SP500_spectrum}
	\end{figure}

	Figure~\ref{fig:SP500_spectrum} shows, in the complex plane, the eigenvalues of the projected lagged matrix
	($\Delta t = 6$, $\tau = 1$, split $s = 0$, $\eta = 0.1$): the raw test (sample) matrix, its cleaned version and the pseudo-oracle. The raw bulk is widely scattered while, after cleaning, it shrinks to a compact cloud lying on the pseudo-oracle values. The few eigenvalues outside the bulk are also brought close to their pseudo-oracle. For reference, the red circles mark the largest eigenvalue of the
	matrices computed without the projection, \emph{i.e.}, the empirical market mode, which is not cleaned: it is about six times larger than any other eigenvalue and dominates the complex plane. 
	
\begin{figure}[t]
		\includegraphics[width=0.9\linewidth]{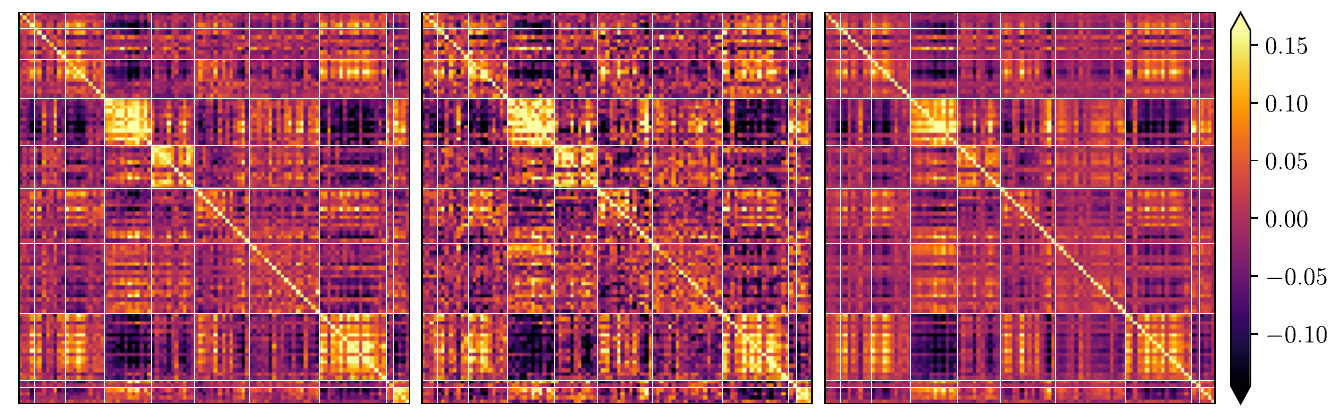}
		\caption{Lagged correlation matrices of S\&P~500 log-volatilities ($\Delta t = 6$, $\tau = 1$, split $s = 0$), after removal of the market mode: pseudo ground truth (raw training matrix), raw
			sample (test matrix) and cleaned sample (non-Hermitian RIE, $\eta = 0.1$). Stocks are ordered by sector (Communication Services, Consumer Discretionary, Consumer Staples, Energy, Financials, Health Care, Industrials, Information Technology, Materials, Utilities). The colour scale spans the 1st to 99th
			percentile of the off-diagonal entries of the pseudo ground truth; values beyond it saturate.}
		\label{fig:SP500_covariance_matrices}
	\end{figure}

	Figure~\ref{fig:SP500_covariance_matrices} shows the lagged correlation matrices of split $s = 0$ at $\eta = 0.1$, with stocks ordered by sector: the pseudo ground truth (training), the raw sample (test) and the cleaned sample. Since the uniform mode is
	removed, their entries are centred around zero. In the raw sample the sector blocks are buried in entry-by-entry noise. After cleaning the noise is largely removed, and the block structure closely resembles that of the pseudo ground truth.
	
	
	\subsection{Wikipedia page views time series} \label{sm:wikipedia}
	
	\subsubsection{Data}
	
	We use the number of daily views of individual articles of the English Wikipedia, obtained from the
	Wikimedia pageviews REST API~\cite{wikimedia_pageviews_api}.
	The series cover the period from 1~July~2015, the first day available in the API, to 30~June~2026, i.e.\ $T = 4018$ consecutive days.
	
	The articles are taken from the Level-4 list of \emph{Vital articles}~\cite{wikipedia_vital_articles},
	an editor-curated list of about $10\,000$ articles judged to be of broad and lasting importance,
	organised into topic pages and, within each page, into sections. We use four sections, which define
	the four groups of the analysis:
	\emph{Sports figures} (page ``People''), \emph{Countries} (page ``Geography''),
	\emph{Health, medicine and disease} (page ``Biology and health sciences''; called \emph{Health} in the figures) and \emph{Abrahamic religions} (page ``Philosophy and religion''). 
	
	From each section we draw $30$ articles at random, for a total of $N = 120$ articles. An article is
	accepted only if its series passes three tests, and a rejected article is replaced by another one
	drawn at random from the same section:
	(i)~no missing day in the whole period;
	(ii)~no day with zero views;
	(iii)~the ratio between the largest and the smallest of the yearly medians of the daily views is below $50$ (this excludes articles renamed during the period). 
	The articles finally used therefore have complete records with at least one view on every day.
	
	\subsubsection{Preprocessing}
	
	Let $v_i(t)$ be the number of views of article $i$ on day $t$. We work with
	\begin{equation}
		\ell_i(t) = \log\bigl(1 + v_i(t)\bigr).
	\end{equation}
	The size of the fluctuations of a pageview series grows with its typical traffic, and the articles differ by orders of magnitude in popularity; on the raw counts, the correlations would be dominated by the busiest periods and by the largest bursts of attention. The logarithm puts articles of very different popularity on a comparable scale.
	
	The series also contain slow changes, over months and years, in the popularity of each article
	(long-term growth or decline, seasonal effects). We remove them by subtracting a centred moving
	average,
	\begin{equation}
		z_i(t) = \ell_i(t) - \frac{1}{|W_t|}\sum_{s \in W_t} \ell_i(s),
	\end{equation}
	where $W_t$ is a window of $42$ days centred on $t$ 
	(shortened at the two ends of the period where fewer days are available).
	Without this step, the samples defined below, taken one week apart, would be much more strongly correlated in time.
	The price is that genuine slow co-variations between articles are partly removed as well; the
	window length was chosen as a compromise between the two effects.
	
	Pageviews also follow a pronounced weekly cycle, with traffic depending on the day of the week.
	Since the window contains exactly six of each weekday, the detrending leaves this cycle untouched.
	It is dealt with by the way the samples are built, described next.
	
	\subsubsection{Samples and lagged correlation matrix}
	
	Each sample is a pair of days $(t_k, t_k + \tau)$ with lag $\tau = 3$ days: $y_k$ collects the values $z_i(t_k)$ of the $N$ articles on the earlier day $t_k$, and $x_k$ the values $z_i(t_k + \tau)$ on the later day. A new pair starts every $\Delta t = 7$ days, so that every $t_k$ falls on the same weekday (a Thursday; the first is 2~July~2015) and every $t_k + \tau$ on a Sunday. This gives $n = 574$ pairs. Since $\tau < \Delta t$, the time intervals covered by different pairs do not overlap. 
	
	The series of every article is then standardised to zero mean and unit variance over the $n$ pairs, separately for the earlier days $y_k$ and the later days $x_k$. Since all the earlier days fall on a Thursday and all the later ones on a Sunday, the weekly cycle reduces to a constant per article and per weekday, which this standardisation removes, together with any weekday dependence of the variance. What remains are the fluctuations of each article around its usual level on that weekday.
	
	The lagged correlation matrix is
	\begin{equation}
		\matrixbroc{\Sigma_{XY}} = \frac{1}{n} \sum_{k=1}^{n} x_k\, y_k^{T},
	\end{equation}
	whose element $(i,j)$ is the sample correlation between article $i$ on a Sunday and article $j$ on the preceding Thursday. It is not symmetric, and its diagonal element $(i,i)$ is the autocorrelation of article $i$ at lag $\tau$. The ratio of the number of variables to the number of samples is $\gamma = N/n = 120/574 \simeq 0.209$.
	
	\subsubsection{Cleaning}
	
	The matrix $\matrixbroc{\Sigma_{XY}}$ is cleaned with the non-Hermitian RIE of Sec.~\ref{section:finalcleaningmethod}, with $\gamma \simeq 0.209$ and regulariser $\eta = 1/\sqrt{N} \simeq 0.091$. The cleaning keeps the right and left eigenvectors of $\matrixbroc{\Sigma_{XY}}$ and replaces each eigenvalue $\lambda_\nu$ with the cleaned value $\xi_\nu$; every eigenvalue is cleaned. Unlike for the S\&P~500 data, no mode is projected out and the data are not split: the whole sample is cleaned, and no ground truth is available for comparison.
	
\begin{figure}[t]
		\centering
		\includegraphics[width=0.49\linewidth]{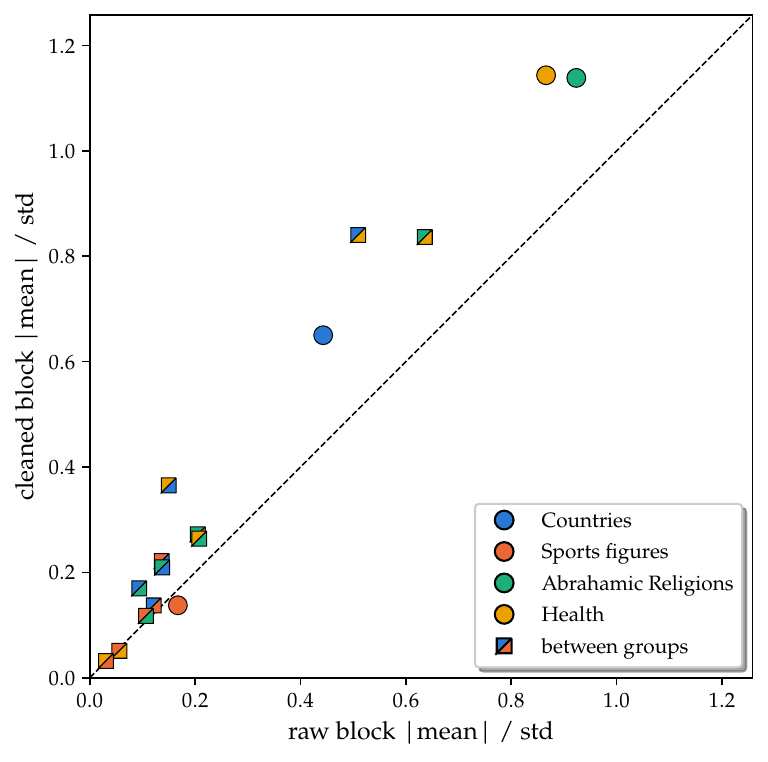}
		\centering
		\includegraphics[width=0.49\linewidth]{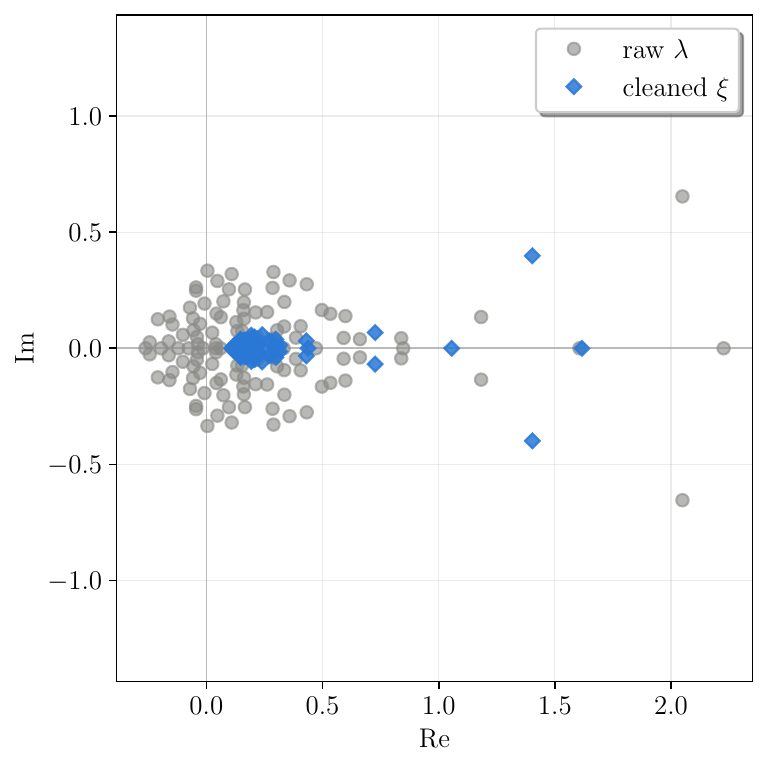}
		\caption{Wikipedia pageviews: lagged correlation matrix $\matrixbroc{\Sigma_{XY}}$ ($N = 120$ articles in four groups, $\tau = 3$, Thursday to Sunday, $\Delta t = 7$, $n = 574$ pairs), raw and cleaned with the non-Hermitian RIE at $\eta = 1/\sqrt{N}$; these are the matrices of Fig.~4 of the main text. On the left: ratio $|\mu_{gh}|/\sigma_{gh}$ between mean and standard deviation of the elements of each block $(g,h)$ (diagonal excluded), cleaned against raw. Circles: within-group blocks; split squares: between-group blocks, with the upper-left half coloured as the group of the article on the earlier day (Thursday) and the lower-right half as the group on the later day (Sunday). Dashed line: $y = x$. On the right: eigenvalues in the complex plane, raw (grey circles) and cleaned (blue diamonds).}
		\label{fig:Wikipedia_blocks_structure}
	\end{figure}

	Figure~\ref{fig:Wikipedia_blocks_structure} refers to the raw and cleaned matrices shown in Fig.~4 of the main text.
	To quantify their block structure, we divide each matrix into $4 \times 4$ blocks: block $(g,h)$ contains the elements $(i,j)$ with article $i$ in group $g$ and article $j$ in group $h$, excluding the diagonal $i = j$. For each block we compute the mean $\mu_{gh}$ and the standard deviation $\sigma_{gh}$ of its elements, and the ratio $|\mu_{gh}|/\sigma_{gh}$, which measures how much the block as a whole stands out from the spread of its elements ($\sigma_{gh}$ includes both noise and genuine differences between pairs of articles). The left panel shows this ratio for the cleaned against the raw matrix. The largest ratios belong to the within-group blocks of Abrahamic religions and Health, followed by two between-group blocks with Health on the later day. The cleaning raises the ratio of almost every block, since it reduces the spread inside the blocks more than their mean. 
	
	The right panel shows the eigenvalues in the complex plane. Apart from the eight eigenvalues of largest modulus, the raw eigenvalues are widely scattered; after cleaning they shrink to a compact cloud. The largest eigenvalues are shrunk as well but remain well separated from the cloud.

